\documentclass[12pt]{article}

\usepackage[a4paper,margin=1.05in]{geometry}
\usepackage{amsmath,amssymb,amsfonts,amsthm,mathtools}
\usepackage{microtype}
\usepackage{booktabs}
\usepackage{array}
\usepackage{xcolor}
\usepackage[numbers,sort&compress]{natbib}
\usepackage{hyperref}
\usepackage{enumitem}
\usepackage{mathrsfs}
\usepackage{url}
\usepackage{parskip}
\usepackage{tikz}
\usetikzlibrary{arrows.meta}

\hypersetup{
  colorlinks=true,
  linkcolor=blue!45!black,
  citecolor=blue!45!black,
  urlcolor=blue!45!black
}

\newcommand{\Z}{\mathbb{Z}}
\newcommand{\Q}{\mathbb{Q}}

\newcommand{\C}{\mathbb{C}}

\newcommand{\calI}{\mathcal{I}}

\newcommand{\cI}{\mathcal{I}}
\newcommand{\cV}{\mathcal{V}}

\newcommand{\cS}{\mathcal{S}}
\newcommand{\cM}{\mathcal{M}}
\newcommand{\cN}{\mathcal{N}}

\newcommand{\cD}{\mathcal{D}}

\newcommand{\cZ}{\mathcal{Z}}

\newcommand{\trdeg}{\operatorname{trdeg}}

\newcommand{\vol}{\operatorname{vol}}

\newcommand{\dd}{\mathrm{d}}

\newcommand{\bbR}{\mathbb{R}}

\newcommand{\bbZ}{\mathbb{Z}}

\newcommand{\ncoup}{{n_{\rm coup}}}
\newcommand{\ncon}{{n_{\rm con}}}
\newcommand{\ntarg}{{n_{\rm targ}}}
\newcommand{\Ssp}{{S^{\rm sp}}}

\newcommand{\beq}{\begin{equation}}
\newcommand{\eeq}{\end{equation}}

\begin{document}

\setlength{\parskip}{6pt}
\setlength{\parindent}{15pt}

\vspace*{1cm}
    \begin{center}
{\Huge The Cost of Small Numbers:}\\[.5cm]
{\LARGE Naturalness, Arithmetic, and Tame Geometry}        
    \end{center}
    \vspace{1.6cm}
    \begin{center}
        Thomas W.~Grimm
    \end{center}

\vspace{.5cm}
\begin{center} 
\vspace{0.25cm} 
\emph{Institute for Theoretical Physics, Utrecht University,
\\
Princetonplein 5, 3584 CC Utrecht, 
The Netherlands } \\
\vspace{0.25cm} 


\end{center}

\vspace{2cm} 
\begin{abstract}
\noindent 
Naturalness is usually formulated by continuously varying microscopic parameters. In many effective theories, however, microscopic data are quantized, and low-energy couplings are values of structured, often transcendental, functions. We propose the notion of \textit{arithmetic naturalness}, which relates the smallness of a coupling to the arithmetic size, or height, of the discrete data needed to produce it. Tame geometry, particularly sharp o-minimality, controls the complexity of the coupling functions. We identify special loci where the couplings and their scalar derivatives obey additional algebraic relations. 
For inputs of height at most $Q$, we obtain a sparsity bound of $C(\log Q)^A$ 
on the number of distinct background field values where a coupling vanishes away from special loci.
In effective theories arising in quantum gravity, a coupling can become very small near an infinite-distance boundary at the cost of a lower cutoff. We conjecture that at each fixed minimum cutoff the same sparsity persists for ultra-small nonzero couplings outside shrinking neighborhoods of special loci. We illustrate these ideas in string compactifications by varying both the quantized fluxes and the discrete data that define the compactification geometry. Finally, we comment on the possible implications of combining the sparsity conjecture with the observed smallness of the cosmological constant.
\end{abstract}

\newpage

\tableofcontents

\newpage

\section{Introduction}
\label{sec:intro}

Naturalness arguments have long been used to draw conclusions about
physics at high energies from the size of parameters in a low-energy
effective theory. In the formulation of 't~Hooft, a small parameter is
natural if setting it to zero enhances the symmetry of the
theory~\cite{tHooft1980}. 
A complementary approach quantifies fine-tuning by asking how
sensitively a low-energy observable responds to continuous variations of
the microscopic parameters~\cite{BarbieriGiudice1988}. When some of
these parameters are quantized, there is a further question about the
choices available to the theory. An arbitrarily small adjustment of a single parameter may have no counterpart among the available discrete choices, while varying several discrete parameters together can produce a very precise cancellation.
How
often can discrete data of limited size produce a very small coupling,
and when does its repeated occurrence point to an underlying structure?

In this work we consider effective theories specified by discrete microscopic
data. Varying these data can change both the form of a coupling and the scalar
field background at which it is evaluated. The dependence of the couplings on
the scalar fields is generally complicated and often transcendental. Such
dependence can arise from quantum corrections. For instance, loop corrections
can introduce logarithms, while nonperturbative effects can generate
field-dependent exponentials. To count small values, we must control the
complexity of the coupling functions and specify how large the discrete inputs
are allowed to be. We work in a general setting but assume, as we explain in detail below, that the coupling
functions admit a \textit{tame description} in which their complexity can be
quantified. We measure the arithmetic size of the microscopic data by a
\emph{height}, which for a vector of integers can be taken to be the largest
absolute value of its entries. Our aim is to understand how small couplings
arise in effective theories that are valid up to a common UV cutoff. How large must
the microscopic inputs be to attain a given smallness, and how often can
such a small value recur across field space within a given height bound?
These questions concern what we call the \emph{arithmetic naturalness}
of a small coupling.

While an exactly vanishing coupling might accidentally occur, its arithmetic cost becomes apparent when we ask how often the
cancellation can recur across field space. Consider a coupling whose
vanishing at fixed microscopic input imposes a genuinely new condition on the theory and background. The number of
available inputs of height at most $Q$ can grow as a power of $Q$.
Yet for isolated, nonsingular backgrounds we argue that,
under the tameness assumptions described below, these inputs realize
zeros at no more than $C(\log Q)^A$ distinct field values away from
\emph{special loci}. Such a locus can arise, for example, where an
additional algebraic relation among the couplings persists as the
scalar fields vary.

\begin{quote}
\textit{Away from special loci, the height needed to realize exact zeros
at $N$ distinct field values grows faster than any power of $N$.
For effective theories with a fixed UV cutoff, we conjecture the same cost for realizing
exceptionally small nonzero values at $N$ locations outside shrinking
neighborhoods of these loci. }
\end{quote}

As the microscopic data vary, the backgrounds they select can move
slightly away from a special locus where a coupling vanishes. Many
distinct field values can then inherit a small coupling from the same
exact cancellation.\footnote{The exclusion of shrinking neighborhoods
has an arithmetic analogue in a theorem of Habegger~\cite{Habegger2018}.}
A coupling can also approach zero at an infinite-distance boundary of
field space. In quantum gravity the Distance Conjecture predicts that
a tower of states becomes light in this limit~\cite{Ooguri:2006in}, so
allowing a small coupling can come at the cost of a lower cutoff for the
original effective theory. With the cutoff held fixed, our sparsity conjecture has the following
physical implication:
\begin{quote}
  \textit{An abundance of exceptionally small couplings at low arithmetic
cost implies that almost all of the corresponding backgrounds lie near
special loci and therefore has a
structural geometric explanation.}
\end{quote}

Tame geometry supplies the control of the coupling functions and provides the foundational counting theorems for our considerations. 
It is based on o-minimal structures, which impose finiteness conditions
on the geometry of definable sets~\cite{vanDenDries1998}.\footnote{O-minimality arose in
mathematical logic in the early 1980s. Building on work of van den Dries,
Pillay and Steinhorn introduced the notion in their study of the sets
that can be defined in an ordered structure~\cite{PillaySteinhorn1984}. It later became  clear that this model-theoretic approach provides
a framework for the ``tame topology'' envisioned by
Grothendieck~\cite{vanDenDries1998}.}  
The more recent notion of sharp o-minimality introduces a measure of complexity for definable sets that makes the finiteness statements of o-minimality quantitative~\cite{BinyaminiNovikovICM,BinyaminiNovikovZackSharp}. This \textit{tame complexity} can be used, for instance, to bound the
number of connected components of a set. We assume such control for
the couplings and their scalar derivatives as the microscopic parameters
vary. 
This assumption is motivated by the
tameness conjecture for effective theories arising in quantum
gravity~\cite{Grimm:2021vpn,Douglas:2023fcg} and by the more recent proposal that,
at a fixed UV cutoff, these theories admit descriptions of uniformly
bounded complexity on their domains of
validity~\cite{Grimm:2026haa}. A coupling can have an
infinite expansion in the scalar fields and still admit a description
of finite complexity. For instance, a differential equation for the
coupling may determine all higher coefficients recursively from
finitely many initial data. When the microscopic data select a member
of a fixed sharply definable family, their arithmetic height can grow
while the tame complexity of the couplings they specify remains bounded.

One of the central arithmetic results of tame geometry, the Pila-Wilkie theorem, shows that in tame sets, after removing algebraic pieces, the number of remaining rational points of height at most $Q$ grows more slowly than any positive power of $Q$~\cite{PilaWilkie2006}. In sharply o-minimal structures, this bound
improves to a power of $\log Q$~\cite{BinyaminiNovikovZack2024}. A recent theorem
extends this idea to points satisfying algebraic relations of bounded
complexity, again after removing a suitable exceptional
locus~\cite{BinyaminiHirataKohnoKawashimaSalant2026}. To apply these
ideas in our physical setting, we must identify the corresponding
exceptional loci in the space of scalar fields and microscopic
parameters. We take the couplings to be solutions of differential equations and study the joint graph of the couplings and their scalar derivatives as both the fields and the microscopic parameters vary continuously.
We define the \emph{special loci} as those where an algebraic set of
unusually low dimension meets this joint graph along a piece on which
the scalar fields vary. Intuitively, one way to recognize such a locus
is that the couplings and their derivatives obey an algebraic relation
there that does not hold for the family as a whole.

The landscape of effective field theories arising from string theory
provides a physical motivation for posing the question this
way~\cite{Susskind:2003kw,Douglas:2003um}. In a string compactification, discrete data specify the effective
action and enter the field equations that determine the background. These include topological data characterizing the compact internal space, integers specifying how branes wrap internal cycles, and the numbers of flux quanta threading such cycles~\cite{Grana:2005jc,Douglas:2006es,Ibanez:2012zz,McAllister:2023vgy}.
Even for a fixed choice of internal space, varying the flux integers
can give rise to a large ensemble of lower-dimensional theories. Bousso and
Polchinski illustrated how quantized fluxes in sufficiently many
directions can yield vacuum energies spaced finely enough to populate
a narrow window~\cite{Bousso:2000xa}. Statistical studies of flux vacua
have also incorporated the equations determining the scalar
backgrounds~\cite{Ashok:2003gk,Denef:2004ze}. Where a smooth
distribution represents the discrete scan well, integrating its density
over a small region of coupling space estimates the fraction of vacua
in that region. Such a volume law can account for small couplings at
moderate precision. 
As the region shrinks at fixed available height, even a good estimate of the bulk distribution can leave open which discrete values actually occur.

We apply our results on vanishing and exceptionally small couplings  in a few explicit settings. We first study vacua
of scalar potentials built from exponentials, as in racetrack
stabilization, and discuss how corrections can set the scale of the
vacuum energy when the leading terms cancel. We then explore two ways
of varying discrete data in string compactifications. The first is to
fix a family of internal geometries and vary the flux integers. Our
findings give a unifying perspective on flux vacua with vanishing or
small superpotential extending \cite{DeWolfe:2004ns,GrimmMonnee2023,Grimm:2024fip}, but also apply to a direct analysis of the scalar potential. The second is to vary the topological and
geometric data defining the internal space itself. The generality of
our approach allows us to treat these data, like the flux integers, as
microscopic inputs to a counting problem. We illustrate this in a hypergeometric example, where
varying the parameters of the period equation reveals a special locus
where the periods obey additional algebraic relations. Within this
locus, an integrality condition singles out a finite set of Calabi--Yau period systems. 
Applied more generally, this strategy might open a new route to studying whether a given class contains only finitely many Calabi--Yau
deformation types. As a final application, we comment on the possible
implications of combining the sparsity conjecture with the observed
smallness of the cosmological constant.

\subsection*{The main ideas in a simple setting}
\label{subsec:intro-geometric-picture}

Before turning to the detailed construction, let us illustrate the main
ideas in a toy setting with a few additional simplifying assumptions. To do this, we consider a single coupling function
$g(\phi,x)$ depending on a single scalar field $\phi$ and $K$ microscopic parameters $x$ that are integer-quantized by replacing $x \rightarrow q \in \bbZ^K$. 
We assume that $g$ is 
determined by a finite system of differential equations in the scalar field $\phi$, and that the equations and the chosen solution have the tameness properties discussed below. Take one background constraint $C(\phi,x)=0$,
algebraic in the fields $\phi$, parameters $x$, and finitely many $\phi$-derivatives 
of $g$. As a simplification, we 
consider here $C=\partial_\phi g=0$, and require nondegenerate
stationary points $\phi_*$, where $\partial_\phi^2g\ne0$. 
The goal is to count the number of such stationary field values with $x=q\in \bbZ^K$ that also obey either of the two conditions: 
\beq \label{g-conditions}
   \text{(A)} \quad g(\phi(q),q)=0\ , \qquad \text{(B)}\quad |g(\phi(q),q)| \leq \delta\ . 
\eeq
The first condition determines \textit{exact zeros}, while the second condition forces an \textit{exceptionally small coupling} $g$ if $\delta\ll1$. 
Using the same
coupling $g$ to define a simple background condition, such as $\partial_\phi g=0$, and to specify the target $g=0$ is a
simplifying choice. 

To quantify the number of solutions to (A) or (B) in \eqref{g-conditions}, let $x$ vary
continuously and examine the family before solving for $\phi_*$. Suppose
that $g$ solves a fixed finite system of differential equations in
$\phi$, and that the tame complexity of the chosen solution is
controlled as the microscopic parameters vary. At each $(\phi,x)$,
record the value and slope of $g$, together with any higher derivatives
needed. This gives the graph of the map
\beq
  (\phi,x)\longmapsto
  \bigl(\phi,x,g,\partial_\phi g,\ldots,\partial_\phi^r g\bigr)\,.
\eeq
The differential equations may already relate some of these entries.
Together with any further polynomial identities valid throughout the
family, these relations determine the smallest algebraic set containing
the graph. We call the graph viewed in this space the \emph{reduced jet
graph}. It will be crucial for us to distinguish regions of the $(\phi,x)$-domain, where the graph is no longer generic:

\begin{itemize}
\item[$\bullet$] \textbf{Special loci.}
On restricting the family to sub-loci, the coupling and its derivatives can acquire
an additional algebraic relation. We call a connected locus
\emph{special} if the field varies along it and, locally at each point,
a piece of the jet graph with varying $\phi$ lies in an algebraic set
of unusually small dimension.\footnote{The threshold is set by the
full family. If $c_r$ is the maximum number of algebraically independent
jet entries over $\mathbb{C}(\phi,x)$, the supporting algebraic set can
have complex dimension at most $\max\{1,c_r\}$. See
Section~\ref{subsec:special-definition}.}
An algebraic curve in the graph with nonconstant $\phi$ always
qualifies. We look for this structure before imposing either the
background equation or the target.
\end{itemize}

For example, take $g(\phi,q_1,q_2)=(\phi-q_1)^2+q_2 e^{-\phi}$. At $q_2=0$ the
potential and all its scalar derivatives are polynomial in $\phi$.
For each fixed $q_1$, varying $\phi$ therefore traces an algebraic curve
in the jet graph. The whole slice $q_2=0$ is special. The background and target conditions $g=\partial_\phi g=0$
on this special locus select $\phi=q_1$, while solutions with $q_2 \neq 0$ have $\phi=q_1-2$ and $q_2=-4e^{q_1-2}$.

Now take integer inputs of height $H(q)=\max\{|q_1|,\ldots,|q_K|\}$
and impose $H(q)\leq Q$. We ask how the number of distinct scalar locations satisfying (A) or (B) grows with \(Q\).
At ordinary precision, many inputs can give
small values of $|g|$ simply by sampling a large ensemble. If the critical
values have a smooth continuum density that is nonzero at zero, the
fraction of labelled backgrounds with $|g|\leq\delta$ is expected to
be proportional to $\delta$ while this approximation is reliable. The
following statements count \emph{distinct scalar locations}. Several
inputs realizing the same $\phi_*$ under the stated conditions count once.

\begin{itemize}
\item[\textbf{(A)}] \textbf{Sparsity result for exact zeros.}
At fixed $q$, suppose that imposing $g=0$ adds an algebraic
condition beyond those imposed by the background equation $C=0$ and the identities of
the full family in the algebraic jet space. Under the sharp tameness
and regularity hypotheses of Section~\ref{subsec:sparsity-exact}, at
most $C (\log Q)^{A}$ distinct field values admit a stationary zero
$(\phi_*,q)$ outside the special set. The number of available microscopic
inputs can grow as a power of $Q$, while this bound grows only as a
power of $\log Q$.

\item[\textbf{(B)}] \textbf{Sparsity conjecture for ultra-small values.}
Near a special locus, an exact cancellation can leave a small nonzero
value when the parameters are perturbed. We therefore measure distance
in the joint space of $\phi$ and $x$, using a fixed metric. Consider an
EFT arising in quantum gravity, restricted to the domain where it remains
valid up to a fixed energy scale $\Lambda$. The conjecture of
Section~\ref{sec:conj} asserts that two exponents $\lambda>0$ and
$0<\theta<1$ suffice. For sufficiently large $Q$, take any tolerance
$\delta\leq Q^{-\lambda}$ and retain the stationary points with
$|g|\leq\delta$. Those farther than $\delta^\theta$ from the closure of
the special set in this domain realize at most $C(\log Q)^{A}$
distinct field values, with constants independent of $Q$ and $\delta$.
Even arbitrarily close field values count separately. A population
growing as a power of $Q$ at this precision must therefore concentrate,
up to the sparse remainder, in a neighborhood of the special set that
shrinks with $\delta$.
\end{itemize}

The result (A) is readily applied to the above example $g=(\phi-q_1)^2+q_2 e^{-\phi}$, which only admits a single solution away from the special locus, $\phi_*=0$, $q_1=2,\ q_2=-4$. Its many small values only arise near the boundary $\phi\rightarrow \infty$, which has to be treated with care in a theory of quantum gravity, as we discuss in Section~\ref{sec:boundary}. To illustrate (B), take $g(\phi,q_1,q_2)=(q_1+q_2)e^{-2\phi}-2q_2e^{-\phi}+q_1-q_2$ with positive integers $q_1,q_2\leq Q$. Its minimum lies at $e^{-\phi_*}=q_2/(q_1+q_2)$ and has value $g_*=(q_1^2-2q_2^2)/(q_1+q_2)$. A minimum of magnitude at most $1/Q$ requires $q_1^2-2q_2^2=\pm1$, so the number of distinct field values that can realize such a minimum grows at most logarithmically in $Q$.

We have illustrated the main ideas with a single coupling $g$ and one
scalar field whose background value is fixed by $\partial_\phi g=0$.
In general, both the equations that determine the background and the
target relations tested there can be algebraic in the fields, the
microscopic parameters, and any of several couplings and their scalar
derivatives. What ties these problems together is the interplay between
the discreteness of the microscopic data and the generally
transcendental dependence of the couplings on the fields and parameters.
On special loci, additional algebraic relations among the couplings
and their derivatives can explain why a target is realized at many
distinct backgrounds. This common structure gives the sparsity result
and its conjectured extension their reach across the many different physical
settings, some of which we explore in Section~\ref{sec:examples}.

\section{Discreteness and tameness in effective theories}
\label{sec:cost}

This section sets up the framework used throughout the paper. Section~\ref{sec:discreteness} describes how effective couplings are determined by scalar fields and discrete microscopic data and how background constraints eliminate the scalar dependence. To define counting problems on the discrete data, we introduce in Section~\ref{sec:height-counting}  the concept of a height function, a notion familiar in arithmetic geometry. Section~\ref{sec:tameness-assumptions} formulates the tameness assumptions needed to control these counts, while Section~\ref{sec:diff-eq-couplings} explains how finite systems of differential equations can provide bounds on functional complexity.

\subsection{Effective couplings and discrete microscopics} \label{sec:discreteness}

In the following, we consider effective field theories that are specified by a set of coupling functions. For example, we might consider effective theories with an action schematically given by 
\beq \label{eq:action}
   S = \int d^Dx \sqrt{-g} \Big(R + G_{ij}(\phi)\, \partial \phi^i \partial \phi^j + f(\phi) \text{Tr} F^2  + V(\phi) + ...\Big)\ ,
\eeq
where the $\phi^i, i=1,...,s$ are scalar fields and $G_{ij},f,V,...$ are field-dependent coupling functions. 
In general effective field theories, these
functions may contain continuous input parameters.  Our interest is in the
case in which this is not so: the low-energy coupling functions are determined by scalar fields and by discrete microscopic data:

\begin{center}
\boxed{\ \ \begin{minipage}{14.5cm}
   \textbf{No continuous free parameters:} After choosing units, the effective theory has no freely adjustable
continuous input parameters.  Its dimensionless coupling functions are determined by scalar fields $\phi$ and by discrete microscopic data $q\in\calI$.
\end{minipage}\ \ }
\end{center}
\vspace*{.2cm}

The set $\calI$ can encode nontrivial information from the underlying UV theory. The absence of continuous free parameters is well known to hold for effective theories arising from string theory, where it follows from the fact that the underlying theory has no continuous free parameters apart from the string length, which sets the overall scale. The discrete data might then consist of charges, fluxes, winding numbers, ranks, intersection
numbers, Chern classes, or other quantized and topological choices. At this point, our only restriction is that the set $\calI$ is countable and hence can be encoded using integers or rational numbers. In Section~\ref{sec:height-counting} we introduce a measure for the size of an element of $\calI$ so that we can quantify the cost of producing a given small number.

To keep our discussion general, let us collect all $\ncoup$ real coupling functions $g_n$ of the effective theory into a vector
\beq
   \mathbf{g}(\phi,q)=\big(g_{1}(\phi,q),\ldots,g_{\ncoup}(\phi,q)\big)\ , 
\eeq
which takes values in $\bbR^{\ncoup}$ when evaluated at fixed $\phi$ and $q \in \calI$. In other words, we consider the maps $ g_n:\ S \times \calI \longrightarrow \bbR$,                                      
where $S$ is the field space spanned by $\phi$. An important feature, which will play a central role below, is that the components of $\mathbf{g}$ are often not arbitrary functions. In many examples, they satisfy differential equations in the scalar
variables, for fixed $q$.\footnote{As a guiding example, the reader may
think of $\mathbf{g}$ as the real restriction of a period vector satisfying a
Picard--Fuchs differential system.}  More generally, the effective couplings may belong to structured classes of functions rather than to an arbitrary space of maps. Crucially, the vector $\mathbf{g}$ together with its finite-order $\phi^i$-derivatives should comprise all the non-trivial functions relevant to the physical problem. 

To extract an actual number from the effective theory, one first has to eliminate the dependence of the coupling under consideration on the scalars $\phi$. Classically, this is done by setting $\phi^i$ to their background values $\phi^i_*$, for example, by solving the extremum conditions 
\beq \label{extrema-sp}
   \partial_{\phi^i} V(\phi,q) = 0\ , 
\eeq
where $V$ is the scalar potential in \eqref{eq:action}.
Solving these conditions yields $ \phi_*(q)$, so that the resulting coupling vector $\mathbf{g}( \phi_*(q),q)$ defines a map from $S_{\rm flat}\times \calI$ to $\bbR^{\ncoup}$, where $S_{\rm flat}$ labels the flat directions dropping out from \eqref{extrema-sp}. More generally, we may consider a constraint surface in field space,
specified by
\beq
  \cM_{\cI} := \big\{(\phi,q) \in S \times \cI:\quad  \mathbf{C}=0\,  \big\}\ , 
   \label{eq:constraints}
\eeq
with 
\beq
  \mathbf{C}(\phi,q) = \big(C_1(\phi,q),...,C_\ncon(\phi,q)\big)\ , 
\eeq
where $\ncon$ is the number of constraints that are imposed. In the following we will make the simplifying assumption that $\mathbf{C}$ is not any function of $\phi,q$, but is an \text{algebraic} function of $\phi,q$, the couplings $g_n$ and their derivatives $\prod_i \partial^{\nu_i}_{\phi^i} g_n$, with $\sum_i \nu_i \leq r$. Therefore, we write 
\beq \label{algebraic-constraints}
   \mathbf{C}(\phi,q) \equiv \mathbf{C}(\phi,q,J^r \mathbf{g})\ ,\qquad J^r \mathbf{g} \equiv \Big(\mathbf{g},\partial_{\phi^i}\mathbf{g},...,\prod_{i=1}^{s}\partial^{\nu_i}_{\phi^i}\mathbf{g}\Big)\ . 
\eeq
The example \eqref{extrema-sp} then arises when considering the coupling function of the form $g=V(\phi,q)$, in which case $C_a=\partial_{\phi^a} V$ is just its derivative. 

An important special case of the above discussion is when we assume that 
\beq \label{dim-equal}
   \ncon=\dim S\ ,
\eeq 
and require the scalar Jacobian of the constraints to have full rank
on the background branches considered. There are then no flat directions
on these branches, and each fixed $q$ has isolated nonsingular solutions. For each specified $q$, choosing a branch of solutions defines background values $\phi_\ast(q)$ and hence a map
\beq \label{elimination-map}
    \mathbf{g}_\ast:\  \calI \longrightarrow \bbR^\ncoup,\qquad
    \mathbf{g}_\ast(q)=\mathbf{g}(\phi_\ast(q),q).
\eeq
These coupling values are the actual
numbers appearing in the effective theory in the background specified by $q$, and we can now inquire about their smallness or relations. 
It turns out, however, that it will be useful not to eliminate the scalar variables too early, since many structural statements about the functions $\mathbf{g}$ are naturally
statements about their graph in $S\times\bbR^\ncoup$.

\subsection{Height functions and counting problems}
\label{sec:height-counting}

In the previous subsection, we explained how, after imposing constraints on the scalar fields, the effective theory is captured by a map
from discrete data to effective couplings.  To discuss naturalness in this
setting, one must say what it means for a choice of discrete data to be
costly. We will use a \textit{height function} as this measure of size. This terminology is standard in
arithmetic geometry, but in the present context it can be read simply as a
measure of the complexity of the microscopic input.  Thus we choose a
function
\beq
   H:\ {\cal I}\longrightarrow \mathbb R_{\geq 1}\ ,
\eeq
such that the sublevel sets $\{q\in {\cal I}: H(q)\leq Q\}$ are finite for every cutoff $Q$.

There is usually no unique canonical choice of height.  For an integer lattice ${\cal I}\subset\mathbb Z^K$, a
typical choice is
\begin{equation} \label{max-height}
        H(N)=\max_i |N_i|\ .
\end{equation}
For a rational
number $a/b$, with gcd$(a,b)=1$, one often takes the height to be
$\max\{|a|,|b|\}$, measuring the size of the integers needed to specify
it. Extending this to $\mathbb{Q}^K$ one then chooses 
\beq \label{rational_height}
   H(q) = \max_i H(q_i) \ , \qquad H\big(q_i= a_i /b_i\big)=\max\{|a_i|,|b_i|\}\ .
\eeq
In more geometric settings, for example when ${\cal I}$ is
associated with a discrete group or a topological construction, the
definition of the height can be more subtle.  One then wants a notion of
size that is compatible with the relevant symmetries and with the
arithmetic invariants that control counting.  In physical applications the
natural height may be provided by a known invariant of the UV data, such as
a charge norm, a tadpole bound, a denominator, or the size of a vector of
quantized data. It is therefore part of the physical input, and different choices can
lead to different notions of cost.  We will only regard a height as appropriate if it
measures the amount of microscopic information that must be specified to determine the couplings under consideration. We focus 
on qualitative behavior such as polynomial versus subpolynomial growth in the height cutoff.

With a height function at our disposal, we can formulate counting
problems. The simplest example is to count the number of elements in $\cI$
whose height is bounded by $Q$:
\beq
  \# \big\{q \in \cI: \ \  H(q) \leq Q \big\}\ . 
\eeq
When $\cI = \bbZ^N$ and the height function is given by \eqref{max-height}, this number is proportional to $Q^N$ and is governed by a volume law. For more complicated heights or sublattices $\cI \subset \bbZ^N$, this scaling can be modified. 

A substantially more involved counting problem arises when we study the set $\cM_{\cI}$ introduced in \eqref{eq:constraints}. More precisely, we can ask how many solutions $\cM_{\cI}$ contains for a 
given height bound, i.e.~we determine the number 
\beq \label{def-Nall}
   \cN^{\rm all}(Q) := \# \big\{ (\phi,q) \in \cM_\cI: \ \  H(q) \leq Q \big\}\ .
\eeq
Assuming, as in \eqref{elimination-map}, that $\dim S=n_{\rm con}$ and that the constraints $C_a =0$ ensure that $\cM_{\cI}$ is a discrete set, this number is simply 
\beq \label{isolated-vac}
\# \big\{ (\phi_*(q),q) \in \cM_\cI: \ \  H(q) \leq Q \big\}\ .
\eeq
This is a count of the elements in the discrete set $\cM_\cI$. 
An important case arises when the equations $C_a = \partial_{\phi^a} V$ represent the extremum conditions \eqref{extrema-sp} for a scalar potential $V$. In this situation, the quantity in \eqref{isolated-vac} gives the number of isolated extrema of the potential. There is little one can generally say about such a count, since it depends strongly on the complexity of the potential $V$ as a function of $\phi$ and $q$. In particular, \eqref{isolated-vac} might not even give a finite number, since sufficiently wild functions $\partial_{\phi^i}V$ can have infinitely many zeros even for finitely many values of $q$.  

\paragraph{Flux counting benchmark.} A useful benchmark for such counting problems is provided by flux
compactifications (see, e.g.~\cite{Douglas:2006es,Grana:2005jc}, for detailed reviews).  In F-theory, for example, a part of the discrete data are
integral fluxes $G_4$, and the flux superpotential has the form
\beq \label{flux-superpotential}
  W_{\rm flux}(z,q)=\int_Y G_4\wedge \Omega_4(z)
        = q_I \Pi^I(z)\ ,
\eeq
where the $\Pi^I$ are periods depending on the complex structure
moduli $z^a$ and $q_I$ are the $G_4$ flux quanta.  Flux vacua are then described, in the
complex-structure sector, by equations of the form $D_aW_{\rm flux}=0$.
The physical tadpole contribution is denoted by
\beq \label{quandratic-flux}
   L(q)=\frac12\int_Y G_4\wedge G_4\, ,
\eeq
and admits a natural cutoff in this problem set by the Euler number of the fourfold $Y$~\cite{Sethi:1996es}.  Strictly speaking, this
quadratic form is not a proper height on the unrestricted flux lattice;
its finiteness properties become meaningful after imposing the vacuum
equations $D_a W_{\rm flux}=0$. A general finiteness theorem for such solutions with 
$L(q)<Q$ was given in \cite{Bakker:2023xkt} and provides the mathematical foundation
for this use of the tadpole as a height function in the flux landscape.

Attempts to count such flux vacua go back to \cite{Ashok:2003gk,Denef:2004ze}. In these works, the authors replace the discrete flux lattice by a continuum approximation and compute an index density for supersymmetric
flux vacua. This leads to polynomial growth in the tadpole cutoff $Q$, with
an exponent determined by the number of flux directions or, equivalently,
by the number of complex structure moduli in the ensemble.  In the present
paper this example will only serve as a benchmark: it illustrates both the
natural appearance of height functions in physical landscapes and the
limitations of purely volume-based counting when arithmetic constraints
or special loci are important.

\subsection{Tameness assumptions on coupling functions}
\label{sec:tameness-assumptions}

Having introduced the counting problems above, we
can ask how difficult it is to obtain a small number.  It should be
apparent that for completely general functions $\mathbf{g}(\phi,q) = (g_1,...,g_\ncoup)$ essentially
no useful statement can be made.  After eliminating the scalar fields, a
coupling \(\mathbf{g}(\phi_\ast(q),q)\) could jump in an arbitrary way as \(q\) is
varied over the discrete set \(\calI\).  Such behavior would destroy the
arithmetic structure that the height function is supposed to measure.  To
avoid this, we impose two tameness assumptions on the couplings and on the
constraints:
\begin{center}
\boxed{\ \ \begin{minipage}{14.5cm}
\vspace*{.1cm}
\textbf{Tameness and complexity of coupling functions}\\[-.2cm]
\begin{itemize}[leftmargin=1.6em, labelwidth=0.5em, labelsep=0.5em]
 \item[(1)] 
 The coupling functions $g_n(\phi,q)$ admit a natural extension from the
 discrete set \(\calI\) to a real domain.  After embedding
 \(\calI\subset \mathbb R^K\), we can treat them as functions
 \beq
    g_n:S\times D\longrightarrow \mathbb R\, ,
    \label{eq:real-extension}
 \eeq
 where \(D\subset\mathbb R^K\) is a real domain containing the relevant
 discrete points.\\[-.2cm]
 \item[(2)] 
The functions \eqref{eq:real-extension} are assumed to be tame with bounded tame complexity: after
 restricting to the charts and domains used in the effective theory, they
 are definable in a \textit{sharply o-minimal structure} with sharp derivatives.
\end{itemize}
\vspace*{.2cm}
\end{minipage}\ \  
}
\end{center}

These assertions are structural.  The extendability assumption prevents the theory from being
only a list of unrelated values indexed by integers.  The tameness assumption prevents
the real extension from being so oscillatory or irregular that integer
points can be shuffled in an arbitrary way. It also gives us sufficient control over $g_n$ to use 
general counting results. Recalling our assumption that the constraint functions $\mathbf{C}=(C_a)$ depend algebraically on $\phi,q$, $\mathbf{g}$, and its derivatives as in \eqref{algebraic-constraints}, we infer that statements (1) \textit{and} (2) \textit{hold equally for $C_a(\phi,q)$}.

Let us first explain the need for the real extension.  If a function is
defined only on $\calI$, it is essentially a sequence, and a sequence can
be chosen to have any desired pattern of small or vanishing values.  No
counting theorem can distinguish such a sequence from an arbitrary collection of values. The extension to a real domain says that the discrete values are
samples of an underlying function of continuous variables.  This is a mild
assumption in many examples.  A coupling of the form $g(\phi,q)=P(\phi,q)$,
with $q\in\mathbb Z^K$ and $P$ a polynomial, extends immediately to a continuous $g(\phi,x)=P(\phi,x)$, with $x\in\mathbb R^K$. More generally, in many string theory effective field theories, one indeed finds that 
integer vectors of charges, fluxes, or ranks often enter polynomially, rationally, or through a fixed system of differential equations whose
coefficients depend algebraically on the discrete data.

Let us now spell out the second assumption in more detail.  The precise
mathematical meaning of ``tame'' in our context is the assumption that the functions and domains under consideration 
are definable in an o-minimal
structure $\mathfrak{S}$.  Thus the graphs of the functions \(g_n\) and \(C_a\), after
the extension \eqref{eq:real-extension}, are required to be definable
sets in $\mathfrak{S}$.  We recall the basic definitions in Appendix
\ref{app:ominimality}; here we only recap some consequences to give the reader an 
intuition for this framework.
Definable sets are closed under finite Boolean operations and under
projections, admit finite cell decompositions, and have a well-behaved
dimension theory. In one dimension, definable sets are just finite unions of
points and intervals. In particular, a definable function cannot
oscillate infinitely often on a compact interval.  This is the precise
sense in which tameness excludes the possibility that the values of
\(\mathbf g(\phi_*(q),q)\) are arranged in an arbitrary way as the integer
input \(q\) is varied.

This condition is stable under the operations that appear in the
elimination of the scalar fields.  Indeed, since the constraints \eqref{algebraic-constraints} are
definable, the incidence set
\beq
        \mathcal M_D
        =
        \{(\phi,x)\in S\times D:\ \mathbf{C}(\phi,x)=0\,\}
        \label{eq:def-incidence}
\eeq
is definable, and so are its projections to the $x$-coordinates.
Moreover, on any definable domain on which the solutions of $\mathbf{C}=0$ are
isolated and nonsingular, the o-minimal implicit-function theorem gives,
after possibly decomposing the domain into finitely many definable cells,
definable solution branches  $\phi=\phi_{*,\ell}(x)$.
On such a branch the eliminated coupling
\beq
        \mathbf g_{*,\ell}(x)
        =
        \mathbf g(\phi_{*,\ell}(x),x)
        \label{eq:def-eliminated}
\eeq
is again definable.  This is the qualitative input needed in order to
place the counting problem in tame geometry.

For the quantitative statements below, however, definability in an o-minimal structure is
not quite enough.  It says that the relevant sets are tame, but it does
not measure how complicated their defining data are.  We therefore assume
a stronger condition: on the domains used in the effective theory, the
couplings and constraints have finite tame complexity in the sense of
sharp o-minimality \cite{BinyaminiNovikovICM,BinyaminiNovikovZackSharp}. We summarize the relevant definitions in Appendix
\ref{app:sharpominimality}.  Intuitively, a sharply o-minimal structure
refines ordinary tameness by assigning to definable sets and functions a
pair of integers $(F,D)$, called format and degree.  The degree is the part of the complexity that
behaves analogously to the degree of an algebraic equation, while the
format records the non-polynomial data, such as the number of variables,
the number of auxiliary functions, the number of equations, or the number
of charts in a presentation.  The essential point is that the basic
operations of logic and geometry, such as intersections, complements,
products, and projections, change $F$ and $D$ in a controlled way.
Thus, if the functions $g_n$ have
bounded tame complexity, then the sets produced from them in the counting
problem have controlled complexity as well. The assertion that the structure has sharp derivatives also allows us to control the complexity of $\partial_{\phi^i}g_n$. Throughout the remainder of this work, we always assume that the sharply o-minimal structure has sharp derivatives even if not stated explicitly. Since sharp o-minimality was only introduced recently, there are still 
very few known examples of such structures $\mathfrak{S}$. These examples depend on 
constructing and controlling differential equations, and in 
Section~\ref{sec:diff-eq-couplings} we discuss how such equations can provide sufficient control in our setting.

Let us comment on the physical status of these assumptions.  We do
not claim that an arbitrary bottom-up effective action has such a
presentation.  Rather, the assertion is expected to hold for effective
theories that arise from quantum gravity, as suggested by the tameness conjecture of \cite{Grimm:2021vpn} and the finite
complexity conjectures of \cite{Grimm:2026haa}.  In the present paper we only use a local version
of this expectation: on each specified effective field theory domain, the
coupling functions and constraints relevant for the counting problem are
assumed to admit a description of finite tame complexity.  A global
statement would require a finite covering by such domains, possibly in
different duality frames.\footnote{Note that a way how to globally treat general field spaces with a Riemannian metric is to embed them isometrically into $\mathbf{R}^n$. That the image is a tame set is a non-trivial condition on the allowed metrics \cite{Grimm:2025lip}. Consistent with the proposals of \cite{Delgado:2024skw}, it was suggested in \cite{Grimm:2025lip} that this tame embeddability is a UV constraint from quantum gravity.}  This local formulation is sufficient for the
arguments below, and the local descriptions can in principle be glued 
together to obtain a global picture.

\subsection{Controlling couplings with differential equations}
\label{sec:diff-eq-couplings}

Section~\ref{sec:tameness-assumptions} formulated the required control of
the coupling and constraint functions in the language of sharp
o-minimality.  That language is useful because it is stable under the
geometric operations needed later, but it can obscure where the control
comes from in concrete examples.  A more familiar source is a finite
system of differential equations.  The important qualification is that
the mere existence of a differential equation is not enough.  The
equations, the selected solution branch, and the domain on which it is
used must all admit a description whose complexity is bounded uniformly
in the microscopic data.

To begin with, we give a simple example using a special function with parameters. More precisely, let us assume that a coupling is given by the Gauss hypergeometric function
\beq 
        g(\phi,q)={}_2F_1(a(q),b(q);c(q);\phi),
        \label{eq:hypergeom-example}
\eeq
where $q\in\mathbb Z^K$, $\phi \in (-\infty,1)$, and $a(q),b(q),c(q)$ are algebraic or rational
functions of $q$. If $q$ is replaced by a real vector $x$, this
becomes a family
$g(\phi,x)={}_2F_1(a(x),b(x);c(x);\phi)$.
For fixed parameters $a,b,c$, we can define $g$ as a solution of the 
hypergeometric differential equation
\beq
 \phi(1-\phi)\frac{\partial^2 g}{\partial\phi^2}
 +\big(c-(a+b+1)\phi\big)\frac{\partial g}{\partial \phi}
 -ab\,g=0\ .
 \label{eq:hypergeom-de}
\eeq
Away from the singular points of the equation, setting $f_1=g$ and
$f_2=\partial_\phi g$ rewrites
\eqref{eq:hypergeom-de} as
\beq
        \partial_\phi f_1=f_2,
        \qquad
        \partial_\phi f_2=
        \frac{a b f_1-
        [c-(a +b+1)\phi]f_2}
        {\phi(1-\phi)} .
        \label{eq:hypergeom-first-order}
\eeq
Thus every higher $\phi$-derivative is generated from a fixed finite
collection of functions by algebraic operations.  The parameter
dependence also enters through the fixed maps $a(x),b(x),c(x)$.  This is the type of finite
differential structure we want to exploit. Definability questions for
hypergeometric functions have been studied, for example, in
\cite{bianconi2016some,Douglas:2022ynw}.  It should be stressed, however, that the differential equation \eqref{eq:hypergeom-de} does not by itself establish a uniform bound on tame complexity. To do so, one must also control the coefficients and the specific domain under consideration. 
The effective o-minimal structure $\bbR_{\rm LN,exp}$
\cite{binyamini2024lognoetherianfunctions}, conjectured to be sharply
o-minimal, provides a possible setting where this can be done explicitly.

We now formulate the general setup.  Let us consider points  
$(\phi,x)\in U\subset S\times D$, where $U$ is one of the domains used in the effective description and $s=\dim S$,
$n=\dim(S\times D)$.  For a multi-index
$\nu=(\nu_1,\ldots,\nu_s)$, let
\beq
        \partial_\phi^\nu
        :=\prod_{i=1}^{s}\partial_{\phi_i}^{\nu_i}\, ,
        \qquad |\nu|:=\sum_i\nu_i\ .
        \label{eq:multiindex-derivative}
\eeq
The order-$r$ jet of the coupling vector is
\beq
        J^r\mathbf g(\phi,x)
        :=\bigl(\partial_\phi^\nu g_n(\phi,x)\bigr)_
        {n,\,|\nu|\leq r}\ ,
        \label{eq:full-jet}
\eeq
which includes the functions $g_n$ for $\nu=0$. This derivative vector was already introduced in \eqref{algebraic-constraints}, where we demanded that $C_a$ is algebraic in the entries of $J^r \mathbf{g}$ for some $r$. 
The graph of the jet
is
\beq
        \Gamma_r(\mathbf g)
        :=\Big\{\bigl(\phi,x,J^r \mathbf{g}(\phi,x)\bigr): (\phi,x)\in U\Big\}
        \subset U\times\mathbb R^{N_r}\,,
        \qquad
        N_r=\ncoup\binom{s+r}{r}\ .
        \label{eq:full-jet-graph}
\eeq 

We now assume that the functions $g_n$ have a \textit{finite algebraic differential presentation}. By this we mean that they arise as a specified solution of the differential equations
\beq \boxed{ \quad P_\lambda\bigl(\phi,x,J^{r_\lambda}\mathbf g(\phi,x)\bigr)=0\, ,
        \qquad \lambda=1,\ldots,L\ . \quad}
        \label{diff-eq}
\eeq
The polynomials $P_\lambda$ encode this fixed presentation and have an algebraic complexity that, as noted above, fits within the framework of tame geometry. More
explicitly, after passing to finitely many algebraic charts, possibly canceling denominators and introducing rational auxiliary functions, the resulting relations are polynomial in 
$\phi,x$, the jet entries, and auxiliary coordinates. The number of variables and the polynomial degree control the complexity of the differential equations. Inferring the tame complexity of its solutions is generally more involved as we will briefly discuss below.     

In fact, it is important to stress that the existence of algebraic differential
equations alone does not imply tameness of $\mathbf{g}$.  The functions $\sin y$ and
$\cos y$, for example, satisfy a polynomial first-order system on
$\mathbb R$, but their discrete infinite zero set is incompatible with
o-minimality.  They become tame only after restricting to suitable
domains. Controlling the tame complexity of a function therefore requires restrictions
on the form of the system and the domain. In the following, we describe a setting in which such control can be fully established and then comment on potential generalizations. 

\paragraph{Pfaffian functions.}
The model class in which this control is most explicit is the class of
Pfaffian functions.  We first introduce a slightly broader presentation.
Suppose that there are real-analytic auxiliary functions
$f=(f_1,\ldots,f_\ell)$ on $U$ such that
\beq
        g(y)=P(y,f_1(y),...,f_\ell(y))\ ,
        \label{eq:poly-in-basis-functions}
\eeq
where $P$ is a polynomial, and suppose that
\beq
        \partial_{y_i}f_j
        =P_{ij}(y,f_1,\ldots,f_\ell),
        \qquad
        i=1,\ldots,\dim U,\quad j=1,\ldots,\ell,
        \label{eq:noetherian-system}
\eeq
with polynomial right-hand sides.  This is a Noetherian differential
chain.  On a chart where a higher-order algebraic differential
equation in one variable can be solved for its highest derivative, it
can often be rewritten locally in this form after adjoining the lower
derivatives and any required algebraic branches as new functions.  For a
system of partial differential equations, the analogous conclusion
requires a finite-type system that controls all sufficiently high
derivatives and is closed under differentiation.  For instance,
\eqref{eq:hypergeom-first-order} is of
Noetherian type in the $\phi$ direction after the required rational
functions have been added to the chain.

A Pfaffian chain is a Noetherian chain with the additional triangularity
property
\beq
        \partial_{y_i}f_j
        =P_{ij}(y,f_1,\ldots,f_j),
        \qquad
        i=1,\ldots,\dim U,\quad j=1,\ldots,\ell\ .
        \label{eq:pfaffian-chain}
\eeq
A Pfaffian function is a polynomial $g(y)=P(y,f_1(y),\ldots,f_\ell(y))$
in the variables and chain elements.  If the degrees of the
$P_{ij}$ are at most $\alpha$ and the degree of $P$ is at most $\beta$,
then the tuple $(F,D)$ with $F=\dim U+\ell$, $D=\alpha+\beta$
provides the basic complexity data of the presentation. Polynomials have representations with 
$\ell=0$, while $e^y$ is a simple example requiring $\ell>0$, since
$\partial_y e^y=e^y$.  On $y>0$, the functions $1/y$ and $\log y$ can
also be placed in a Pfaffian chain, using
$(1/y)'=-(1/y)^2$ and $(\log y)'=1/y$.

The triangular structure has two important consequences.  First, it
leads to explicit finiteness theorems.  Khovanskii's theorem bounds the
number of nonsingular isolated common zeros of a system of Pfaffian
equations in terms of the number of variables, the length of the chain,
the degrees $\alpha$ and $\beta$, and the domain data; extensions control
the topology of sets defined by Pfaffian equalities and inequalities
\cite{Khovanskii1991,GabrielovVorobjov2004}.  This is a concrete version
of the statement that differential equations can control functional
complexity.
Second, differentiation preserves the same finite chain.  Indeed, using \eqref{eq:poly-in-basis-functions}, the chain rule, and \eqref{eq:pfaffian-chain}, we obtain that 
the derivatives of $g$ are themselves polynomials $Q_\nu$ in $y$ and the Pfaffian chain $f_j$, that is,
\beq
        \partial_y^\nu g=Q_\nu(y,f(y)),
        \qquad
        \deg Q_\nu\leq \beta+|\nu|(\alpha-1),
        \label{eq:pfaffian-jet-closure}
\eeq
for $\alpha\geq1$. 
Thus a finite derivative jet has a presentation with complexity growing in a controlled way with the jet
order. Since the chain length is finite, sufficiently many jet entries obey
algebraic relations whose complexity is controlled by the Pfaffian data
and the jet order.  

It has recently been shown that restricted Pfaffian functions \footnote{These functions are obtained by restricting a Pfaffian chain to a
bounded box and requiring that the chain extend real-analytically to a neighborhood of its
closure.} admit effective cell-decomposition results compatible with the sharp framework \cite{BinyaminiVorobjov2022,BinyaminiNovikovZackSharp}. For unrestricted Pfaffian functions, however, sharp o-minimality remains conjectural \cite{BinyaminiNovikovZackSharp}. Even if this conjecture is proved, it is important to stress that the triangularity in \eqref{eq:pfaffian-chain} is still restrictive. If a
second-order equation is rewritten using $f_1=g$ and
$f_2=\partial_\phi g$, then $\partial_\phi f_1=f_2$ depends on a later
member of the chain and is not triangular in this ordering.  Linear
differential systems with algebraically controlled coefficients,
including Gauss--Manin connections and many systems for Feynman
integrals, therefore arise more naturally as Noetherian rather than
Pfaffian systems. Their tame complexity theory is more challenging and is currently under investigation. The key step will be to establish the sharp o-minimality of the structure $\bbR_{\rm LN}$ generated by log-Noetherian functions. These functions cover 
a large class of holomorphic solutions of algebraic differential systems
with controlled singularities.  The expanded structure $\mathbb R_{\mathrm{LN},\exp}$ then contains horizontal
sections of regular flat connections and period maps of variations of Hodge
structures \cite{binyamini2024lognoetherianfunctions}. Extensions to irregular connections are also plausible, but require foundational work to identify appropriate o-minimal structures. In the following, we restrict attention to systems for which such tame-complexity bounds can be established, keeping the restricted Pfaffian setting as a motivating example.

\section{Special loci and the sparsity of exact zeros}
\label{sec:exact}

Having specified our general setting in Section~\ref{sec:cost}, we now want to investigate 
how imposing additional conditions on a coupling function changes the distribution of solutions. While we are eventually interested in small couplings, this section deals with the situation that a coupling or a polynomial combination of couplings is \textit{exactly} zero. There are various physical settings to which the following analysis naturally applies. For example, it can be applied to the distribution of Minkowski solutions satisfying 
\beq
    \partial_{\phi^a} V(\phi,q) =0 \quad \text{and}\quad V(\phi,q) = 0\ . 
\eeq
If the first condition localizes the solutions to isolated points $\phi_*^a(q)$, as discussed in Section~\ref{sec:discreteness}, the second condition is one further real condition on the vacuum energy. An analogous complex example is provided by the study of critical points of a holomorphic superpotential $W(\phi,q)$, where $\phi^a$ is now a complex field, and we demand
\beq
   \partial_{\phi^a} W(\phi,q) =0 \quad \text{and}\quad W(\phi,q) = 0\ .
\eeq
Assuming that the first condition fixes $\phi_*(q)$, the target is the complex equation $W(\phi_*(q),q)=0$.
Under the hypotheses made precise below, we will argue that solutions to such overdetermined systems either admit special properties or are very rare.

\subsection{Exact zeros, exact relations, and the counting problem}
\label{subsec:exact-incidence}

We are interested in effective field theories for which an entry of $\mathbf{g}(\phi,q)$, or a combination of its entries, vanishes after eliminating $\phi^a$ using the constraints $C_a(q,\phi)=0$. 
For a single real coupling $g_i$ this means that we consider couplings on the hyperplane
$g_i=0$. To capture the more general situation, i.e.~describing a mass degeneracy or a vanishing determinant, the target zero-locus might be described by polynomial equations
\beq \label{target-condition}
    \mathbf{P}(\phi,q) = 0\ ,\qquad  \mathbf{P}(\phi,q) = \big(P_1(\phi,q,J^r\mathbf{g}) \ , \ldots , P_{n_{\rm targ}}(\phi,q,J^r\mathbf{g}) \big)\ , 
\eeq
where the $P_{\alpha}$ are \textit{polynomials} in $\phi,q$ and $J^r \mathbf{g}$, and $n_{\rm targ}$ is the number of exact target equations in the problem. Accordingly, we denote the exact target locus by
\beq
  \begin{split} \cS_{0}^{\rm target}=
        \Big\{(\phi,q)\in S\times\cI:\ \
        &C_a(\phi,q)=0\,,\  a= 1,...,n_{\rm con}\ , \\
        &P_\alpha(\phi,q) = 0\, ,\  \alpha= 1,...,n_{\rm targ} \ \Big\}\ \\
         = \Big\{(\phi,q)\in S\times\cI:\ \
        &\mathbf{C}=0, \quad \mathbf{P}=0 \ \Big\}\ ,
        \label{eq:Sdelta-target}
  \end{split}
\eeq
where the index $0$ indicates that we are dealing with exact relations $P_\alpha=0$ and gets later replaced by a small number $\delta$. Equivalently, we can write $\cS_{0}^{\rm target}$ as
\beq 
    \cS_{0}^{\rm target} = \cM_\cI \cap \big\{\mathbf{P}=0 \big\}\ .
\eeq
Let us stress that if indeed $C_a=0$ localizes the solutions to isolated $\phi_*^a(q)$, then  $P_\alpha$ generically represent additional conditions that must be satisfied for the microscopic input $q \in \cI$.

We now set up the counting problem and introduce the number
\beq  \label{eq:counting-function}
   {\cal N}^{\rm target}_{0}(Q)
   :=\#\bigl\{\phi\in S:\ \exists q,\ H(q)\leq Q,
   (\phi,q)\in\cS^{\rm target}_0
 \bigr\}\ ,
\eeq
which counts the number of loci in $S$ at which the target condition \eqref{target-condition} is satisfied. Once again, if 
$\cM_\cI$ is a discrete set, then this is simply a counting of different points $\phi_*^a(q)$ for which a combination of the couplings vanishes exactly. Note that clearly $ {\cal N}^{\rm target}_{0}(Q) \leq  {\cal N}^{\rm all}(Q)$, where ${\cal N}^{\rm all}(Q)$ was introduced in \eqref{def-Nall} and  counts solutions only satisfying $C_a=0$, including their multiplicity in $q$. 

We can already indicate the expectation that will guide the remaining parts of this
section.  The central distinction is between target zeros which are
\emph{protected} by a relation on a special locus and target zeros which
occur at generic points of the microscopic parameter space.  A relation is
protected if it is not merely satisfied by an accidental choice of
discrete data, but is forced by an additional structure of the coupling
functions themselves as we discuss in Section~\ref{subsec:special-definition}.  
This additional structure may be an ordinary symmetry but also
can be of more general origin. 
We will call the
corresponding loci \emph{special loci}.  They have to be separated from the generic part of the counting problem, because they can support
exact relations at exponentially lower cost.

\begin{figure}[h!]
\centering
\begin{tikzpicture}[
    scale=0.82,
    >={Latex[length=2mm]},
    axis/.style={->,line width=0.5pt,draw=gray!70},
    gridline/.style={draw=gray!45,line width=0.35pt},
    latticept/.style={circle,fill=gray!75,inner sep=1.2pt},
    cutoff/.style={draw=purple!80!black,line width=0.75pt},
    target/.style={draw=blue!85!black,line width=1.15pt}
  ]

  \draw[axis] (0,-0.35) -- (5.05,-0.35)
        node[right,black] {$x_2$};
  \draw[axis] (0,-0.35) -- (0,3.65)
        node[above,black] {$x_1$};

  \draw[cutoff] (-0.15,-0.15) rectangle (4.2,3.2);
  \node[anchor=south east, purple!80!black] at (4.15,3.2)
        {\scriptsize $H(q)\leq Q$};

  \foreach \x in {1,2,3,4}{
     \draw[gridline] (\x,-0.15) -- (\x,3.35);
  }
  \foreach \y in {0,1,2,3}{
     \draw[gridline] (0,\y) -- (4.9,\y);
  }

  \foreach \x in {0,1,2,3,4}{
    \foreach \y in {0,1,2,3}{
      \node[latticept] at (\x,\y) {};
    }
  }

  \draw[target]
    (0.35,-0.85)
    .. controls (0.48,0.45) and (0.78,1.25) .. (1.28,1.68)
    .. controls (1.78,2.10) and (2.45,2.08) .. (3.20,2.18)
    .. controls (4.05,2.28) and (4.55,2.75) .. (4.85,3.55);

  \node[blue!85!black,anchor=west] at (4.87,3.45)
        {$\mathcal S^{\rm target}_{0, \text{cont}}$};

  \node[anchor=west] at (2.35,-0.82)
        {\scriptsize $\mathcal I=\mathbb Z^2$};

\end{tikzpicture}
\caption{
Continuous relaxation of the exact target condition.  After eliminating
$\phi=\phi_*(q)$, the discrete input
$q$ is replaced by continuous variables $x\in\mathbb R^2$ to obtain a target locus
$\mathcal S^{\rm target}_{0,\text{cont}}\) defined by
$P(\mathbf{g}(\phi_*(x),x))=0$.  The Pila-Wilkie theorem describes how often this locus
hits an integer (or rational) lattice, \(x=q\in\mathcal I=\mathbb Z^2\), within
the height cutoff \(H(q)\leq Q\).}
\label{fig:continuous-target-lattice}
\end{figure}
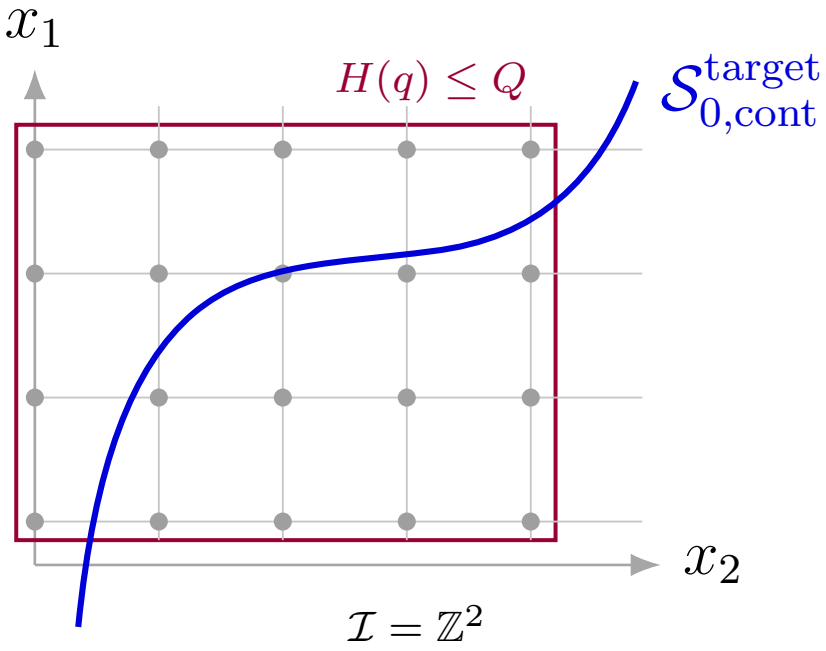

The heuristic reason for this separation is the same one that underlies
the famous Pila--Wilkie counting theorem \cite{PilaWilkie2006}.  Suppose that the set
defined by the constraints and target equations is definable in a tame
structure as discussed in Section~\ref{sec:tameness-assumptions} (see figure~\ref{fig:continuous-target-lattice} for an illustration).  Then the theorem says that rational points of bounded height
on the transcendental part of such a set grow more slowly than any
positive power of the height.  In the present language this suggests that,
after removing the algebraic or protected  part, one should expect
\beq \label{PW-scaling}
   {\cal N}^{\rm nonsp}_{0}(Q)
   \leq C_\epsilon Q^\epsilon
   \qquad \text{for every } \epsilon>0\ ,
\eeq
where $\cN_0^{\rm nonsp} (Q)$ is $\cN_0^{\rm target}(Q)$, defined in \eqref{eq:counting-function}, away from the special loci and will be introduced more carefully below.   
Thus, away from special loci, exact target zeros should be extremely
sparse.  In settings in which the relevant coupling functions admit a
representation of finite tame complexity, we will argue for a sharper
expectation: the remaining generic count should grow at most
polylogarithmically with the
height cutoff $Q$.  The underlying mechanism is transcendentality: a
generic collection of functions and their derivatives does not satisfy
the additional algebraic relation required by $P_\alpha=0$, except at a
very sparse set of background locations.

On some special loci the functions $\mathbf g$ will become simpler, while still preserving some transcendentality.
The same sparsity mechanism can then be applied within this special locus.
This changes whenever the restriction ensures that the functions become algebraic, rational, or polynomial in the remaining
variables. In this case, the target equations become ordinary algebraic incidence
conditions and the count can be polynomial in $Q$, with
an exponent governed by the dimension of the resulting algebraic family
and by the chosen height.  This is the taxonomy we will use below:
\begin{center}
\boxed{\ 
\begin{minipage}{0.95\linewidth}\textit{Geometry constrains arithmetic: abundant exact zeros should be
explained by protected special loci, while away from such loci exact zeros
should be sparse.}
\end{minipage}\  }
\end{center}

\subsection{Special loci and the failure of generic transcendentality}
\label{subsec:special-definition}

We now make precise the protected loci anticipated in
Section~\ref{subsec:exact-incidence}. The guiding idea is that a relation
among the couplings is protected when it is forced by a
positive-dimensional structural sector of the effective theory, rather than
by an accidental arithmetic choice of $q$. Such a sector can arise in two
closely related ways. Upon restriction to a locus, the coupling and
constraint functions may acquire algebraic relations that are absent
generically. Alternatively, the relevant family may already be
algebraically supported, so that no new relations arise upon restriction,
but transcendentality is absent from the outset. We regard both possibilities
as \textit{special loci} and refer to their defining feature as a
positive-dimensional \emph{failure of generic transcendentality}.

Special loci are defined \emph{before} the scalar fields are eliminated,
on the continuum domain $U\subset S\times D$. Neither the background
equations $C_a=0$ nor a later target $P_\alpha=0$ enter the definition, since both sets of conditions are assumed to be algebraic in $(\phi,x,J^r\mathbf g)$. Thus their transcendental dependence on $(\phi,x)$ is included
through the same source as that of the couplings. The positive-dimensional
special loci will be analyzed by studying the behavior of $(J^r\mathbf g)$.
This construction is inspired by the counting
theorem of \cite{BinyaminiHirataKohnoKawashimaSalant2026}, which is recalled in
Section~\ref{subsec:sparsity-exact}.
It will also naturally extend to 
well-known ways of reducing transcendentality, such as reducible differential equations, reduced monodromy
or differential Galois groups, Hodge loci, ordinary symmetries, as we discuss below.

\paragraph{\textcolor{black}{The reduced jet graph.}}

Consider as in Section~\ref{sec:diff-eq-couplings} the couplings
$\mathbf g$ on an EFT domain $U\subset S\times D$, with a controlled
finite differential presentation. We work on connected coordinate charts
and keep all coordinates $(\phi,x)$. With $J^r\mathbf g$ denoting
only scalar derivatives as in \eqref{eq:full-jet}, set
\beq
 \begin{split}
 j_r:U&\longrightarrow\mathbb R^{N_r^{\rm red}},\qquad
 (\phi,x)\longmapsto(\phi,x,J^r\mathbf g(\phi,x)),\\[.1cm]
 X_r^{\rm red}&:=j_r(U),\qquad N_r^{\rm red}=\dim U+N_r .
 \end{split}
 \label{eq:reduced-jet-map}
\eeq
The constraints, although generally transcendental in
$(\phi,x)$, are algebraic in these graph coordinates by
\eqref{algebraic-constraints}.

We now incorporate the algebraic relations obeyed by
$(\phi,x,J^r\mathbf g(\phi,x))$ throughout $U$ by introducing
the algebraic jet space
\beq
 A_r:=\overline{X_r^{\rm red}}^{\,\rm Zar}
       \subset\mathbb C^{N_r^{\rm red}} .
 \label{eq:zariski-dense-graph}
\eeq
Here the \emph{Zariski closure} is the smallest complex algebraic set
containing the graph: it is the common zero set of all polynomials
$P$ for which
\beq
  P(\phi,x,J^r\mathbf g(\phi,x)) = 0
\eeq
holds identically on $U$. It therefore incorporates
the generic differential equations \eqref{diff-eq}
insofar as they give relations among the retained jet
entries, and any further algebraic identities of the selected solution.
Relations holding only on a proper sublocus are not generic identities.
We use $A_r$ as the algebraic ambient space, while retaining the full
jet \eqref{eq:reduced-jet-map}.
The term \emph{reduced jet graph} thus refers to
accounting for generic identities in the ambient space, rather than
discarding jet coordinates. We introduce
\beq
 d_r:=\dim_{\mathbb R}X_r^{\rm red}=\dim U,\qquad
 c_r:=\dim_{\mathbb C}A_r-d_r .
 \label{eq:reduced-dimensions}
\eeq
Equivalently, $c_r$ is the maximal number of jet entries
that are algebraically independent over the base coordinates
$(\phi,x)$. Generically, the remaining entries are algebraic over
these, although eliminating them need not be regular everywhere on
$U$. Independent generic relations therefore lower $c_r$ relative
to treating all jet entries as unconstrained.
These notions are introduced before choosing a target $P_\alpha=0$
or solving the background equations $\mathbf C=0$, so neither set of conditions enters this dimension count.

\paragraph{\textcolor{black}{Special loci.}}
To distinguish variation in the scalar coordinates
$\phi$ from changes in microscopic labels $x$, we use
the coordinate projection
\beq
 \pi_S:X_r^{\rm red}\longrightarrow S,\qquad
 (\phi,x,J^r\mathbf g)\longmapsto\phi .
 \label{eq:scalar-projection}
\eeq
For a definable set $X\subset\mathbb R^N$ with this
projection and an integer $k\geq0$, define\footnote{This
is a projected version of the algebraic-support condition in
\cite{BinyaminiHirataKohnoKawashimaSalant2026}.}
\beq
 \begin{split}
 X^k_{{\rm alg},S}:=\bigl\{p\in X:\ &\exists\,W\subset\mathbb C^N
       \text{ algebraic},\quad \dim_{\mathbb C}W\leq k+1,\\
 &\dim_{\mathbb R}\pi_S(X\cap W\cap B_\epsilon(p))\geq1
       \text{ for all sufficiently small }\epsilon>0\bigr\}.
 \end{split}
 \label{eq:kalg-part}
\eeq
Here $B_\epsilon(p)$ is an ambient Euclidean ball.
The condition requires the local intersection with $W$
to have positive-dimensional projection to $S$; algebraic curves
obtained solely by varying microscopic parameters do not suffice.
The coefficients of $W$ may be arbitrary complex numbers. Set
\beq
 \mathfrak A_r(U):=
 (X_r^{\rm red})^0_{{\rm alg},S}\ \cup\!
 \bigcup_{0\leq k<c_r}(X_r^{\rm red})^k_{{\rm alg},S} .
 \label{eq:reduced-algebraic-support}
\eeq
The cutoff is strictly $k<c_r$.
When $c_r=0$, the indexed union is empty. The separate
$k=0$ term retains algebraic curves in the graph with nonconstant
scalar projection, ensuring that purely algebraic scalar families
remain special. For $c_r>0$, this term is already contained in the union.
We then define:

\begin{center}
\boxed{\
\begin{minipage}{0.95\linewidth}
\vspace*{.1cm}
\textbf{Special loci.}\ For each selected jet order $r$, define
\beq
 \cS_r^{\rm special}(U):=j_r^{-1}(\mathfrak A_r(U))\subset U .
 \label{eq:special-locus-definition}
\eeq
A definably connected locus $\cZ\subset U$ with
positive-dimensional scalar projection is called \emph{$r$-special}
if it lies in this set. The full special set
$\cS^{\rm special}\subset S\times D$ is the union of these preimages
over the fixed finite collection of jet orders and EFT charts.
\vspace*{.2cm}
\end{minipage}\ }
\end{center}

An isolated exact solution
is excluded only when its graph point lies on the prescribed support and there is no notion of `special point' included in this definition.
Likewise, the constraint surface $\cM_D$ of \eqref{eq:def-incidence}
is not special merely because $\mathbf C=0$ is algebraic in graph
coordinates. These equations select backgrounds, whereas specialness
concerns the graph before they are imposed.

Let us consider the example $g(\phi,x)=x e^\phi$, which makes the projection condition
transparent. At fixed $\phi$, varying $x$ traces an algebraic line,
which does not qualify. At $x=0$, however, $g$ and all its scalar
derivatives vanish while $\phi$ varies, giving an algebraic line
with nonconstant scalar projection. This locus is special.
The criterion concerns the selected tuple: if the observable
$e^\phi$ is also retained, setting $x=0$ no longer removes its
transcendence and need not be special. Similarly, adding derivatives
can change specialness at a given order. 
Purely algebraic scalar families are special, and illustrate the implication of having the ordinary algebraic
part in \eqref{eq:reduced-algebraic-support}. For example, let $\phi,x\in\mathbb R^2$ and
\beq
 g(\phi,x)=\phi_1^2,\qquad
 C_i(\phi,x)=\phi_i-x_i=0,\qquad i=1,2 .
 \label{eq:tautological-algebraic-branch}
\eeq
Now $X_0^{\rm red}=\{(\phi_1,\phi_2,x_1,x_2,\phi_1^2)\}$,
so $\dim A_0=d_0=4$ and $c_0=0$. Fixing $x$ and $\phi_1$ leaves
an algebraic line along the scalar $\phi_2$ through every point.
The whole domain is special. Imposing  $x=q$ gives $\phi=q$;
the inputs $q=(0,n)$ satisfy $g=0$ and give order $Q$ distinct scalar
locations at height at most $Q$, which is not in accordance with the sparsity claims made below. Such algebraically supported families
require their own algebraic or Diophantine analysis. Algebraic scalar
spectators likewise remain genuine scalar directions and can make an
off-special statement vacuous.

\paragraph{\textcolor{black}{Relation jumps.}}

Special loci often arise through additional algebraic relations upon
restriction. A useful sufficient test is the following. Let
$\cZ\subset U$ be a connected locus of
codimension $\ell$, with $m=d_r-\ell>0$, and suppose that its
projection to $S$ has positive dimension. Since all base coordinates remain in the graph,
$\dim_{\mathbb R}j_r(\cZ)=m$. Suppose the scalar jets acquire
relations beyond the generic identities encoded in $A_r$. Their
independence is a statement about actual dimensions:
\[
 W:=\overline{j_r(\cZ)}^{\,\rm Zar}\subset A_r,\qquad
 \dim_{\mathbb C}W=\dim_{\mathbb C}A_r-\ell-e=m+c_r-e,
 \qquad e\geq1 \ ,
\]
where $e$ measures excess codimension. Intersect $W$ with the complexification of a
generic real affine linear space of codimension $m-1$ through a
regular graph point. Choose it transverse to the restricted graph
with its remaining tangent direction projecting nontrivially to $S$.
The graph intersection is locally a scalar-moving curve, supported
by an algebraic set of dimension at most $k+1$, where
\beq
 k=c_r-e,\qquad 0\leq k<c_r .
 \label{eq:excess-to-k}
\eeq
The lower bound follows from $\dim W\geq m$. This verifies
\eqref{eq:kalg-part} on the regular locus just described.
The new relations must therefore be \emph{dimension-lowering},
and changes in the microscopic parameters at fixed scalar fields are not sufficient.

The strength of the jump can also be expressed as a
\emph{transcendence defect}. On the chosen regular algebraic branches,
let $K_U$ and $K_{\cZ}$ be the fields of algebraic functions of
their base coordinates, formed separately on $U$ and $\cZ$. Then
\beq
 \begin{split}
 \Delta_r(\cZ)&=
 \trdeg_{K_U}K_U(J^r\mathbf g)
 -\trdeg_{K_{\cZ}}K_{\cZ}((J^r\mathbf g)|_{\cZ})\\
 &=c_r-\bigl(\dim_{\mathbb C}W-\dim_{\mathbb R}\cZ\bigr).
 \end{split}
 \label{eq:transcendence-defect}
\eeq
For the relation jump above, $\Delta_r(\cZ)=e>0$ measures the
loss of algebraic independence and implies specialness under the
stated projection and regularity assumptions. In particular,
$\Delta_r(U)=0$ by construction. An algebraic graph can nevertheless
be special through an algebraic $\phi$-dependence.

\paragraph{Reduced differential equations.} A lower-order differential equation for a selected
coupling or period provides a concrete instance of the preceding
relation-jump criterion. Suppose that $g$ generically obeys a minimal
linear equation $\cD^{(r)}g=0$ with algebraic coefficients, and that
its tangential restriction to an algebraic locus $\Ssp$ is well
defined, with
\beq
        \cD^{(r)}\big|_{\Ssp}
        =
        \cD^{(r-s)}_{\Ssp}\,\cD^{(s)}_{\Ssp},
        \qquad
        \cD^{(s)}_{\Ssp}g=0,
        \qquad s<r\ .
        \label{eq:lower-order-equation}
\eeq
If this lower-order equation produces a positive
excess $e$ for the retained scalar jets, the criterion
\eqref{eq:excess-to-k} makes the regular parts of $\Ssp$ special
wherever their scalar projection has positive rank.

The Appell function $F_1$ illustrates a relation appearing upon
restriction. For
$g=F_1(a;b_1,b_2;c;\phi_1,\phi_2)$, on the standard branch
holomorphic near the diagonal, the generic rank-three system
contains the equation
\beq
(\phi_1-\phi_2)\,\partial_{\phi_1}\partial_{\phi_2}g
=b_2\,\partial_{\phi_1}g-b_1\,\partial_{\phi_2}g\ .
\eeq
Off the diagonal this determines the mixed derivative;
on $\phi_1=\phi_2$ it instead gives the first-order relation
$b_2\partial_{\phi_1}g=b_1\partial_{\phi_2}g$.
For $(b_1,b_2)\ne(0,0)$, if
$g,\partial_{\phi_1}g,\partial_{\phi_2}g$ are generically
algebraically independent over the base, this yields a positive
excess and makes the diagonal special at order one.
The singularity of the derivative-recovery formula is therefore
essential, even though the selected solution is regular there.
The restricted function is
\beq
 F_1(a;b_1,b_2;c;\phi,\phi)
 ={}_2F_1(a,b_1+b_2;c;\phi),
\eeq
which satisfies the second-order Gauss equation.
For further examples of such reductions in GKZ differential systems, see
\cite{Grimm:2024tbg,Britto:2026qjn}.

Termination gives a second, parameter-space reduction. For the
Gauss family \eqref{eq:hypergeom-example}, with parameters
$a(x),b(x),c(x)$ algebraic in the microscopic coordinates,
the algebraic loci $a(x)=-n$ or $b(x)=-n$,
$n\in\Z_{\geq0}$, make the selected solution a polynomial of degree
at most $n$ in $\phi$, away from poles in $c$.
At fixed $x$, its graph and every finite scalar-jet graph are then
algebraic curves with nonconstant scalar projection.
These sectors are therefore special already at order zero.
Termination of one solution need not make the entire solution
space algebraic \cite{BeukersHeckman1989}.

Hodge loci provide a geometric realization of
additional relations. For a polarizable integral variation of Hodge
structure over a smooth complex quasi-projective base, their
components are algebraic by the theorem of Cattani, Deligne and
Kaplan \cite{CattaniDeligneKaplan1995,BakkerKlinglerTsimerman2020}.
Additional Hodge tensors impose algebraic conditions on the full
period data, not necessarily linear in individual periods.
They yield special loci in the present sense when these conditions
produce a positive excess for the selected scalar jets on regular
parts with positive-rank scalar projection. Such Hodge loci have been studied intensely in the recent mathematical literature, see in particular \cite{BaldiKlinglerUllmo2021}.

\paragraph{Linear differential equations and differential Galois groups.}
For linear systems the mechanism acquires a group-theoretic form. On a
one-dimensional slice write
\beq
        \frac{\dd Y}{\dd z}=A(z)Y\ ,
        \label{eq:firstorder}
\eeq
with $Y$ a fundamental solution matrix and $A$ having entries in a
differential field $K$ of characteristic zero with algebraically closed
field of constants. Assume that $K(Y)/K$ is a Picard--Vessiot extension,
so that no new constants are adjoined. The differential Galois group
$G_{\rm diff}$ is the algebraic group of differential automorphisms
of $K(Y)$ fixing $K$. It acts by constant invertible matrices
$Y\mapsto YM$ preserving all algebraic relations over $K$, and
Kolchin's theorem gives
\beq
        \trdeg_K K(Y)=\dim G_{\rm diff}\ .
        \label{eq:pv}
\eeq
A decrease of $\dim G_{\rm diff}$ therefore measures a loss of
algebraic independence for a fundamental set of solutions over
the corresponding differential base field. To obtain a positive
defect \eqref{eq:transcendence-defect}, this loss must also occur
for the selected scalar jets over their algebraic base. In particular, a
calculation with the parameters $x$ fixed does not by itself
control transcendence in $x$. If the locus satisfies
the algebraicity and scalar-projection assumptions of
\eqref{eq:excess-to-k}, an actual excess $e\geq1$ then implies
specialness. For a system over $\mathbb C(z)$ with only regular
singular points, $G_{\rm diff}$ is the Zariski closure of its
monodromy group. At irregular singularities, the corresponding
local description also requires formal monodromy, exponential
tori and Stokes matrices.

\paragraph{Ordinary symmetries.}
Ordinary symmetries give the most familiar protected relations.  Let
$y=(\phi,x)\in S\times D$ denote the background data, with $x=q$ at the
physical discrete points, and let $\Psi$ denote the dynamical fields.  A
symmetry element $h$ acts on both, and we assume that its action on the
microscopic data extends to a definable action on $D$.  Covariance of the
effective action, $\Gamma_{\rm eff}[h\!\cdot\!\Psi;h\!\cdot\!y]
=\Gamma_{\rm eff}[\Psi;y]$, relates the theories at two \emph{different}
backgrounds when $h\cdot y\neq y$; the symmetry is unbroken only on the
fixed locus $h\cdot y=y$, up to the gauge or duality identifications
defining the physical background.  Writing part of the effective action as
$\sum_A g_A(y)\mathcal O_A(\Psi)$ with
$\mathcal O(h\cdot\Psi)=R_{\mathcal O}(h)\mathcal O(\Psi)$, covariance
forces the couplings into the dual representation,
\beq
        \mathbf g(h\!\cdot\!y)=R_g(h)\mathbf g(y),
        \qquad R_g(h)=R_{\mathcal O}(h)^{-T}\ ,
        \label{eq:coupling-covariance}
\eeq
so that on the fixed locus
\beq
        \bigl(R_g(h)-\mathbf 1\bigr)\mathbf g(y)=0\ .
        \label{eq:fixed-locus-couplings}
\eeq
A coupling on which some element of the unbroken stabilizer acts with an
eigenvalue different from one must vanish; an exchange symmetry imposes
$g_1=g_2$; a nonabelian symmetry enforces selection rules, degeneracies,
or block forms.  Coordinates transverse to the fixed locus act as
symmetry-breaking spurions, the usual origin of technical naturalness near,
but not exactly on, the locus.  A discrete change of $q$ need not admit the
same small-deformation reading.

For a positive-dimensional fixed locus the constraints propagate to the
tangent jets. In geometric applications this can be encoded by a single-valued
flat endomorphism $T$ defined over the base field: if
\beq
        \nabla T=0,
        \qquad T\Pi=\lambda\Pi
        \quad\text{on }\cZ,
        \label{eq:horizontalT}
\eeq
with $\lambda$ constant along $\cZ$, then
\beq
        (T-\lambda)\,
        \nabla_{v_1}\cdots\nabla_{v_k}\Pi=0,
        \qquad k\geq0,\quad v_i\in T_\phi S,\quad (v_i,0)\in T_y\cZ\ ,
        \label{eq:Ttower}
\eeq
so the tangent jet tower stays in the same symmetry sector, and monodromy
and differential Galois group along $\cZ$ lie in the centralizer of $T$.

If an algebraically encoded fixed-locus component $\cZ$ has
positive-rank scalar projection and
\eqref{eq:fixed-locus-couplings} produces an actual excess
$e\geq1$ for the selected coupling graph, then
\eqref{eq:excess-to-k} makes its regular part special at order zero.
Equation~\eqref{eq:Ttower} supplies the corresponding higher scalar-jet
relations, with microscopic data held fixed. Algebraicity of a fixed
locus is automatic for an algebraic action; for a merely definable
action it must be checked. Generic selection rules are already encoded
in $A_r$, and a symmetry-fixed zero need not lower the transcendence
of the whole selected tuple. An isolated fixed point supplies no
scalar-moving support by itself, though it may lie on other special
support. Conversely, differential reduction or an algebraic ruling
can be special without an ordinary symmetry of the low-energy
Lagrangian. The criterion of 't Hooft thus provides a mechanism for
specialness when the stated geometric conditions hold, rather than
an unconditional equivalence.

\subsection{Sparsity of exact zeros}
\label{subsec:sparsity-exact}

We now count distinct scalar locations $\phi_*(q)$
admitting an exact target solution away from the special loci of
Section~\ref{subsec:special-definition}, with $H(q)\leq Q$. 
As in \eqref{eq:counting-function}, several inputs yielding the same scalar location contribute only once. Here we also
require a nonspecial representative.
Gauge and duality redundancies are removed in the fixed
presentation, and the continuum special set is defined before
restricting to the physical points $x=q$.

\paragraph{Exact zero set-up.} We focus on isolated nonsingular solutions $\phi_*(q)$ of
$C_a=0$, with $\ncon=\dim S$.
We work on a fixed finite collection of EFT charts
$U\subset S\times D$, choosing a finite jet order $r$ sufficient to
encode the constraints and target equations algebraically.\footnote{We assume that the selected jet graph is $C^1$, that $A_r$ is smooth
of the dimension used in $c_r$ at the counted graph points, and that the scalar Jacobian of $\mathbf C$ is nonsingular
after substituting the selected couplings and their jets. Algebraic
branches and denominators are treated on fixed regular charts as in
Appendix~\ref{app:exact-proof}.}
The crucial requirement is that the
\textit{target equations must impose a genuinely additional algebraic
condition} at each fixed input $x=q$.
To explain this condition, regard the jet entries
$\mathbf{z} = (\phi,x,\mathbf{u})$ as formal coordinates in $A_r$, whose values on the graph
are $\mathbf u =J_\phi^r\mathbf g$. Now define
\begin{align}  \label{eq:target-incidence}
 B_q&:=\bigl\{\mathbf{z}\in A_r:
        x=q,\ \mathbf C(\mathbf{z})=0\bigr\}\, ,\\
 V_q&:=\bigl\{\mathbf{z}\in A_r:\  x=q,\ \mathbf C(\mathbf{z})=0\ ,\  
        \mathbf{P}(\mathbf{z})=0 \bigr\}\ . \nonumber
\end{align}
Although $\mathbf C=0$ fixes the physical
scalar fields locally, the same equations in $A_r$ can leave algebraic
freedom in the formal scalar and jet data. We require that at least
one $P_\alpha$ does not vanish identically on the local algebraic branch after imposing
$x=q$, $\mathbf C=0$, and the generic jet identities. Formally, this leads to the condition
\beq \label{extra-cond}
   \text{dim}_{\mathbb C,p} V_q\ <\  \dim_{\mathbb C,p}B_q= c_r \ , 
\eeq
where $c_r$ was already introduced in \eqref{eq:reduced-dimensions}.
This simply means that the target must  restrict this remaining freedom, which
does not represent physical unfixed directions.

\begin{center}
\boxed{\ \
\begin{minipage}{0.95\linewidth}
\smallskip
\paragraph{Result -- Sparsity of Exact Zeros.}
Under the regularity and  target assumptions
above, including the condition \eqref{extra-cond}, let the selected scalar jets have the sharp tameness properties
of Sections~\ref{sec:tameness-assumptions}
and~\ref{sec:diff-eq-couplings}. Assume that the microscopic inputs $q$ have
rational coordinates whose heights are bounded by a constant times a fixed power of
the height $H(q)$ of Section~\ref{sec:height-counting}.
Then there are constants
$C>0$ and $A\geq0$, independent of $Q$, such that
\beq
 \begin{split}
 \cN^{\rm nonsp}_0(Q)
 :=\#\bigl\{\phi\in S:\ &\exists q,\ H(q)\leq Q,\\[-.1cm]
 & (\phi,q)\in\cS^{\rm target}_0\setminus\cS^{\rm special}
 \bigr\}
 \leq C(\log Q)^A,\qquad Q\geq2 .
 \end{split}
 \label{eq:exact-sparse}
\eeq
Thus the number of distinct scalar locations
satisfying exact target relations away from special loci grows
at most polylogarithmically with the height of the microscopic data.
\smallskip
\end{minipage}\ \ 
}
\end{center}

The result permits isolated accidental solutions. It bounds their
distinct scalar locations, not their microscopic multiplicity.
For example, take
$g(\phi,x)=x_1(e^\phi-1)$ and $C(\phi,x)=x_2-\phi=0$ with $x_1>0$
and $\phi$ in a bounded interval containing zero.
The constraint gives the background
$\phi_*(q)=q_2$. The target $g=0$ then requires
$q_2=0$, while $q_1$ remains unrestricted. Thus the inputs
$q=(n,0)$, $1\leq n\leq Q$, give
$\lfloor Q\rfloor$ labelled exact backgrounds
at the single scalar location $\phi=0$, using the standard
maximum height. These backgrounds are nonspecial: on this chart the graph
has no algebraic curve with nonconstant scalar projection.

\paragraph{Why exact zeros are sparse.}
The exact backgrounds satisfy both the algebraic
constraint and target equations and the transcendental relations
defining the selected graph. Counting theorems control how often
these conditions can meet away from positive-dimensional algebraic
support.

We briefly recall the relevant recent theorem of Binyamini, Hirata--Kohno,
Kawashima, and Salant
\cite[Theorem~2]{BinyaminiHirataKohnoKawashimaSalant2026}.
For a definable set $X\subset\mathbb R^N$, let $X(k,\mathcal D,h)$
denote its points lying on some $\mathbb Q$-defined, pure
$k$-dimensional complex algebraic variety of degree at most
$\mathcal D$ and logarithmic Chow height at most $h$.
Let $X^k_{\rm alg}$ be the unprojected algebraic-support part: locally
$X$ meets an algebraic set of dimension at most $k+1$ in positive
dimension. The support may have arbitrary complex coefficients.
In this rationally defined case, their theorem gives
\begin{equation}
 \#\bigl((X\setminus X^k_{\rm alg})\cap X(k,\mathcal D,h)\bigr)
 \le \operatorname{poly}_{X,k,\mathcal D}(h),
 \qquad 0\le k<N-\dim_{\mathbb R}X,
 \label{eq:counting-relations-theorem}
\end{equation}
for fixed $\mathcal D$, assuming sharp o-minimality with sharp
derivatives. Thus the count is \textit{polynomial in logarithmic height}.
It counts points of $X$, which need not themselves have algebraic
coordinates; the arithmetic bound is placed on the algebraic conditions
they satisfy.

Our special loci require the local intersection to have a
positive-dimensional projection to the scalar-field space $S$.
An algebraic curve obtained only by changing microscopic labels does
not, by itself, make the corresponding backgrounds special, although
it contributes to the unprojected exceptional set in
\eqref{eq:counting-relations-theorem}.
We cannot apply that theorem unchanged. Instead, we adapt its proof
to count distinct scalar locations.
Since the inputs $q$ already parameterize a fixed
algebraic family, the sharp block theorem
\cite{BinyaminiNovikovZack2024} can be applied directly to these
rational inputs.

Definability organizes the isolated exact backgrounds
into finitely many $C^1$ branches over microscopic parameter domains.
The sharp block theorem \cite{BinyaminiNovikovZack2024} covers the
rational inputs in each domain, with $H(q)\le Q$, by a number of
blocks growing only as a power of $\log Q$. Each block is locally
open in a regular semialgebraic carrier of controlled complexity.

Consider a point where the scalar projection of a branch has nonzero
derivative along such a carrier. There is then a short semialgebraic
parameter arc through that point along which the scalar coordinates
vary. Its algebraic closure is a curve. The algebraic background and
target equations over this curve provide support for the corresponding
arc of the jet graph. At fixed input, the target removes at least one
of the algebraic freedoms left by the background equations; allowing
the input to vary along one algebraic curve restores at most one
dimension. The resulting support meets the threshold in the
definition of specialness and has positive-dimensional scalar
projection. The selected point therefore lies on a special locus.

All nonspecial contributions from a positive-dimensional block must
therefore come from the critical set where the scalar projection has
zero derivative. On controlled carrier neighborhoods, the sharp
complexity bounds give only polynomially many connected components
of this critical set in $\log Q$.
The scalar coordinates are constant on each component, by the chain
rule along definable paths, so each contributes at most one scalar
location. Zero-dimensional blocks contribute one location as well.
Summing over the blocks, branches, and fixed charts proves
\eqref{eq:exact-sparse}.
Appendix~\ref{app:exact-proof} gives the algebraic-support
argument and the control of critical values, including lower-dimensional
parameter domains.

\paragraph{Connection to Ax--Schanuel theorems.}
For period maps there is a precise theorem behind the statement that an
unexpectedly large family of exact relations (such as $P_{\alpha}=0$) must have a structural
explanation: they must lie on some type of special locus with a novel structural constraint restricting the setting. 
For variations of Hodge structures, the precise conclusion is containment in a `proper
weak Mumford--Tate subvariety' \cite{BakkerTsimerman2019,GaoKlingler2023,Chiu2024}. Thus, when the
vacuum and target equations are complex-algebraic conditions on
holomorphic period data, a component of larger dimension than the
transverse codimension count predicts must lie where the Hodge-theoretic
structure reduces.  Such a positive-dimensional Hodge-theoretic special domains do belong to the special set considered above, but their structure has a more refined description in this context.
It is hereby important to note that Ax--Schanuel is a functional-transcendence theorem and has no direct implications on counting. 
Its application is also restricted to period or uniformization maps, since their transcendentality properties are sufficiently well understood. Generalizations include the differential approach of \cite{BlazquezSanzCasaleFreitagNagloo2024}, and the jet version 
for mixed period maps
\cite{ChiuAxSchanuelDerivatives2025}.

\section{Approximate zeros and the cost of small numbers}
\label{sec:approx}

Section~\ref{sec:exact} considered the limiting case in which a target
relation is satisfied exactly.  In most physical applications, however, one
does not require an exact zero.  One asks whether a dimensionless coupling,
mass ratio, determinant, or vacuum energy can be made smaller than a
prescribed tolerance.  The corresponding counting problem depends both on
the height cutoff $Q$ and on the requested precision $\delta$.

\subsection{Cutoff scales and smallness}

In order to set the stage for examining the abundance of small numbers we introduce the necessary ingredients and have to further comment on the properties of effective field theories (EFTs). 
A count performed in a given effective field theory must stay inside the
region in which that theory has the declared field content and remains valid
at the physical scale being probed.  We therefore fix a minimum physical effective field theory
cutoff $\Lambda>0$ independently of $Q$ and $\delta$.
Denoting the field- and parameter-dependent cutoff of the EFT by $\Lambda_{\rm EFT}(\phi,x)$, the region that we consider in the remainder of this section is denoted by
\begin{equation}
 \mathcal K_\Lambda
 :=
 \bigl\{(\phi,x)\in S\times D:
 \Lambda_{\rm EFT}(\phi,x)\geq\Lambda\bigr\}\ ,
 \label{eq:Kmu}
\end{equation}
which implies that we restrict to values such that the EFT at this point is valid to at least $\Lambda$.
This
prescription is particularly important near infinite-distance boundaries
and will be discussed below. We write
\begin{equation}
 \cM_{\cI,\Lambda}:=\cM_{\cI}\cap\mathcal K_\Lambda
 \label{eq:controlled-incidence}
\end{equation}
and take every count in this section inside this set.
The cutoff inequality alone need not make the domain compact or remove
finite-distance singularities.  We therefore assume, after gauge and duality
quotients, that the part used in the count is covered by finitely many EFT domains introduced in  \cite{Grimm:2026haa}, see also \cite{Baykara:2025nnc}. Concretely, this means that we assume that $\mathcal K_\Lambda$ can be covered by finitely many definable charts on which each EFT has uniformly controlled complexity and
that the constraint equations have uniformly bounded branch multiplicity there.

Let the target be described by the equations
$P_\alpha(\phi,q,J^r\mathbf g)=0$.  Assuming that we have appropriately normalized the fields and couplings we define the dimensionless residual
\begin{equation}
 |\mathbf{P}|(\phi,q)
 :=
 \Big(
 \sum_\alpha
 \left|P_\alpha\bigl(\phi,q,J^r\mathbf g(\phi,q)\bigr)
 \right|^2
 \Big)^{1/2}.
 \label{eq:residual}
\end{equation}
The normalization is part of the physical question and there should not be any hidden dependence on the microscopic height.  Since the couplings and constraints are assumed to be defined on the continuous domain $S\times D$, the same expression with $q$ replaced by $x$ defines $|\mathbf{P}|(\phi,x)$ on the continuum relaxation.

As an alternative to \eqref{eq:residual}, we could also measure the distance (dist)
of the points $\mathbf{g}_*(q)$ to the target locus $\cV:=\{(\phi,x):\ \mathbf{P}=0\}$ and require that 
$\mathrm{dist}\big((\phi_*(q),q),\cV\big)<\delta$. In the Euclidean metric and away from
singularities, these two formulations are often related by analytic
\L{}ojasiewicz-type inequalities \cite{BierstoneMilman1988}. 
In some situations, however, more intrinsic
metrics might be useful.  For example, if the couplings are functions on a
scalar field space $S$ equipped with the metric $g_{ij}$, then
one can measure distance to the target by first taking its preimage in
field space. Specifying a metric can be thought of as modifying the counting measure, which 
can become important near boundaries, where small couplings may reflect asymptotic smallness.  
In the following, we will stick to the simple case \eqref{eq:residual}.

The notation of Section~\ref{subsec:exact-incidence} now extends naturally
to
\begin{equation}  \label{eq:Sdelta-approx}
 \cS_{\delta,\Lambda}^{\rm target}=
        \Big\{(\phi,q)\in (S \times \cI) \cap\mathcal{K}_\Lambda:\ \
        \mathbf{C}(\phi,q) = 0\ , \quad
        |\mathbf{P}|(\phi,q)\leq\delta \ \Big\}\ , \qquad \delta \geq 0\ ,
\end{equation}
where we recall $\mathbf{C} = (C_a),\, a=1,...\ncon$ are the background conditions. 
The target background count is denoted by 
\begin{equation}
 \cN^{\rm target}_{\delta,\Lambda}(Q)
 :=
 \#\bigl\{(\phi,q)\in\cS^{\rm target}_{\delta,\Lambda}:
 H(q)\leq Q\bigr\}.
 \label{eq:Ndelta-target}
\end{equation}
Let
\begin{equation}
 \cS_\Lambda^{\rm special}
 :=
 \mathcal K_\Lambda\cap
 \bigcup_{\cZ\ {\rm special}}\cZ
 \label{eq:all-special}
\end{equation}
be the union of all admissible positive-dimensional special loci in the
sense of Section~\ref{subsec:special-definition}. 
At $\delta=0$ the target set reduces to its exact counterpart.
The counts here retain microscopic labels, as required for the
volume law discussed below. The sparsity result for exact zeros of Section~\ref{subsec:sparsity-exact} instead bounds their scalar projection.
We will make the same distinction in the approximation conjecture.  The
central question is how the continuum volume law at finite precision passes
into arithmetic sparsity at exact precision.  We follow that interpolation
in order: first the bulk volume law, then the ways in which microscopic
scaling and special loci change its cost, next the restriction imposed by
an EFT boundary, and finally a conjecture connecting the finite-precision
and exact endpoints.

\subsection{The bulk volume law}
\label{sec:bulk}

We first ask how many small values are expected from the size of the
microscopic ensemble and the geometry of the target. A familiar
statistical approach to naturalness quantifies the fraction of parameter
space that yields prescribed small values of observables. This viewpoint
appears in various analyses of naturalness (see, for example,
\cite{AndersonCastano1995,AthronMiller2007,Fichet2012}) and is related
to the continuum estimates underlying the flux-counting argument of
Bousso and Polchinski \cite{Bousso:2000xa} and the analyses of
Douglas and collaborators \cite{Ashok:2003gk,Denef:2004ze}.
Here we formulate the corresponding continuum estimate for discrete
backgrounds of bounded height within the general framework developed
above. We explain both the control provided by tame geometry and the
additional arithmetic input needed to pass from volume to counting.

To begin with, let
\begin{equation}
 \cN_\Lambda^{\rm all}(Q)
 :=\#\bigl\{(\phi,q)\in\cM_{\cI,\Lambda}:H(q)\leq Q\bigr\}
 \label{eq:ensemble}
\end{equation}
count backgrounds before imposing the target condition $|\mathbf{P}|\leq\delta$.
To estimate how many of these backgrounds satisfy the target, we
first pass to a continuum approximation. We replace the discrete
inputs $q$ by continuous variables $x\in D$, retaining the background
constraints and the EFT cutoff. We also choose a continuous version of
the height restriction. For example, the lattice bound
$\max_i|q_i|\leq Q$ becomes the box $|x_i|\leq Q$.
On this continuous ensemble, we choose a nonnegative measure that
reflects the microscopic counting problem.
For lattice inputs, the natural choice is ordinary volume $\dd^Kx$,
summed over the isolated solution branches $\phi_{*,\ell}(x)$, but 
other arithmetic ensembles may require a different measure.
Assuming that its total value is finite and nonzero, we normalize it
to one and denote the resulting probability measure by
$\mathbb P_{\Lambda,Q}$. 
We then include the target condition and define
\begin{equation}
 V_{\Lambda,Q}(\delta)
 :=\mathbb P_{\Lambda,Q}(|\mathbf{P}|\leq\delta)\, .
 \label{eq:profile}
\end{equation}
This is the fraction of the full continuum ensemble that satisfies
the target condition. The volume-law prediction is
\begin{equation}
 \cN^{\rm target}_{\delta,\Lambda}(Q)
 \approx
 \cN_\Lambda^{\rm all}(Q)V_{\Lambda,Q}(\delta).
 \label{eq:bulk}
\end{equation}
In other words, the predicted count is simply the number of available backgrounds
multiplied by the fraction meeting the target conditions. The measure is taken over microscopic inputs and solution
branches. Its pushforward to scalar or coupling space retains their
weights and multiplicities; it does not count distinct scalar locations
as in Section~\ref{subsec:sparsity-exact}. Furthermore, the approximation requires the discrete backgrounds to sample the continuum measure accurately at the resolution $\delta$. Later on we will consider regimes where $\delta$ compared to some inverse power of $Q$ is so small that 
this assertion fails. 

The simplest profile occurs when the target is a smooth submanifold of
positive real codimension $c$ within the constrained continuum ensemble. Assume
that the residual vector in \eqref{eq:residual} vanishes to first order in
all $c$ normal directions, that the density is smooth and positive, and
that singular or boundary contributions do not dominate. The volume scaling is then expected to be of the form
\begin{equation}
 V_{\Lambda,Q}(\delta)
 =v_{\Lambda,Q}\delta^c+...\ ,
 \label{eq:tube}
\end{equation}
with a coefficient recording the density and transverse Jacobian of the
residual map. One independent real condition therefore costs one power of
$\delta$. Here $c$ is
computed after imposing $C_a=0$ and might be smaller than $\ntarg$.\footnote{Note that $c$ is distinct from the transcendence excess $c_r$ of the
jet graph.}

The regular law \eqref{eq:tube} describes an idealized situation and can
change even in elementary examples. Consider a coupling $g=\phi^m$ with $C=\phi-x=0$ and uniform microscopic measure on
$x\in[-1,1]$,
the residual \eqref{eq:residual}, with $P=g$, is $|\mathbf{P}|=|\phi|^m$ and gives
$V(\delta)=\delta^{1/m}$.
The zero locus still has codimension one,
but the higher order of vanishing makes small values more abundant.
Similarly, with $C_i=\phi_i-x_i=0$ and uniform
microscopic measure on $[0,1]^2$, the residual
$|\mathbf{P}|=\phi_1\phi_2$ gives $V(\delta)=\delta[1+\log(1/\delta)]$,
exhibiting a logarithmic enhancement. Thus codimension alone does
not determine the cost of smallness.
These examples motivate seeking quantitative bounds
on such enhancements in terms of the tame complexity of the domains
and functions. For $g=\phi^m$, the increasing order of vanishing is
directly linked to the polynomial degree.
Higher complexity does not necessarily increase the
small-value fraction, but can permit stronger concentration near
the target.
The preceding algebraic examples are entirely special and
are included in the full profile \eqref{eq:profile}. The volume exponent
depends on the constrained residual $|\mathbf{P}|$ and the measure, rather than on
algebraicity alone. For example, replacing
$g=\phi^m$ by $g=(e^\phi-1)^m$ with the same constraint and measure
still gives $V(\delta)\sim\delta^{1/m}$, although its graph has no
algebraic curve with nonconstant scalar projection. Conversely, for
$g=x_1e^\phi$ and $C=\phi-x_2=0$, uniform microscopic measure on
$[-1,1]\times[0,1]$ gives $V(\delta)=(1-e^{-1})\delta$ for
$0\leq\delta\leq1$. Here $x_1=0$ is special: fixing $x_2$ leaves
an algebraic curve along which $\phi$ varies in the unconstrained graph.
This slice has zero continuum measure, so removing it leaves the profile
unchanged, although such loci can carry many discrete backgrounds.

More generally, tame geometry provides a broader description of such
departures from the regular law. 
For example, when the domains, residuals, and integrable densities
are globally subanalytic, the integration and preparation results of
Cluckers and Miller \cite{CluckersMiller2011} imply that, at fixed
$\Lambda$ and $Q$, a nonzero sublevel profile tending to zero has
leading behavior
\begin{equation}
 V_{\Lambda,Q}(\delta)
 \sim a_{\Lambda,Q}\delta^\tau
       \bigl(\log(1/\delta)\bigr)^b\,,
 \qquad
 a_{\Lambda,Q}>0\,,\quad
 \tau\in\mathbb Q_{>0}\,,\quad b\in\mathbb Z_{\geq0}\ .
 \label{eq:tame-sublevel}
\end{equation}
Here $\tau$ replaces the regular codimension $c$ as the leading
suppression exponent. The quantitative question is how small
$\tau$ can become, and how large the logarithmic correction can
be, at bounded complexity of the couplings, constraints, and
density. Effective \L{}ojasiewicz inequalities,
already available in $\mathbb R_{\mathrm{LN}}$
\cite{binyamini2024lognoetherianfunctions}, provide one ingredient
by controlling orders of approach to the zero locus.
Combined with suitable geometric and measure estimates,
such bounds would constrain the volume enhancement possible
at a given complexity, with the normalization and domain controlled.

Passing from volume to a discrete count requires control of the
counting error. For lattice inputs, tame geometry supplies such
control uniformly as the height cutoff and target precision vary.
Fix $\Lambda$ and an isolated solution branch, and let
$B_{Q,\delta}\subset\mathbb R^K$ denote the continuum region satisfying
the height cutoff and the target condition. Assuming these regions are bounded and form a definable
family, the theorem of \cite{BarroeroWidmer2014}
 gives
\begin{equation}
 \left|
 \#\bigl(B_{Q,\delta}\cap\mathbb Z^K\bigr)
 -\vol(B_{Q,\delta})
 \right|
 \leq C_{\mathcal B}
       \sum_{j=0}^{K-1}\Pi_j(B_{Q,\delta})\ ,
 \label{eq:tame-lattice-discrepancy}
\end{equation}
where $\Pi_j(B)$ is the sum of the $j$-dimensional volumes of
the projections of $B$ onto the coordinate $j$-planes
and
$\Pi_0(B)=1$. The constant $C_{\mathcal B}$ depends on the
family but is independent of $Q$ and $\delta$.
The recent sharp refinement~\cite{HarrisonMigochiMcCulloch2026} makes this dependence quantitative and 
contains the tame complexity-dependence of the coefficient $C_{\mathcal B}$.  
Together, the projection volumes and tame complexity control the
counting error uniformly as the height cutoff and target precision
vary. This justifies the volume law whenever the continuum contribution
dominates the error; at finer precision, establishing its validity
may require additional geometric or arithmetic information as we will see below. 

The volume law thus gives a heuristic relation between the size of
the microscopic ensemble and the precision it can typically achieve.
To isolate the simplest situation, suppose that
$\cN_\Lambda^{\rm all}(Q)\cong Q^{K_{\rm ens}}$, with
$K_{\rm ens}>0$, and that the regular profile \eqref{eq:tube}
holds uniformly in the regime considered, with
$v_{\Lambda,Q}$ of order one. Writing
\begin{equation}
 \delta=Q^{-\lambda},
 \label{eq:precision-scaling}
\end{equation}
the predicted target count is of order
$Q^{e_{\rm bulk}(\lambda)}$, where
\begin{equation}
 e_{\rm bulk}(\lambda)=K_{\rm ens}-c\lambda,
 \qquad
 \lambda_{\rm bulk}=\frac{K_{\rm ens}}{c}.
 \label{eq:bulklaw}
\end{equation}
The continuum expectation therefore becomes order one at
$\delta\cong Q^{-\lambda_{\rm bulk}}$; equivalently, reaching
tolerance $\delta$ costs a height of order
$Q\cong\delta^{-c/K_{\rm ens}}$.
For $\lambda>\lambda_{\rm bulk}$, the continuum expectation tends
to zero. Deep in this ultra-small regime, with
$\lambda\gg\lambda_{\rm bulk}$, the naive volume estimate therefore
predicts no backgrounds satisfying the target.
This is a heuristic expectation, not an arithmetic exclusion
statement, and the controlled volume approximation need not extend
all the way to this threshold. 
The question then becomes what arithmetic conditions allow target
backgrounds to persist beyond this continuum expectation, and how
exact or approximate relations on or near special loci can account
for such behavior.

\subsection{Small values at infinite distance and the EFT cutoff}
\label{sec:boundary}

A key distinction between exact zeros and parametrically small
values arises when a weak-coupling limit lies at infinite field
distance. At first sight, such a limit can resemble approaching
a special locus: interactions switch off and additional symmetries
may emerge. In quantum gravity, however, the Distance Conjecture
predicts that an infinite-distance limit is accompanied by an
infinite tower of states whose masses decrease exponentially
with geodesic field distance \cite{Ooguri:2006in}.
This picture is supported by studies of infinite-distance limits
in string compactifications,
including connections between vanishing gauge couplings, Yukawa couplings, or potentials
and light towers, see~e.g.~\cite{GrimmPaltiValenzuela2018,Lee:2018urn,Ooguri:2018wrx,Lust:2019zwm,HeidenreichRudelius2021,CasasIbanezMarchesano2024} and the reviews~\cite{Palti:2019pca,vanBeest:2021lhn}. 
For such limits, the exact zero coupling cannot be reached within
the original EFT while maintaining a fixed nonzero
cutoff.\footnote{A different description may become appropriate
near the limit, for example through decompactification or an
emergent weakly coupled string
\cite{LeeLercheWeigand2022}. When an alternative EFT description
is available, it must be assigned its own field content, cutoff,
and EFT domain \cite{Grimm:2026haa}.}
Very small couplings remain possible, but the resulting hierarchy
comes with a light tower of states and a reduced cutoff
of the original effective description. This physical cost makes
the fixed-cutoff prescription \eqref{eq:Kmu} essential to our
counting problem.  

\paragraph{Exponentially small residuals and EFT cutoffs.} To quantify this effect, consider an asymptotic region in which
the residual \eqref{eq:residual} has exponential scaling. Let $d(\phi_0,\phi)$ denote geodesic
field distance from a fixed reference point $\phi_0$, measured in Planck
units. Assume that asymptotically for $d\gg1$ we have the behavior
\begin{equation}
 |\mathbf{P}|(\phi)
  \simeq e^{-\beta d(\phi,\phi_0)} \,\widehat r(\phi) \gtrsim e^{-\beta d(\phi,\phi_0)} r_0 \ ,
 \qquad
 \beta>0\ ,
 \label{eq:boundary-residual}
\end{equation}
where $\widehat r(\phi)$ varies in a finite window in the limit with lower bound $r_0$.  
This is an assumption on the residual  \eqref{eq:residual} under consideration,
motivated by the behavior of many couplings in infinite distance limits in field space \cite{Palti:2019pca,vanBeest:2021lhn}.\footnote{This was emphasized for the string theory dilaton as early as \cite{Dine:1985he}.} A more in-depth local mathematical description can be found in 
\cite{GrimmLanzaLi2022}. Note that this assumption is stronger than the original Distance
Conjecture itself. The positive lower bound on $r_0$
isolates smallness generated by increasing $d$, without
additional suppression in the remaining variables.

The descending tower constrains the cutoff of an EFT with fixed
field content.
For the chosen effective description, suppose that this gives
the asymptotic bound
\begin{equation}
 \Lambda_{\rm EFT}(\phi)
 \lesssim\Lambda_0e^{-\gamma\, d(\phi,\phi_0)},
 \qquad \gamma>0.
 \label{eq:boundary-cutoff}
\end{equation}
Let us also assume that all constants and asymptotic estimates in
\eqref{eq:boundary-residual} and \eqref{eq:boundary-cutoff}
are uniform over the region considered and independent
of the height bound $Q$. Eliminating $d$ yields
\begin{equation}
 \Lambda_{\rm EFT}(\phi)
 \lesssim
 \Lambda_0
 \left(\frac{|\mathbf{P}|(\phi)}{r_0}\right)^{\gamma/\beta}.
 \label{eq:hierarchy-cutoff}
\end{equation}
Thus increasing the hierarchy through this boundary mechanism
requires accepting a lower EFT cutoff.
Inside the fixed domain $\mathcal K_\Lambda$ of
\eqref{eq:Kmu}, the condition $\Lambda_{\rm EFT}\geq\Lambda$
bounds the accessible depth by
\begin{equation}
 d(\phi_0,\phi)\leq
 \frac1\gamma\log\left(\frac{\Lambda_0}{\Lambda}\right)+O(1).
 \label{eq:dmax}
\end{equation}
Consequently, within the asymptotic region,
\begin{equation}
 |\mathbf{P}|\gtrsim
 \delta_{\rm EFT}(\Lambda)
 :=
 r_0\left(\frac{\Lambda}{\Lambda_0}\right)^{\beta/\gamma}.
 \label{eq:deltaEFT}
\end{equation}
This is a lower bound for the smallness generated solely by the boundary
mechanism under the stated assumptions. At fixed
$\Lambda$, it prevents this mechanism alone from maintaining
$|\mathbf{P}|\leq Q^{-\lambda}$ as $Q\to\infty$ for any fixed
$\lambda>0$. Allowing $\Lambda$ to decrease with $Q$ changes
the counting problem and requires control of the evolving
effective description.

These estimates constrain which asymptotic regions are physically
accessible; they do not determine how many backgrounds of bounded
height reach them. That remains an arithmetic question.
Moreover, a special locus may extend into the asymptotic region.
If approaching a target relation on such a locus also makes
$\widehat r$ small, the hierarchy combines asymptotic suppression
with an additional relation, and the lower bound assumed in
\eqref{eq:boundary-residual} no longer applies. The cutoff condition
therefore constrains the boundary contribution to smallness,
without excluding further suppression from exact or approximate
relations.

\paragraph{Asymptotic symmetry and special loci.}
Infinite distance limits suggest a broader connection between
small quantities and enhanced structure. For example, when
symmetry-breaking terms vanish asymptotically, the limiting
description can acquire additional symmetries, such as a
continuous axion shift symmetry
(see e.g.~\cite{GrimmPaltiValenzuela2018}).
Such limits may therefore be viewed as asymptotic counterparts
of symmetry-protected loci. This analogy, however, does not
identify them with special loci in the sense of
Section~\ref{subsec:special-definition}, since that notion requires
positive-dimensional algebraic support within the EFT domain.
As discussed above, the light tower of states predicted by the
Distance Conjecture prevents the formal symmetry limit from
being reached within the original EFT at fixed nonzero cutoff.
This behavior is consistent with the expectation that quantum
gravity admits no exact global symmetries
\cite{Polchinski:2003bq,Banks:2010zn,Harlow:2018tng}, without
requiring the limiting description itself to define a quantum
gravity theory with such a symmetry. It would be interesting
to develop a broader notion of special locus that captures
these asymptotic enhancements.

\subsection{A sparsity conjecture for ultra-small values}
\label{sec:conj}

The volume law of Section~\ref{sec:bulk} describes the expected abundance
of small values under suitable regularity assumptions. Even if  these assumptions are justified, it does not control exceptional arithmetic
cancellations once the continuum expectation becomes small. Our result of Section~\ref{subsec:sparsity-exact}
addresses this issue for exact zeros: under the stated assumptions the number
of distinct scalar locations admitting non-special solutions grows
at most polynomially in $\log Q$. We now ask whether this
sparsity persists at sufficiently high, but finite, precision. The EFT
cutoff $\Lambda$ remains fixed. This ensures that, under the uniform assumptions of
Section~\ref{sec:boundary}, the  suppression through an infinite-distance
limit alone cannot produce arbitrarily small residuals in this domain.

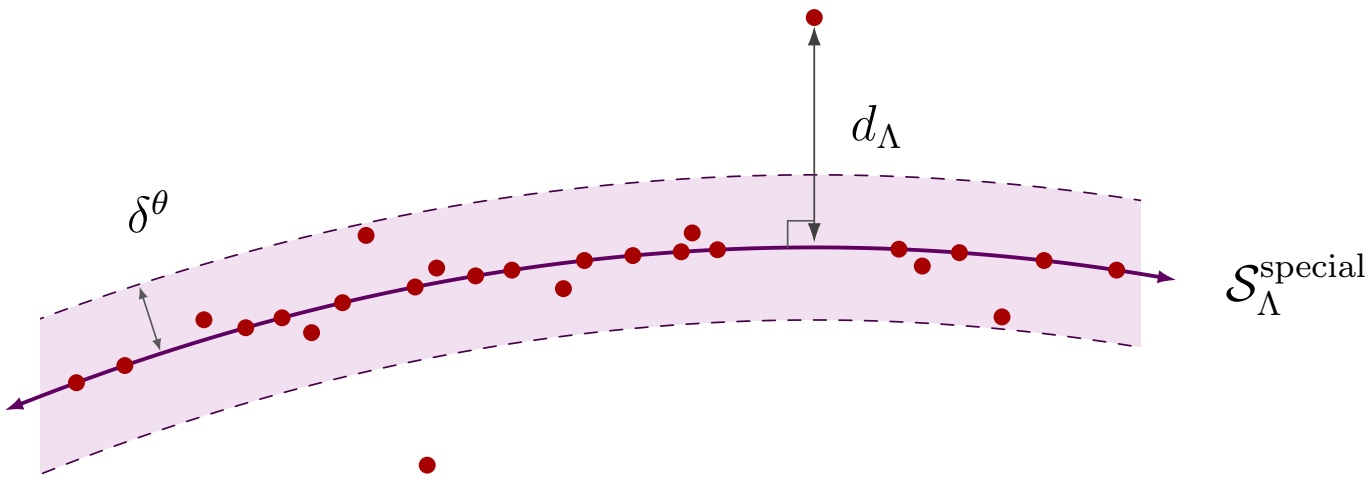
\begin{figure}[h!]
  \centering
\makebox[\linewidth][c]{%
\hspace*{15.2mm}%
\scalebox{0.8}{%
\begingroup
\setlength{\unitlength}{1mm}
\begin{picture}(126,49)
  \put(0,0){%
    \begin{tikzpicture}[x=1mm,y=1mm,
      line cap=round,line join=round,
      >={Latex[length=1.6mm,width=1.1mm]},
      declare function={
        slf(\t)=27-0.003*(\t-72)^2;
        sls(\t)=-0.006*(\t-72);
        slnx(\t)=-sls(\t)/sqrt(1+sls(\t)^2);
        slny(\t)=1/sqrt(1+sls(\t)^2);
      }]
      \path[use as bounding box] (0,0) rectangle (126,49);

       \begin{scope}
        \clip (8,0) rectangle (99,59);
        \path[fill=violet!12]
          plot[domain=-2:111,samples=120,variable=\t]
            ({\t+6*slnx(\t)},{slf(\t)+6*slny(\t)})
          -- plot[domain=111:-2,samples=120,variable=\t]
            ({\t-6*slnx(\t)},{slf(\t)-6*slny(\t)}) -- cycle;
        \foreach \side in {-1,1}
          \draw[violet!55!black,thin,dashed]
            plot[domain=-2:111,samples=120,variable=\t]
              ({\t+\side*6*slnx(\t)},
               {slf(\t)+\side*6*slny(\t)});
      \end{scope}

      \draw[<->,violet!75!black,line width=0.9pt]
        plot[domain=5:102,samples=120,variable=\t] (\t,{slf(\t)});

      \foreach \t in {11,15,25,28,33,39,44,47,53,57,61,64,79,84,91,97}
        \fill[red!65!black] (\t,{slf(\t)}) circle[radius=0.7];
      \foreach \t/\offset in {22/1.6,30/-1.8,41/1.2,51/-2.1,62/1.5,81/-1.3}
        \fill[red!65!black]
          ({\t+\offset*slnx(\t)},{slf(\t)+\offset*slny(\t)})
          circle[radius=0.7];
      \foreach \t/\offset in {36/5,88/-5}
        \fill[red!65!black]
          ({\t+\offset*slnx(\t)},{slf(\t)+\offset*slny(\t)})
          circle[radius=0.7];
      \fill[red!65!black] (40,9) circle[radius=0.7];
      \fill[red!65!black] (72,46) circle[radius=0.7];

      \draw[<->,black!75,thin] (72,27.4) -- (72,45.3);
      \draw[black!65,thin] (69.8,27) -- (69.8,29.2) -- (72,29.2);

      \draw[<->,black!65,thin,
        >={Latex[length=1mm,width=0.8mm]}]
        ({18+0.2*slnx(18)},{slf(18)+0.2*slny(18)}) --
        ({18+5.8*slnx(18)},{slf(18)+5.8*slny(18)});

    \end{tikzpicture}%
  }

  \put(106,24){\makebox(0,0)[l]{$\mathcal S^{\rm special}_{\Lambda}$}}
  \put(75,37){\makebox(0,0)[l]{$d_{\Lambda}$}}
  \put(17,30){\makebox(0,0){${\delta^\theta}$}}
\end{picture}
\endgroup%
}
}
  \caption{\textit{Schematic illustration of the sparsity conjecture. Red points
\textcolor{red!65!black}{$\bullet$} denote
backgrounds satisfying $|\mathbf{P}|\leq\delta$ in the ultra-small regime. Many such
backgrounds may lie on or near $\mathcal S^{\rm special}_{\Lambda}$,
while the number of distinct scalar locations represented outside the shaded
${\delta^\theta}$-collar is conjectured to grow at most polylogarithmically with $Q$.} }
  \label{fig:special-locus-clustering}
\end{figure}

\paragraph{Distances to special loci.} At nonzero precision, being away from a  special locus must have a
quantitative meaning. Removing only the locus itself may still allow
backgrounds with small $|\mathbf{P}|$ to approach it arbitrarily closely as the
height grows. We therefore formulate a sparsity conjecture inspired
by the exact zero result of Section~\ref{subsec:sparsity-exact} outside a shrinking neighborhood of the special union,
as illustrated in Figure~\ref{fig:special-locus-clustering}. To make this precise, we choose a metric on the continuum domain in $S\times D$, independently of $Q$ and $\delta$. In the scalar
directions, we use the field-space metric. As discussed in
Section~\ref{sec:boundary}, this metric identifies infinite-distance
limits, while the chosen EFT cutoff $\Lambda$ restricts the accessible regions near
them. The microscopic directions require an additional choice.
For a lattice $\bbZ^K \subset D$ with $H(q)=\max\{|q_i|\}$, we use
the same norm to measure distances in $D$. For more general
arithmetic ensembles, we fix a distance on the continuum
presentation and specify its relation to the arithmetic height.
Writing $\operatorname{dist}$ for the resulting distance, we define
\begin{equation}
 d_\Lambda(\phi,x)
 :=\min\bigl\{1,\operatorname{dist}
       \bigl((\phi,x),\overline{\cS_\Lambda^{\rm special}}\bigr)\bigr\},
 \label{eq:special-distance}
\end{equation}
with $d_\Lambda=1$ if the special union is empty.

We propose the following conjecture for an EFT compatible with 
quantum gravity. Its central assertion
is that imposing $|\mathbf{P}|\leq\delta$ at sufficiently small nonzero tolerance $\delta$ yields
polylogarithmic sparsity of distinct scalar locations outside a shrinking
neighborhood of the union of special loci.

\begin{center}
\fbox{\ \ \begin{minipage}{0.93\linewidth}
\smallskip
\textbf{Conjecture -- Sparsity of ultra-small values.}
Fix an EFT on a domain $S \times D$ that arises in quantum gravity, including its
couplings $\mathbf{g}$, background conditions $\mathbf{C}=0$, target $\mathbf{P}$, height, metric and EFT cutoff $\Lambda$. At every admissible background where $\mathbf P=0$, assume that
at least one target equation imposes a genuinely additional
algebraic condition on the local background at fixed
microscopic input, in the sense of \eqref{extra-cond}. 
Then there exist $0<\theta<1$, $\lambda>0$, $C>0$, and $A\ge0$,
such that for sufficiently large $Q$ and every $0<\delta\le Q^{-\lambda}$, one has
\begin{equation}
\begin{split}
 \cN^{\rm away}_{\delta,\Lambda}(Q;\theta)
 := \#\bigl\{\phi\in S:\quad &\exists q,\ H(q)\leq Q\,,\quad d_{\Lambda}(\phi,q) > \delta^\theta\, ,\\
 & \qquad (\phi,q)\in\cS^{\rm target}_{\delta,\Lambda}
 \bigr\}
 \quad \le \quad C(\log Q)^A\ .
\end{split}
\label{eq:conj}
\end{equation}
Here $\cS^{\rm target}_{\delta,\Lambda}$ consists of admissible
backgrounds with normalized residual $|\mathbf{P}|\leq \delta$.
Each scalar location $\phi$ is counted once if at least one input $q$
satisfies all the displayed conditions.
\smallskip
\end{minipage}\ \ }
\end{center}

The threshold $\lambda$ can
depend on the ensemble. While it need not coincide with the $\lambda_{\rm bulk}$ inferred from
the bulk volume law in \eqref{eq:bulklaw}, it is a natural expectation that $\lambda \approx \lambda_{\rm bulk}$ even though its actual value can depend on detailed arithmetic information beyond the bulk law.  Above this threshold each improvement in precision
permits a smaller collar of size $\delta^{\theta}$, with the same $\theta$. The bound by itself allows individual
cancellations of arbitrarily high accuracy. At tolerance $\delta=0$, the condition $d_\Lambda(\phi,q)>0$ retains
only exact backgrounds outside the closure of the special set.
Under the hypotheses of Section~\ref{subsec:sparsity-exact},
the exact zero bound derived there therefore applies to these scalar locations.

\paragraph{Splitting of scalar locations.}
Several microscopic inputs can give the same scalar location at exact
cancellation. If that cancellation is perturbed, the stabilized fields
can take slightly different values for each input. The exact count sees
only the common location. At finite precision the conjecture says more.
\begin{quote}
\itshape
A cluster of nearby scalar locations may fit in a ball of arbitrarily
small radius. Each location still counts if it has a background of height
at most $Q$ with $|\mathbf{P}| \leq\delta$ outside the $\delta^\theta$-collar. For sufficiently large $Q$
and $0<\delta\le Q^{-\lambda}$, at most $C(\log Q)^A$
distinct locations can arise in this way, across all such clusters.
\end{quote}
This leaves the microscopic multiplicity at one scalar location
unrestricted. The conjecture also covers approximate cancellations for
which the discrete ensemble contains no exact solution.

This restriction on splitting can have significant implications and carry substantial arithmetic
content. If one exceptionally accurate cancellation generates a number
of distinct scalar locations growing as a positive power of $Q$, all
with residual at most $\delta\leq Q^{-\lambda}$, height at most $Q$,
and outside the excluded collar, it would violate the bound at sufficiently
large $Q$. In suitable families, sparsity can
therefore force an inverse-power lower bound on individual nonzero cancellations.

A simple arithmetic analogue illustrates how a bound on the number of
scalar locations can constrain even a single cancellation. Consider five
unit vectors in the complex plane with phases quantized in multiples of
$2\pi/N$. Writing $\zeta_N=e^{2\pi i/N}$, we count the distinct endpoints
\[
  z=\sum_{j=1}^{5}\zeta_N^{k_j},
  \qquad k_j\in\mathbb Z/N\mathbb Z .
\]
A common shift $k_j\mapsto k_j+m$ rotates the endpoint by $\zeta_N^m$.
At exact cancellation all rotations give the single point $z=0$.
For $z\ne0$, they give $N$ distinct points on the circle of radius $|z|$.
Thus, if the disk $|z|<N^{-b}$ contains at most $C(\log N)^A$ distinct
endpoints, a single nonzero endpoint in the disk would already exceed
the bound for sufficiently large $N$. Conversely, a lower bound
$|z|\ge cN^{-b}$ for every nonzero sum leaves at most the origin in
the disk $|z|<cN^{-b}$. In this example, polylogarithmic sparsity at
sufficiently high inverse-power precision is therefore equivalent to
the five-term case of Myerson's conjecture on sums of roots of
unity~\cite{Habegger2018,Barber2023}.

\paragraph{Mathematical motivation.}
Habegger's theorem~\cite[Theorem~2]{Habegger2018} motivates the choice of scales in the above conjecture. For a closed definable set in a polynomially bounded o-minimal structure, it counts bounded-degree
algebraic points of height at most $Q$ within $Q^{-\lambda}$ of the set
and outside a $Q^{-\theta\lambda}$ neighborhood of its algebraic part.
For each $\epsilon>0$ the bound is $O_\epsilon(Q^\epsilon)$, with one
choice of $\theta$, depending on $\epsilon$, for all sufficiently large
$\lambda$~\cite[Theorem~2]{Habegger2018}. The polylogarithmic dependence
in \eqref{eq:conj} is motivated by the exact incidence estimate used
for the exact zero result in Section~\ref{subsec:sparsity-exact}~\cite{BinyaminiHirataKohnoKawashimaSalant2026}. At finite
precision the objects we count are distinct scalar locations. 

We formulate \eqref{eq:conj} directly as a prediction for the fixed-cutoff
UV ensemble. A natural mathematical hypothesis would be that the
continuum background and target data have a common, height-independent
presentation in a \textit{polynomially bounded}, sharply o-minimal structure with sharp derivatives on the continuum domain $S\times D$.
This means, in particular, that every definable function of one variable
grows at most as a power at infinity. Analytic extension past a compact
scalar chart gives restricted analytic functions there. Control that is
uniform as the microscopic height grows requires further information
about the presentation in the microscopic directions. Even with such a presentation, one would still
have to relate residuals to distances at bounded height and bound how
many scalar locations an approximate cancellation can produce.

Replacing the UV assumption by mathematical hypotheses would also
require specifying the arithmetic class of admissible data. Sharp
o-minimality controls geometric complexity, but permits fixed real
constants with arbitrarily accurate rational approximations. One possible
starting point is to fix the language of basic functions and allow only
real algebraic numbers as additional fixed parameters. These parameters
specify the ensemble and are distinct from the microscopic variables $x$
that are scanned. The choice of basic functions is essential, since the
functions themselves can encode arbitrary constants. Restricted elementary
functions provide one possible choice of language.
For such a class, the conjecture would entail arithmetic assertions
about the constants and cancellations expressible in the chosen language.
In suitable splitting families, with controlled relations between
approximation error, residual and height, it would force inverse-power
lower bounds on rational approximation errors or on nonzero cancellations.
Establishing these restrictions would be part of proving a mathematical
version of the conjecture.

\section{On exact zeros and small numbers in applications}
\label{sec:examples}

The distinction between microscopic abundance and distinct scalar
locations becomes concrete in the following applications. We first
study stable minima of an exponential potential, for which exact zeros
can be classified and sufficiently small values obey a rigorous
approximation bound. We then turn to flux vacua, asking what can be
counted when both fluxes and geometric data vary. Finally, we discuss
whether special loci and infinite-distance limits could organize the
landscape of exceptionally small vacuum energies.

\subsection{Extrema of exponential potentials}
\label{subsec:exponential-minima}

In the following we study extrema of scalar potentials built from exponentials $e^{-\phi}$ of the scalar fields. Our main example will be simple, but the conclusions generalize to much wider classes of settings. We also comment on the relation to racetrack stabilization underlying many moduli stabilization scenarios \cite{McAllister:2023vgy}.

Let us consider one real scalar $\phi$ with canonically normalized kinetic terms and a scalar potential $V(\phi,q)$. Our concrete toy model is the potential
\beq
 V_\gamma(\phi,q)
 =q_2 e^{-\gamma\phi}-\gamma q_1 e^{-\phi}+(\gamma-1)q_3\ ,
 \label{eq:exponential-potential}
\eeq
where we assume that $q_i \in \mathbb{Q}$ are positive rational numbers.  
The exponent $\gamma>0$ is a fixed algebraic number, with
$\gamma\neq1$. Crucially, $\gamma$ does not have to be rational, e.g.~one can pick $\gamma=\sqrt2$, but will remain a fixed input parameter. The selected coupling $g$, background equation $C$, and target function $P$ are taken to be:  
\beq
   g=V_\gamma\ , \qquad C=\partial_\phi V_\gamma=0\ , \qquad P=V_\gamma \ .
\eeq
To measure the size of the microscopic parameters $(q_1,q_2,q_3)$, we introduce a height function 
$H(q)=\max_{i}\{H(q_i)\}$, using the rational height of
Section~\ref{sec:height-counting}. 
The background equation $C=0$ has a unique solution
\beq
 \label{eq:exponential-minimum}
 \phi_*(q)=-\frac{\log(q_1/q_2)}{\gamma-1}\, ,\qquad
  V_*(q)=(\gamma-1)
 \left[q_3-q_1\left(\frac {q_1} {q_2}\right)^{1/(\gamma-1)}\right]\ .
\eeq
This stationary point is a stable minimum for $\gamma>1$
and a maximum for $0<\gamma<1$. 
In this setting a small vacuum energy $V_*(q)$ can arise by cancellation, without moving towards an
infinite-distance limit $\phi_*(q)\rightarrow \infty$. Since
$\partial_{q_3}V_*=\gamma-1$, a smooth positive microscopic density gives
the ordinary sublevel-volume power $\delta$ locally near $V_*=0$, as in
Section~\ref{sec:bulk}. Arithmetic controls how accurately the rational
inputs can sample this cancellation.

\paragraph{Exact cancellations at irrational $\gamma$.}
Assuming that $\gamma$ is irrational and $q_i>0$ are rational, one has
\beq
 V_*(q)=0\quad\Longleftrightarrow\quad q_1=q_2=q_3,
 \qquad \phi_*(q)=0.
 \label{eq:exponential-exact-classification}
\eeq
Indeed, stationarity and zero energy imply
$e^{-\phi_*}=q_3/q_1$ and $(e^{-\phi_*})^{\gamma-1}=q_1/q_2$.
However, any algebraic number different
from $0,1$ raised to an algebraic irrational power is transcendental
\cite{Gelfond1934}. Applied to the positive number $q_3/q_1$, it forces
$e^{-\phi_*}=1$, showing \eqref{eq:exponential-exact-classification}.
Thus there is exactly one scalar location, although the diagonal
$q_1=q_2=q_3$ supplies order $Q^2$ microscopic labels of
height at most $Q$. 
This example also satisfies the geometric conditions of
Section~\ref{subsec:sparsity-exact}. At jet order one, $V_\gamma$ and
$V_\gamma'$ recover both exponentials rationally on $q_1,q_2>0$.
The functions $e^{-\phi},e^{-\gamma\phi}$ are algebraically independent
over $\C(\phi)$, so $d_1=4$ and $c_1=2$.
The projected special set is empty: an algebraic support of dimension
at most two with nonconstant scalar projection would map rationally
to a set containing an interval of
$(\phi,e^{-\phi},e^{-\gamma\phi})$, whose Zariski closure has dimension
three.\footnote{Writing $u=V_\gamma$, $v=\partial_\phi V_\gamma$, the recovery is
$e^{-\phi}=[-v-\gamma u+\gamma(\gamma-1)q_3]/[\gamma(\gamma-1)q_1]$
and $e^{-\gamma\phi}=[-v-u+(\gamma-1)q_3]/[(\gamma-1)q_2]$.
Algebraic independence follows because a polynomial relation becomes
a finite exponential sum with distinct decay rates $m+n\gamma$ and
polynomial coefficients in $\phi$.}
At fixed $q$, the formal constraint $v=0$ leaves $(\phi,u)$ free in
$A_1$, and $u=0$ is a genuinely additional target condition. On any fixed compact chart, the restricted exponentials are Pfaffian. Therefore, the exact
zero result~\eqref{eq:exact-sparse} applies on such charts. It is satisfied 
without any need for counting in this case, since there is simply one stationary location $\phi_*(q)=0$.

\paragraph{Approximate cancellations.}
A rigorous, weaker analogue of the conjecture in
Section~\ref{sec:conj} follows from Habegger's approximation theorem
\cite[Corollary~3]{Habegger2018}. For every $\epsilon>0$ there are
$L_\epsilon,K_\epsilon>0$ such that, for all sufficiently large $Q$,
\beq
 \#\bigl\{\phi_*(q):q\in\Q^3_{>0},\ H(q)\leq Q,
             \ |V_*(q)|\leq Q^{-L_\epsilon}\bigr\}
 \leq K_\epsilon Q^\epsilon.
 \label{eq:exponential-approximate-count}
\eeq
To see this, put $\alpha=1/(\gamma-1)$, $r=q_1/q_2$ and $s=q_3/q_1$.
Then $|s-r^\alpha|=|V_*|/[{|\gamma-1|}q_1]$, and both rational
coordinates have height at most $Q^2$.
Since $q_1\geq Q^{-1}$, the vertical error is at most
${|\gamma-1|^{-1}}Q^{1-L_\epsilon}$.
The Euclidean closure $X_\alpha=\overline{\{(r,r^\alpha):r>0\}}$ is
definable in the polynomially bounded o-minimal structure
$\mathbb R_{\mathrm{an,pow}}$ \cite{Miller1994} and has
empty ordinary algebraic part: a polynomial identity on an interval would give a
linear relation among distinct powers $r^{i+j\alpha}$.
Habegger's theorem bounds rational pairs of height at most $T$
within distance $T^{-\lambda}$ of this graph
by $O_\epsilon(T^{\epsilon/2})$, for a suitable $\lambda>0$.
Taking $T=Q^2$ and $L_\epsilon>2\lambda+1$ proves
\eqref{eq:exponential-approximate-count}, since distinct scalar
locations determine distinct $r$.
The precision exponent depends on $\epsilon$, and the bound is
subpolynomial rather than polylogarithmic. It is an unconditional
result for exceptionally small values in this setting.

\paragraph{Rational $\gamma$ and more general racetrack potentials.}
The preceding sparsity conclusions used the irrationality of $\gamma$.
For rational $\gamma=m/n$, with coprime positive integers $m,n$,
the potential \eqref{eq:exponential-potential} becomes a polynomial
in $u=e^{-\phi/n}$:
\beq
 V_\gamma(\phi,q)
 =v_m(q)u^m+v_n(q)u^n+v_0(q)\ ,
 \label{rational-gamma-V}
\eeq
where $v_m=q_2$, $v_n=-\gamma q_1$, and
$v_0=(\gamma-1)q_3$.
Differentiation with respect to $\phi$ preserves polynomiality,
so the potential and all its scalar jets depend on a single
exponential coordinate. Their graph remains transcendental in
$\phi$, but $c_r=1$.
Since $\partial_\phi V_\gamma=-(u/n)\partial_uV_\gamma$,
an exact solution of $\partial_\phi V_\gamma = V_\gamma=0$ is a positive repeated root of the
polynomial $V_\gamma(u)$. This imposes an algebraic condition on $q$.
At fixed $q$, however, $\partial_\phi V_\gamma=0$ already fixes $u$ to one of
finitely many roots and hence fixes all jet values. The corresponding
algebraic background branch retains only the formal $\phi$-direction;
at an exact zero, the target vanishes identically on that branch.
Thus
$\dim_{\mathbb C,p}V_q=1=c_r$, with $V_q$ defined in
\eqref{eq:target-incidence}, rather than the strict inequality \eqref{extra-cond}
required in Section~\ref{subsec:sparsity-exact}.
The additional-target hypothesis, also retained in
Section~\ref{sec:conj}, therefore fails and no sparsity result can be inferred from these statements.
Indeed, at $\gamma=2$ the target becomes $q_2q_3=q_1^2$:
the rational inputs $q=(t,1,t^2)$ give exact minima at
$\phi_*=-\log t$, yielding polynomially many distinct scalar
locations as the height grows.

The same argument applies to any polynomial potential of the form
\beq
 V_N(\phi,x)=\sum_{k=0}^{N}v_k(x)u^k\ ,
 \qquad u=e^{-\phi/n}\ ,
 \label{gen-poly}
\eeq
with fixed $n,N$ and coefficients algebraic in $x$,
on regular branches with isolated roots.
Such finite sums provide toy models of the competing exponential
contributions used in racetrack stabilization
\cite{Kallosh:2004yh,McAllister:2023vgy}.
Their isolated extrema with exactly vanishing $V_N$ need not
be sparse, as the preceding example demonstrates.
Extrema with non-zero $V_N$, however, admit a different arithmetic
control. Since $\partial_\phi V_N=0$ fixes $u$ algebraically in terms
of the coefficients, algebraic coefficient values give
algebraic numbers $u(q)$ and $V_N(\phi_*(q),q)$.
For fixed $N$, suppose that the coefficients have uniformly
bounded algebraic degrees and heights bounded by a fixed power
of $H(q)$. Standard algebraic height estimates then give
constants $c,B>0$, independent of $q$, such that \cite{BombieriGubler2006}
\beq
 V_N(\phi_*(q),q)=0
 \quad\text{or}\quad
 \bigl|V_N(\phi_*(q),q)\bigr|\geq c\,H(q)^{-B}.
 \label{eq:polynomial-critical-value-bound}
\eeq
Thus very accurate nonzero cancellations are excluded,
while exact zeros can remain abundant. This conclusion follows
from algebraic arithmetic rather than the transcendental
sparsity mechanism of Sections~\ref{subsec:sparsity-exact}
and~\ref{sec:conj}.

When \eqref{gen-poly} instead truncates a convergent infinite
series, its reduced transcendence degree may be an
\emph{artefact of the truncation}.
A truncation can approximate the potential and its derivatives
well while changing whether a stationary value vanishes exactly.
Restoring the full function can also introduce additional
algebraic independence, so that its stationary values are no
longer governed by the polynomial argument above.
Whether this happens, and whether it leads to a sparsity
statement, must then be checked for the full function.
This is the possibility we examine next.

\paragraph{Truncating transcendental potentials.}
A finite exponential sum \eqref{gen-poly} may arise by truncating a
convergent expansion of a more complicated potential.
We write
\beq \label{infinite-potential}
 V(\phi,q)=\sum_{k=0}^{\infty}v_k(q)u^k,\qquad
 u=e^{-\phi/n}\ ,
\eeq
with coefficients algebraic in the microscopic inputs $q$.
In contrast to \eqref{gen-poly}, the infinite sum $V(\phi,q)$ can
now be transcendental in $u$. Thus a truncation may approximate
the potential and its derivatives up to some error term while
introducing algebraic relations absent from the full jet graph.
An exact cancellation in the truncated theory need
not survive the omitted terms or the displacement of the background.
Here the application of the exact-zero result of
Section~\ref{subsec:sparsity-exact} therefore requires checking its
hypotheses for the full potential.
Focusing on small values, one might hope that the corrections in
\eqref{infinite-potential} precisely ensure smallness. This elementary
mechanism, however, need not involve an exceptionally accurate
arithmetic cancellation and may simply reflect the order of the
first omitted term.

To distinguish these possibilities, we consider
\beq
 V(\phi,q)=(u-q_1)^2+R(u)-q_2,\qquad
 R(u)=e^u-1-u-\frac{u^2}{2},\qquad u=e^{-\phi},
\eeq
with rational microscopic inputs $q=(q_1,q_2)$, where
$0<q_1\le\hat q_1<1$ and $\hat q_1$ is fixed.
As above we consider $g=V$, $C=\partial_\phi V=0$, and the target
$P=V$.
The quadratic truncation is $(u-q_1)^2-q_2$, so setting $q_2=0$
gives an exact minimum at $u=q_1$ with $V_*=0$.
Restoring $R$ preserves a unique stable minimum:
$\partial_uV$ increases from $-2q_1$
at $u=0$ to infinity, with
$\partial_u^2V=1+e^u>0$.
Its location and potential obey
\[
 q_1=u_*+\frac12R'(u_*),\qquad
 \phi_*(q_1)=-\log u_*,\qquad
 V_*(q)=E(q_1)-q_2,
\]
where $E({q_1}):=
R(u_*)+\frac14R'(u_*)^2$.
The microscopic label $q_2$ changes the vacuum potential $V_*$
without changing the background.

Let us first retain the truncated cancellation by setting $q_2=0$.
As $q_1\to0$, we find \footnote{More generally, a fixed analytic
tail beginning with $c_m u^m$, with $c_m>0$ and $m\ge3$, gives
$E(q_1)=c_m q_1^m+O( q_1^{m+1})$.}
\beq
 u_*(q_1)=q_1-\frac{q_1^2}{4}
          +O({q_1^3})\ ,
 \qquad
 E(q_1)=\frac{q_1^3}{6}+O(q_1^4)\ .
\eeq
The residual $V_*=E(q_1)$ is therefore controlled by the first
omitted power, even after accounting for the displacement of
the minimum. Such values can be polynomially abundant.
Picking $q_1=1/k$, with
$Q/2\le k\le Q$, gives order $Q$ distinct scalar
locations with $V_*$ of order $Q^{-3}$.
This does not contradict sparsity at sufficiently
high precision. Indeed, $E(q_1)/q_1^3$ extends to a positive
continuous function on $[0,\hat q_1]$. Hence there is a constant
$c>0$, independent of $q$ and $Q$, such that
\beq
 V_*=E(q_1)\ge c q_1^3\ge cQ^{-3},
 \qquad q_2=0,\quad H(q)\le Q,
\eeq
where the last inequality uses $q_1\ge Q^{-1}$.
For every fixed $L>3$, there are therefore no such minima with
$V_*\le Q^{-L}$ once $Q$ is sufficiently large.
The abundant small values occur at the correction scale and
approach the boundary $\phi=\infty$.
If this boundary is accompanied by a decreasing
EFT cutoff, as is expected at such infinite distance limits for EFTs arising in quantum gravity as discussed in Section~\ref{sec:boundary}, imposing a
fixed positive lower bound on that cutoff limits the accessible
small values of $V_*$.

A further arithmetic question arises when the rational input $q_2$ is
allowed to cancel the full residual $E(q_1)$. In this case one obtains
a rigorous counterpart of the irrational-$\gamma$ result \eqref{eq:exponential-approximate-count}.
For every $\epsilon>0$, there are constants $L_\epsilon,K_\epsilon>0$
such that
\beq
  \#\bigl\{\phi_*(q):\ q\in\mathbb Q^2,\
       0<q_1\le \hat q_1,\ H(q)\le Q,\
  |V_*(q)|\le Q^{-L_\epsilon}\bigr\}
       \le K_\epsilon Q^\epsilon
\eeq
for all sufficiently large $Q$. Thus exceptionally accurate cancellation
of the fully corrected energy is sparse, although smallness at the
natural correction scale need not be.
To show this, we again apply Habegger's approximation theorem \cite{Habegger2018}.
The stationary-value function $E$ remains transcendental after
imposing the background equation.\footnote{The identity
$E'(q_1)=2(q_1-u_*)$ implies that, if $E$ were algebraic on an interval,
then $u_*=q_1-\tfrac12E'(q_1)$ and its nonconstant local inverse
$q_1=\tfrac12(u_*+e^{u_*}-1)$ would be algebraic, contradicting
the transcendence of the exponential.}
Moreover, the analytic inverse function theorem shows that
$E$ extends analytically to a neighborhood of $[0,\hat q_1]$.
Thus the closed graph $X_E=\{(x_1,E(x_1)):0\le x_1\le \hat q_1\}$
is globally subanalytic and has empty ordinary algebraic part. Since
$\operatorname{dist}\bigl((x_1,x_2),X_E\bigr)\le |E(x_1)-x_2|,$
Habegger's approximation theorem applies directly
\cite[Corollary~3]{Habegger2018}. It bounds the rational input pairs
in this particular model, and therefore also their distinct scalar
locations. 
This conclusion concerns the fixed full function. The required precision exponent depends on $\epsilon$, and the bound is subpolynomial, rather than the polylogarithmic bound proposed in the approximation conjecture of Section~\ref{sec:conj}.

In summary, we note that restoring the full series in \eqref{infinite-potential} can have multiple implications: it can lift a truncated cancellation, produce a transcendental approximation problem, or preserve a protected exact family. The sparsity statement therefore puts the focus on examining the full expansion, since any finite truncation might conceal its arithmetic properties. 
Flux compactifications provide a natural setting in which to examine
these possibilities, since quantized fluxes select arithmetic
relations among periods governed by a fixed differential system.
In Section~\ref{subsec:flux-small-superpotential} we first revisit
this fixed-period problem and discuss some results on vanishing and 
small superpotentials. In Section \ref{sec:varying-mfd} we then consider varying the period
system itself.

\subsection{Flux compactifications with a fixed period family}
\label{subsec:flux-small-superpotential}

We now return to flux compactifications and examine how the distinctions
developed above appear when we keep the period system fixed and vary
the integral fluxes. For reviews on this setting we refer the reader to
\cite{Grana:2005jc,Douglas:2006es,McAllister:2023vgy}. 
Flux vacua with $W_{\rm flux}=0$ and small $W_{\rm flux}$, with the flux superpotential introduced in \eqref{flux-superpotential}, 
are comparatively well understood,
whereas the construction and
quantitative control of vacua with small $V$ and full moduli
stabilization remain subject to debate, particularly for positive
vacuum energy \cite{McAllister:2023vgy,Gao:2020xqh,Lust:2022lfc,McAllister:2024lnt,Bedroya:2025fie,Compagnin:2026pwm}.
In this section, we first recap the exact zero results, then discuss the abundance of small nonzero superpotentials, and finally explain how we can include the K\"ahler sector and study the full scalar potential. We postpone variation of the geometric data defining the periods to Section~\ref{sec:varying-mfd}.

We use the flux superpotential \eqref{flux-superpotential} and denote the complex structure moduli by $z^i$. For the exact-zero problem,
we impose the background and target equations
\beq
 \mathbf C=(\operatorname{Re}D_{z^i}W_{\rm flux},\operatorname{Im}D_{z^i}W_{\rm flux})=0,
 \qquad
 \mathbf P=(\operatorname{Re}W_{\rm flux},\operatorname{Im}W_{\rm flux})=0\ ,
 \label{eq:flux-background-and-target}
\eeq
where $D_{z^i}W_{\rm flux} = \partial_{z^i}W + K_{z^i}^{\rm cs} W$ are K\"ahler-covariant derivatives. In order to apply the formalism developed in this work, we also split  the complex $z^i$ into two real fields $\phi^{i}_{1}, \phi^{i}_{2}$. 
Retaining sufficient period data to define $\mathbf{g}$ makes the 
equations \eqref{eq:flux-background-and-target} algebraic in the graph coordinates, as required in
Section~\ref{subsec:sparsity-exact}. In general, the periods $\Pi$ defining $W_{\rm flux}$ are transcendental functions in the fields $\phi$. For example,
we can define $\mathbf{g}$ to consist of the real and imaginary parts of the periods $\Pi$ as
\beq \label{g-identification} 
   \mathbf{g} = (\text{Re} \Pi, \text{Im} \Pi)\ .
\eeq
This implies that $K_{z^i}$ and $\partial_{z^i} W$ are rational expressions in these $\mathbf{g}$ and their $\phi^i_{1,2}$-derivatives. 
For this flux-sector problem we restrict attention to the
complex structure deformations $z^i$, specify the flux lattice and admissibility
conditions, and take the relevant fluxes to satisfy any required
primitivity conditions. The extension to the remaining scalar fields
is discussed below.

\paragraph{Exact vanishing flux superpotentials.}
As recalled in Section~\ref{sec:height-counting}, the tadpole
contribution $L(q)$ defined in \eqref{quandratic-flux} provides
a natural cutoff on the admissible flux ensemble.
Imposing $W_{\rm flux}=0$ adds a target condition to the vacuum
equations, bringing us to the exact counting problem of
Section~\ref{subsec:sparsity-exact}.
In the fourfold formulation, the equations
\eqref{eq:flux-background-and-target}, with all complex-structure
derivatives included, require the flux to be a Hodge class of
type $(2,2)$. We can therefore use Hodge theory to make the
connection between exact cancellations and special loci
particularly concrete (see \cite{Grimm:2024fip} for further details):
\begin{itemize}
  \item
  The periods satisfy the Picard-Fuchs equations, but their
  structure can simplify on loci supporting additional Hodge
  tensors. These tensors impose algebraic relations among the
  periods and their derivatives and can lead to a reduction of
  the period system. The theorem of Cattani-Deligne-Kaplan
  establishes that the corresponding Hodge loci have algebraic
  irreducible components
  \cite{CattaniDeligneKaplan1995}.
  A useful coarse measure of the complexity of the variation is
  its \emph{level}, defined through its Hodge-theoretic symmetry
  group; this level can decrease on special loci
  \cite{BaldiKlinglerUllmo2021}.

  \item
  For generic fourfold period systems, the level is
  three.\footnote{Here we consider the varying primitive
  cohomology with generic orthogonal Mumford--Tate group.
  For the counting statement below, we assume that its
  adjoint group is $\mathbb Q$-simple.}
  The results of Baldi-Klingler-Ullmo imply that the
  positive-dimensional Hodge loci are contained in a finite
  union of proper special subvarieties
  \cite{BaldiKlinglerUllmo2021}.
  On these subvarieties, a reduction of the period system
  can permit much larger populations of exact vacua.
  Explicit symmetry loci illustrate this mechanism
  \cite{Grimm:2024fip}:
  on loci where a part of the Calabi-Yau fourfold periods become algebraic K3 periods in flat coordinates, the flux vacua with $W_{\rm flux}=\partial_{z^i}W_{\rm flux}=0$ can become
  dense when the tadpole bound is removed.
  At each such vacuum the Calabi-Yau fourfold has the special feature that it contains an attractive K3 surfaces introduced in \cite{Moore:1998zu}.

  \item
  Away from the positive-dimensional special loci with extra Hodge tensors, Urbanik's
  result \cite{Urbanik2025} gives the bound
  \beq \label{flux-growth}
    \mathcal N^{\rm iso}_{W=0}(L_{\max})
    \leq C_\epsilon L_{\max}^{\epsilon}\, ,
    \qquad \epsilon>0 \ ,
  \eeq
  confirming the corresponding counting conjecture of
   \cite{GrimmMonnee2023}.
  Here $\mathcal N^{\rm iso}_{W=0}$ counts distinct isolated
  complex structure locations admitting a $W_{\rm flux}=0$ flux
  with $L(q)\leq L_{\max}$, with duality identifications
  understood. For each $\epsilon>0$, $C_\epsilon$ is independent of $L_{\max}$, giving subpolynomial growth in $L_{\max}$. This is weaker than the
  polylogarithmic bound of
  Section~\ref{subsec:sparsity-exact}.
  Applying that stronger bound would require establishing
  the sharp tameness  assumptions of that section
  for the relevant period integrals as mentioned above.
  Finiteness of these isolated locations without a tadpole
  bound on $L_{\max}$ remains conjectural \cite{BaldiKlinglerUllmo2021}.
\end{itemize}
We thus recover the distinction emphasized earlier between
enhanced populations on special loci and sparse exact solutions
away from them. The count in \eqref{flux-growth} concerns scalar
locations rather than flux multiplicities: admissible multiples
of a flux preserve its solutions of
$W_{\rm flux}=D W_{\rm flux}=0$, while their tadpole contribution
grows quadratically. Enlarging the flux ensemble therefore need
not produce new locations in scalar space.

\paragraph{Small nonzero superpotentials -- Volume bounds.}
Let $W_0$ denote the vacuum flux superpotential in a fixed
dimensionless normalization. The continuum counting methods of
\cite{Ashok:2003gk,Denef:2004ze} give a concrete illustration of
the bulk law of Section~\ref{sec:bulk}.
For a fixed bulk region and a scan over $K$ real flux directions
with restrictions preserved under overall rescaling, the total
count grows as $L_{\max}^{K/2}$, while the characteristic range
of $W_0$ grows as $\sqrt{L_{\max}}$.\footnote{Applied to F-theory fourfolds one has $K=2+2h^{3,1}+h^{2,2}_{\rm H}$
\cite{Denef:2004ze,BraunWatari2014Generations}.}
If the induced density remains smooth and nonzero near $W_0=0$
after imposing the vacuum equations, we therefore obtain $
 \cN^W_{\delta,\Lambda}(L_{\max})
 \approx B_\Lambda L_{\max}^{K/2-1}\delta^2$.
Here we count flux-labelled backgrounds with $L(q)\leq L_{\max}$
and $0<|W_0|\leq\delta$, and $B_\Lambda$ is independent of
$L_{\max}$ for the fixed ensemble and region but might depend on $K$.
The factor $\delta^2/L_{\max}$ expresses the fraction lying
in a small disk around the origin.

We can thus associate ordinary statistical tuning with the
scale $\delta_{\rm bulk}\sim
B_\Lambda^{-1/2}L_{\max}^{\,1/2-K/4}$, at which the continuum
expectation becomes order one.
This is a statistical estimate that relies on various assumptions, not an actual bound on nonzero
superpotentials. 
Clearly, it does not recover the exact zero result by taking $\delta\to0$.
The arithmetic question of Section~\ref{sec:conj} concerns
ultra-small values: whether exceptionally accurate cancellations
can occur at many distinct scalar locations within a fixed EFT
domain, away from the prescribed neighborhoods of special loci. Motivated by 
the established exact zero result \eqref{flux-growth}, it is expected that 
the conjecture of Section~\ref{sec:conj} readily applies to the flux 
superpotential setting. Since these vacua have been analyzed intensely in the 
past (for recent works, see, e.g.~\cite{Chauhan:2026gid,Compagnin:2026pwm}), concrete tests of the 
conjecture should be possible in the near future. 

\paragraph{Explicit small $W_{\rm flux}$ vacua near a boundary.}
The constructions of \cite{DKMM2019} give an explicit mechanism to
obtain small $W_0$ in flux vacua. Suitable fluxes cancel the
algebraic part of the superpotential, leaving a flat direction. Exponentially suppressed period corrections stabilize this direction through a racetrack mechanism and set the vacuum value. We
recognize here the distinction discussed in
Section~\ref{subsec:exponential-minima}. The smallness
can reflect the scale of the first surviving corrections
themselves, without requiring an exceptionally accurate cancellation
of the full function. There is also a symmetry associated
with the originally flat direction in \cite{DKMM2019}. At polynomial
order the flux choice preserves a continuous axion shift, which the
exponential corrections break. As discussed in
Section~\ref{sec:boundary}, such a limiting symmetry suggests viewing
the boundary as an asymptotic counterpart of a symmetry-protected
locus.

Related mechanisms arise in joint conifold and large-complex-structure
limits \cite{Demirtas:2020ffz,Alvarez-Garcia:2020pxd} and near a
Seiberg--Witten degeneration, where essential exponential corrections
enter the vacuum equations \cite{Bastian:2021hpc}. Two qualifications
matter when counting these vacua. First, when progressively smaller
values are attained by moving toward an infinite-distance boundary,
the Distance conjecture discussed in Section~\ref{sec:boundary} implies that the
sequence eventually leaves $\mathcal K_\Lambda$ at any fixed
$\Lambda>0$. Second, the bulk orientifold superpotential
$W_{\rm flux}=A(z;F)-\tau B(z;H)$ is algebraic in the axiodilaton.
At fixed $z$, fluxes and $\operatorname{Im}\tau$, varying
$\operatorname{Re}\tau$ traces an algebraic set in the jet graph of
the bulk period data. If $\tau$ is retained as a scalar, the
orientifold chart itself therefore lies in the special set of
Section~\ref{subsec:special-definition}. This algebraic dependence can persist only in very special configurations, such as the global Sen limits of \cite{Kim:2022jvv}. Any generic F-theory setting will involve periods that depend transcendently on the axiodilaton.\footnote{This is precisely the difference between having a level $1$ and a generic level $3$ variation of Hodge structure as mentioned above and discussed in detail in \cite{Grimm:2024fip}.} While such F-theory settings can support a similar mechanism as proposed in \cite{DKMM2019} (see e.g.~\cite{HonmaOtsuka2021}), their distribution at various boundaries is less understood. Determining how many distinct scalar
locations in such families attain ultra-small $W_{\rm flux}$ at bounded flux
height, inside a fixed EFT domain and outside the shrinking
neighborhoods of special loci specified in Section~\ref{sec:conj},
remains an interesting open problem.

\paragraph{Explicit small $W_{\rm flux}$ vacua near a special locus.}
The conjecture of Section~\ref{sec:conj} allows for an interesting alternative 
way to potentially find an abundance of small $W_{\rm flux}$ vacua sufficiently close 
to a special locus with $W_{\rm flux}=0$. This idea can be explored for the examples studied in \cite{Grimm:2024fip}. In this work it was shown that for
the Hulek--Verrill fourfold, the permutation-symmetric diagonal
$\phi_1=\cdots=\phi_6$ is a special locus that supports exact $W_{\rm flux}=0$ flux vacua
\cite{Grimm:2024fip}. Relaxing the tadpole bound, one can perturb
$N$ times the flux of one such vacuum by a fixed integral flux to
obtain a sequence of off-diagonal solutions of $D_iW=0$. Along this
sequence, both $|W_{\rm flux}|$ and the distance to the diagonal scale as
$1/N$. Since both quantities scale as $1/N$, the distance to the diagonal is
$O(|W_{\rm flux}|^\theta)$ for every fixed $0<\theta<1$. Thus, whenever
$|W_{\rm flux}|\leq\delta$, the large-$N$ vacua lie within the
$\delta^\theta$-neighborhood of the special locus and do not contribute
to the count \eqref{eq:conj}, which appears in the sparsity conjecture of Section~\ref{sec:conj}. Hence, these findings are compatible with its statements.
It should be stressed, however, that flux contribution to the tadpole grows as $N^2$, so the
physical bound for this fourfold cuts of this sequence. Consequentially, this construction does not lead to very small $W_{\rm flux}$ near the special locus.

\paragraph{Small vacuum energy.}
Since our framework relies neither on holomorphicity nor any other property linked to supersymmetry, it can also be directly applied to the scalar potential by
including the K\"ahler moduli and any other fields needed for
stabilization among the scalar variables, imposing
\eqref{extrema-sp}, and choosing the target $P=V$.
Small $W_{\rm flux}$ alone does
not determine this target, since stabilization of the remaining
moduli and any supersymmetry-breaking contributions also enter.
Explicit constructions have been explored 
over several decades and are still under debate \cite{McAllister:2023vgy,Gao:2020xqh,Lust:2022lfc,McAllister:2024lnt,Bedroya:2025fie,Compagnin:2026pwm}. The basic question is if we have confidence in the functions that have been proposed to describe these couplings in the presence of corrections. All current proposals for such couplings at fixed perturbative and instanton order, including the known
K\"ahler-sector corrections, involve algebraic functions, logarithms
and finite sums of exponential terms, together with their
moduli-dependent prefactors \cite{McAllister:2023vgy}.
On regular charts with bounded axion ranges, we can describe these
elementary ingredients by differential systems of the type discussed
in Section~\ref{sec:diff-eq-couplings}.
Constructing the potential preserves
definability. These corrections therefore fit naturally into our
framework, provided the prefactors and the joint dependence on
microscopic data satisfy the complexity assumptions of Section~\ref{sec:tameness-assumptions}.
However, to fully trust the statements of the small-value conjecture~of Section~\ref{sec:conj} for such a theory, we must also control the omitted terms and their effects on
the stationary backgrounds at the precision being counted, as
illustrated in Section~\ref{subsec:exponential-minima}.

\subsection{Flux compactifications with varying geometric data} \label{sec:varying-mfd}

In the previous subsection we have focused on changing the integer data corresponding to the background fluxes. The generality of our approach, however, allows us to establish much broader results. In the following we will take the first steps to highlight how the geometric data defining the background manifold can be varied and counting results can be established. The main purpose of this section is not only to highlight the power of our approach, but also to make some interesting first observations on the meaning of special loci in geometric data. More precisely, we will 
now consider again the superpotential given in \eqref{flux-superpotential},
\beq \label{flux-repeat}
  W_{\rm flux} = q_I \Pi^I(z,\mathbf{a})\ , 
\eeq
but instead of only changing the fluxes $q_I$, we will also change a rational vector $\mathbf{a}$ defining the periods $\Pi$.
We will do that in a limited example and later comment on the possibility to extend these ideas 
to more general settings, such as algebraic submanifolds of toric ambient spaces. 

\paragraph{Varying the geometric data.} 
A useful finite testing ground is the collection of one-modulus
Calabi-Yau fourfold period systems studied in \cite{vandeHeisteeg:2024lsa}.
The monodromy assumptions imposed there select fourteen rank-five
systems whose fundamental periods, after rescaling the argument,
belong to the family
\beq
 \Pi^0(z,\mathbf a)={}_5F_4
 (a_1,\ldots,a_5;1,1,1,1;z).
 \label{eq:cy4-hypergeometric-period}
\eeq
The associated differential equation is
\beq
 \mathcal L_{\mathbf a}\Pi^0=0,\qquad
 \mathcal L_{\mathbf a}:=\theta^5-z\prod_{i=1}^{5}(\theta+a_i),
 \qquad \theta=z\partial_z .
 \label{eq:joint-hypergeometric-operator}
\eeq
Its order is fixed and its coefficients are polynomial in the
parameters \cite{DLMFhypergeom}. In this setting, the idea of changing the topological data is simple:
\begin{center} 
\textit{We treat
$\mathbf a$ as varying microscopic inputs in one controlled
family of differential equations. Only at special rational values, this family reduces to a Calabi-Yau period system.}
\end{center}  
Since generic parameter
values $\mathbf{a}$ in $\cI = \big\{\mathbf{a} \in \mathbb{Q}^5 \big\}$ do not describe Calabi--Yau compactifications, we consider a much wider setting than might be consistent as a string theory background. This can be viewed as analogous to dropping the physical tadpole bound as done in Section~\ref{subsec:flux-small-superpotential}.
The key point is that this allows us to explore the underlying structure, and highlight how one can successively restrict to smaller and smaller special loci, while being assured that not many solutions are found away from them. Indeed, we will find that the geometric cases lie on a special set. Subsequently, one can then restrict to this set and repeat the counting argument relative
to the generic identities of that smaller family. In the case at hand, the restriction to the 14 Calabi-Yau cases identified in \cite{vandeHeisteeg:2024lsa} will eventually lead to a very small ensemble of geometric choices. We will comment on richer geometric settings at the end of this subsection.

\paragraph{Completing the $\Pi$-vector.}
The fundamental period is only one of the five solutions needed
for the horizontal period vector. The others follow from the
Frobenius construction at $z=0$. For $0<|z|<1$, on a chosen
branch of $\log z$, set
\beq
 \begin{split}
 \mathcal F(z,\varepsilon,\mathbf a)
 &=z^\varepsilon\sum_{\nu=0}^{\infty}
   \frac{\prod_{i=1}^{5}(a_i+\varepsilon)_\nu}
        {(1+\varepsilon)_\nu^{5}}\,z^\nu,\\
 \varpi_k(z,\mathbf a)
 &=\frac{1}{(2\pi i)^k}
   \left.\partial_\varepsilon^k\mathcal F
   (z,\varepsilon,\mathbf a)\right|_{\varepsilon=0},
   \qquad k=0,\ldots,4 .
 \end{split}
 \label{eq:joint-frobenius-periods}
\eeq
Here $(a)_\nu$ is the rising factorial, with $(a)_0=1$.
The recurrence gives
$\mathcal L_{\mathbf a}\mathcal F=\varepsilon^5z^\varepsilon$;
hence the five $\varpi_k$ solve the homogeneous equation.
Their leading terms $(\log z/(2\pi i))^k$ ensure independence,
with $\varpi_0=\Pi^0$. At a geometric parameter value,
$\boldsymbol\Pi=M(\varpi_0,\ldots,\varpi_4)^T$ is an integral
period vector, with the constant matrix $M$ fixed by the monodromies
and geometric normalization \cite{vandeHeisteeg:2024lsa}.
Note that the auxiliary
$\varepsilon$-derivatives are only used to construct the $\varpi_k(z,\mathbf a)$ and 
the jets still differentiate only in
$\phi=(\operatorname{Re}z,\operatorname{Im}z)$. In the following we choose $M$ from one geometric reference member and keep it fixed while $\mathbf a$ varies.

\paragraph{Setting for counting.} We can now specify the couplings, constraints, and target we want to study.
Specifically, we identify as \eqref{g-identification} that $\mathbf{g}=(\text{Re} \Pi^I , \text{Im} \Pi^I)_{I=0,..,4}$, 
with $\mathbf{C}$ and $\mathbf{P}$ given in \eqref{eq:flux-background-and-target}.
In contrast to Section~\ref{subsec:flux-small-superpotential} we now consider that both the flux $q_I$ and the vector $\mathbf a$ varies. For concreteness we put the latter into a compact box $D_a\subset(0,1)^5$.
With $\mathbf{q}=(q_I)_{I=0,...,4}$ denoting the five fluxes in \eqref{flux-repeat}, we take
\beq
 q\equiv(\mathbf a,\mathbf{q}) \in(D_a\cap\mathbb Q^5)\times\mathbb Z^5,
 \label{eq:joint-period-inputs}
\eeq
The height function on this discrete space should bound the geometric and flux information. A simple choice is  $H(q)$, where $H$ is the rational height of $q$ introduced in \eqref{rational_height} in Section~\ref{sec:height-counting}. With this choice the
rational parameters in the fixed box $D_a$ still have unbounded height. As in Section~\ref{subsec:flux-small-superpotential} it is natural to replace the height $\max_I|q_I|$ on the flux lattice with the tadpole $L(q)$ when restricting to vacua, i.e.~imposing the condition $\mathbf{C}=0$.

\paragraph{A special self-dual family.}
Consider the algebraic parameter locus
\beq
 \mathbf a=\Big(b,c,\frac12,1-c,1-b\Big)\,,
 \qquad 0<b,c<1\, ,
 \label{eq:self-dual-parameter-family}
\eeq
and its permutations. The differential operator is self-dual
there: its formal adjoint with respect to $dz/z$ satisfies
$\mathcal L_{\mathbf a}^*=-\mathcal L_{\mathbf{1-a}}
=-\mathcal L_{\mathbf a}$.
The inverse of its conserved solution-space pairing determines
a constant symmetric form $\Sigma_{\rm F}$, whose normalization
is fixed by the Frobenius asymptotics above.\footnote{The conserved
pairing has matrix
$C_{ij}=\delta_{i+j,4}(-1)^i i!j!/(2\pi i)^4$,
and we choose $\Sigma_{\rm F}=12(2\pi i)^{-4}C^{-1}$.
For $Y_{ik}=\theta^i\varpi_k$, the bilinear concomitant gives
$C=Y^TJY$, hence $YC^{-1}Y^T=J^{-1}$.
Its structure implies $(J^{-1})_{ij}=0$ for $i+j<4$,
which proves the vanishing identities below, also for ordinary
$z$-derivatives.}
In particular,
\beq
 \boldsymbol\varpi^T\Sigma_{\rm F}\boldsymbol\varpi
 =\varpi_0\varpi_4-4\varpi_1\varpi_3+3\varpi_2^2=0 \, .
 \label{eq:self-dual-period-quadric}
\eeq
The full set of bilinear identities takes the form
\beq
 (\partial_z^p\boldsymbol\varpi)^T\Sigma_{\rm F}
 (\partial_z^q\boldsymbol\varpi)=0,
 \qquad p,q\geq0,\quad p+q<4 .
 \label{eq:cy4-period-relations}
\eeq
Thus the first jet satisfies three independent quadratic
conditions, corresponding to $(p,q)=(0,0),(0,1),(1,1)$.
The last condition uses the second-derivative identity and
does not follow from the period quadric alone.
On the regular locus, these conditions reduce the generic
dimension of the period--derivative pair from ten to seven,
providing an excess dimension drop relative to the unrestricted
parameter family \cite{BeukersHeckman1989}.
The same $\Sigma_{\rm F}$ works throughout the paired family,
and the identities persist under common analytic continuation
away from $z=0,1,\infty$.
In the period basis,
$\Sigma=M^{-T}\Sigma_{\rm F}M^{-1}$;
on geometric members, the identities express the intersection
pairing and Griffiths transversality
\cite{Griffiths1968II}.
They also hold beyond the fourteen Calabi--Yau members.
For example,
$(\tfrac17,\tfrac27,\tfrac12,\tfrac57,\tfrac67)$
satisfies them but cannot admit a rank-five integral monodromy
representation: its monodromy has a primitive seventh root
as an eigenvalue, whose minimal polynomial has degree six.

The period quadric \eqref{eq:self-dual-period-quadric} already makes
the paired family special at order zero. At first jet order the
dimension drop is stronger: the three independent complex Gram
relations give an excess codimension of six in the real jet graph,
in addition to the three conditions defining
\eqref{eq:self-dual-parameter-family}.\footnote{For generic
unrestricted parameters the monodromy closure contains
$\mathrm{SL}_5(\mathbb C)$, while on the paired family it is
$\mathrm O(\Sigma_{\rm F},\mathbb C)$
\cite[Thm.~6.5]{BeukersHeckman1989}. The orbit of the period vector
has complex dimension five in the unrestricted case and four on
the nonzero isotropic cone. For the ordered pair
$(\boldsymbol\varpi,\partial_z\boldsymbol\varpi)$ the corresponding
dimensions are ten and seven. On complexifying the real scalar chart,
the holomorphic and conjugate periods can be continued independently
at fixed parameters. Their transcendence degrees therefore add,
giving $c_0=10$, $c_0^{\rm sd}=8$ and $c_1=20$, $c_1^{\rm sd}=14$.
The flux-linear superpotential and its scalar derivatives add no
independent jet entries.}
Since $z$ varies freely, the regular part of this locus satisfies
the relation-jump criterion of Section~\ref{subsec:special-definition}
before any target or vacuum equation is imposed. The same local
period identities hold throughout the family. This implies for the counting results of Sections~\ref{subsec:sparsity-exact} and~\ref{sec:conj}, that the whole family \eqref{eq:self-dual-parameter-family}, including the 14 Calabi-Yau cases, is in the special locus. Away from the full special locus, the result of
Section~\ref{subsec:sparsity-exact} bounds the number of distinct
scalar locations satisfying \eqref{eq:flux-background-and-target}
by a power of $\log Q$. We may now restrict to the special family itself, rerun the analysis, and ask what further conditions distinguish its members.

\paragraph{Integral monodromy on the paired family.}
After restriction to \eqref{eq:self-dual-parameter-family}, the
period quadric and its jet identities are part of the generic
relations of the restricted graph. A further condition comes from
following the periods around $z=\infty$. Let $v_j$ denote the period
vector after $j$ turns around this point. The characteristic equation
of the monodromy gives a relation among the continued branches,
\beq \label{alg-monodromy-cond}
  v_5+A(v_4+v_1)+B(v_3+v_2)+v_0=0\, ,
\eeq
whose coefficients depend on $(b,c)$ and are constant in $z$.
For this hypergeometric family, monodromy preserves a rank-five
integral lattice precisely when $A,B\in\mathbb Z$
\cite[Thm.~3.5]{BeukersHeckman1989}. This arithmetic condition
selects the fourteen exponent systems of \cite{vandeHeisteeg:2024lsa},
each labelled by $(A,B)$ with natural height $\max\{1,|A|,|B|\}$.
The modulus $z$ remains free, so the arithmetic condition selects
entire period systems. Here the explicit classification already gives
the exact count of fourteen. This raises a question for larger
ensembles: can one choose an arithmetic target on the period data
and a height on the family labels so that the counting results of
Section~\ref{subsec:sparsity-exact} give a polylogarithmic upper bound
on the number of distinct Calabi--Yau families of height at most $Q$,
even when an explicit classification is out of reach?

\paragraph{Extension to toric Calabi--Yau families.}
A natural extension of this program concerns Calabi--Yau varieties
realized in toric ambient spaces. The aim would be to embed the
discrete geometric data in a controlled parameter space, choose an
arithmetic height invariant under lattice equivalences, and construct
period functions whose finite jets encode the target relations,
including relations among analytically continued branches. In this
enlarged setting, one would seek to distinguish the Calabi--Yau
families by additional period relations through successive
restrictions of the kind illustrated above. Before any flux conditions
are imposed, the moduli remain free. The natural objects to count are
therefore families of varieties together with their varying periods,
and the analogues of \eqref{eq:cy4-period-relations} and
\eqref{alg-monodromy-cond} should hold as identities in the moduli.
When the target singles out isolated geometric labels for inequivalent
families while leaving their moduli free, it is natural to expect that
a small extension of the exact-zero argument of
Section~\ref{subsec:sparsity-exact} would bound the number of such
Calabi--Yau families of height at most $Q$ by a power of $\log Q$.

\paragraph{Towards finiteness of Calabi--Yau manifolds.}
Suppose that, within a given class of Calabi--Yau manifolds of fixed
dimension, one can distinguish deformation types by discrete geometric
data and assign them a height. Suitable invariants of boundary monodromy
might provide such data. Let $N(Q)$ denote the number of deformation types of height at most $Q$.
If the tameness arguments outlined above yield a polylogarithmic or,
more generally, a subpolynomial upper bound for $N(Q)$, it would
suffice to show independently that infinitely many deformation types
would force $N(Q)\geq Q^\delta$ for some fixed $\delta>0$ and
arbitrarily large $Q$. The two bounds would then imply that the class
contains only finitely many deformation types.  
A parallel arises for isolated flux vacua corresponding to atypical
Hodge loci. There, a subpolynomial upper bound in $L(q)$ can be established \cite{GrimmMonnee2023,Urbanik2025}, while the Hodge-theoretic
Zilber--Pink conjecture predicts finiteness even without the fixed physical bound on $L(q)$ \cite{BaldiKlinglerUllmo2021}. This analogy suggests that the
Pila--Zannier strategy \cite{PilaZannier2008} offers a promising new route to finiteness for
Calabi--Yau deformation types, particularly in classes where boundary
monodromy distinguishes the types being counted.

\subsection{A small cosmological constant in a landscape}
\label{subsec:physical-implications}

In a landscape of EFTs with scalar potentials having many extrema, a natural first question is how densely their critical values sample a
neighborhood of zero. Bousso and Polchinski gave a simple toy model for
this statistical approach to the cosmological constant
\cite{Bousso:2000xa}. With the moduli held fixed, a negative bare vacuum
energy receives positive contributions quadratic in the quantized
four-form fluxes. With sufficiently many flux directions and suitable
charges, the allowed energies can be spaced finely enough to populate
the narrow positive interval compatible with observation. This idea
motivated a broader statistical approach to the string landscape
\cite{Susskind:2003kw,Douglas:2003um,Douglas:2006es}. Its appeal also
points to a limitation. If microscopically different classes of vacua
populate the observed interval in comparable proportions, measuring a
small cosmological constant gives little reason to favor one class over
another. The UV theory could then account for the availability of such
a value, while its magnitude would tell us little about whether there is a specific microscopic mechanism that realizes it.

How closely does a string landscape realize this picture? 
The flux compactifications discussed in the preceding sections induce scalar potentials.
Continuum
methods for counting flux vacua and studying their distributions have been developed in
\cite{Ashok:2003gk,Denef:2004ze}. With advancing computational power, the construction of larger sample sets has become possible, and statistical expectations can be checked and challenged \cite{Ebelt:2023clh,Dubey:2023dvu,McAllister:2024lnt,Chauhan:2025rdj,Compagnin:2026pwm}. Two issues matter particularly for
the cosmological constant. First, even when the potential is polynomial
in the flux integers $q$ at fixed moduli $\phi$, its coefficients generically
depend on $\phi$ through transcendental functions such as the periods
of the compactification manifold.
Varying the fluxes then shifts the critical point $\phi_*(q)$, so that
the critical value $V_*(q)=V(\phi_*(q),q)$ can acquire a much more
intricate dependence on $q$, constrained by the underlying geometry.
Second, the quantity that must be sampled is the vacuum energy after moduli
stabilization, supersymmetry breaking, and quantum corrections. Several scenarios have been proposed for 
studying this question using de Sitter vacua
\cite{Kachru:2003aw,Balasubramanian:2005zx}, but establishing control of explicit positive-energy vacua at the
required precision remains a challenge, see e.g.~\cite{McAllister:2023vgy,Gao:2020xqh,Lust:2022lfc,McAllister:2024lnt,Bedroya:2025fie,Compagnin:2026pwm}. Recent work has also explored unstable de Sitter critical points at
loci of enhanced symmetry~\cite{Chen:2025rkb,Mohseni:2025tig,Castellano:2026wtv}. The question is therefore
whether the resulting critical values sample the observed window as a
smooth bulk density would suggest, or whether attaining such small
energies preferentially selects compactifications with additional
structure.

\paragraph{Two possible origins of small vacuum energies.}
The conjecture of Section~\ref{sec:conj} suggests asking how much
room a landscape leaves for accidental realizations of an exceptionally
small positive vacuum energy. Suppose the conjecture applies to the
fully corrected scalar potential. At fixed EFT cutoff and sufficiently
high inverse-power precision in the microscopic height bound $Q$, at
most $C(\log Q)^A$ distinct scalar locations can realize such energies
outside the prescribed shrinking neighborhood of the special loci.
For the observed cosmological constant, the relevant question is how
restrictive this bound is at the physically available height
$Q_{\rm phys}$. 
Suppose that $Q_{\rm phys}$ is modest and that the tame complexity of
the family keeps $C$ and $A$ sufficiently small. If the bound applies
at this height to vacuum energies as small as the observed value, then
such energies can occur at only a few distinct scalar locations in the
fixed EFT domain away from the special loci. This motivates two
possibilities.

\begin{itemize}
\item \emph{Near a special locus.}
On the locus, the couplings and their scalar derivatives can satisfy
additional algebraic relations, reflecting a reduction in their
generic transcendentality. Such a relation may follow, for example, from
a symmetry of the compactification. One can then ask whether it forces
a leading contribution to the vacuum energy to vanish on the locus
and, if so, what fixes the sign and size of the energy at a nearby
critical point.

\item \emph{Near an infinite-distance boundary.}
The vacuum energy may become small as the fields approach an
infinite-distance boundary. The Distance Conjecture then predicts a
tower of states that becomes light in the same limit, restricting how
far the suppression can be followed within the original EFT at fixed
cutoff, as discussed in Section~\ref{sec:boundary}. If the same moduli
control both the vacuum energy and the tower masses, one can ask
whether the observed energy constrains a new scale in the spectrum.
\end{itemize}

Both mechanisms are familiar in string compactifications and could
even operate in the same setting, as suggested in
\cite{Vafa:2026ccm}.\footnote{In the dark dimension scenario,
the dark energy density is related to the Kaluza--Klein scale of a
large extra dimension through
$\rho_{\rm DE}^{1/4}\simeq\lambda_{\rm DD}m_{\rm KK}$
\cite{Montero:2022prj}. The field driving dark energy could
at the same time lie near an unstable critical point in the interior
of moduli space, where an unbroken duality enforces stationarity
\cite{Chen:2025rkb}. It remains an open question whether the
same compactification data can also account for the small positive
value of the potential there.}
The conjectured sparsity gives a reason to pursue such microscopic
explanations. An accidental cancellation remains possible, but if the
bound is restrictive at the physically available height, only a few
distinct scalar locations in the generic region could realize one at
the observed precision. Even in a vast landscape, the smallness of the
cosmological constant in our Universe could therefore reflect an
identifiable feature of its microscopic theory.

\section{Conclusion}
\label{sec:conclusion}

This work was motivated by the possibility that the smallness of a
low-energy coupling can reveal structure in the microscopic theory
that produces it. When the microscopic data are quantized, how much
we can infer depends on the precision required and on the arithmetic
size, or height, of the inputs available to achieve it. At moderate
precision, a large ensemble can populate a small interval by
statistical tuning. To understand what restricts exact cancellations,
we used two physically motivated properties of the couplings. Their
dependence on the scalar fields is generically transcendental, and
their values and scalar derivatives form a tame family of controlled
geometric complexity. Suppose the target imposes a further algebraic
condition beyond the background equations. Under the hypotheses
developed here, inputs of height at most $Q$ can realize this target
away from special loci of reduced transcendence at no more than
$C(\log Q)^A$ distinct scalar locations. We have sketched a proof of
this bound and expect that the argument can be developed into a
mathematical theorem for concrete families of couplings. At fixed EFT
cutoff, we conjecture that the same sparsity persists at sufficiently
high inverse-power precision in $Q$, outside neighborhoods of the
special loci that shrink with the tolerance. If the number of distinct
scalar locations realizing an ultra-small coupling grows as a power
of $Q$, such a population would therefore have to concentrate near
special loci.

Tameness supplies the needed geometric control. O-minimality ensures that a definable set of backgrounds has finitely
many connected components, while sharp o-minimality bounds their number in
terms of the defining data and controls complexity as we impose the
target and background equations. Central to
our argument is a definition of a special locus that requires no prior
knowledge of a symmetry or geometric mechanism. We vary both scalar
fields and microscopic parameters in the continuous family, looking
for pieces of its jet graph 
along which the scalars vary and
which lie in an algebraic set of unusually low dimension, given the
generic algebraic relations of the family. Additional relations involving the couplings and
their derivatives can thus reveal restrictions on fields, parameters,
or both before we choose a target or solve the background equations.
We required the couplings to be specified solutions of finite systems
of algebraic differential equations. The counting theorems used here
apply directly to definable sets in our sharply o-minimal
setting~\cite{BinyaminiNovikovZack2024,BinyaminiHirataKohnoKawashimaSalant2026}. This suggests that one might weaken  the requirement
of a differential presentation.
A promising question is whether the couplings and their scalar
derivatives admit simpler tame descriptions on special loci than on
generic loci of the same dimension. A mathematical criterion for
detecting such a drop in complexity could help us recognize special
loci and retain the control needed for counting even when no defining
differential equations are known.

One implication of the conjectured sparsity of ultra-small couplings
in EFTs compatible with quantum gravity is that, to find such values
in abundance, one should look near special loci and near the boundaries
of field and parameter space. An additional relation on a special locus
can cancel a leading contribution, while a controlled approach to a
boundary can suppress the first term that survives. The conjecture also
makes an arithmetic assertion that goes beyond the geometric input used
to count exact zeros. Even a simple tame function can contain a fixed
real coefficient admitting rational approximations more accurate than
any fixed inverse power of their height. If a sufficiently accurate
approximation to the coefficient would make the coupling ultra-small
at too many distinct scalar locations away from special loci, the
conjecture limits how well that coefficient can be approximated. It
would be desirable to identify a class of basic functions and fixed
coefficients for which this arithmetic assertion could be formulated
precisely and ultimately proved. Compactifications in string theory offer concrete settings in which to trace the origin of these
coefficients. The deeper challenge is to understand how quantum gravity might enforce
the arithmetic restrictions that the sparsity conjecture places on these
coefficients and on the combinations in which they enter the couplings.

Both the exact-zero result and the conjecture for ultra-small values
count a background scalar location $\phi_*(q)$ only once. It remains open how many
inequivalent microscopic choices $q$ can realize the target at that
location. The distinction is especially clear for a coupling that
depends on $q$ only through a solution $\phi_*(q)$ of the background
equations. Any inputs that yield the same field values then give the
same coupling, however small its value, even if other observables can
distinguish them. A stronger sparsity claim would require additional
information about how the microscopic theory correlates the couplings
entering the background equations and the target, since both may be
insensitive to the same changes in $q$. The conjecture for ultra-small
values suggests one way to constrain this multiplicity for exact
zeros. Suppose a perturbation allowed by the microscopic theory
separates backgrounds that shared an exact zero into distinct scalar
locations at comparable height. If the coupling remains ultra-small at
these locations and the perturbed backgrounds lie outside the prescribed
neighborhoods of special loci, the conjecture bounds the number of
inputs that the perturbation distinguishes. A general count would also
have to control how many microscopic choices, after duality
identifications, remain indistinguishable in this way. It would be
interesting to identify families in which correlations among the
couplings limit this multiplicity, and to understand which physical
observables distinguish the microscopic realizations when a large
degeneracy persists.

Flux compactifications offer a setting in which the geometry of the compactification manifold determines the period functions and the integral fluxes are microscopic data of the background. Even for a
fixed period family, a flux scan could be used to test the sparsity conjecture. For example, as the upper bound on $|W_0|$ is lowered
relative to the flux height, one could count the distinct stabilized
complex structures that remain outside neighborhoods of known special loci and determine how many inequivalent flux choices realize each one. A different target is a small nonzero critical value of $V$.
One could study either the flux contribution alone or the full scalar potential. The latter would require stabilizing the K\"ahler moduli.
As we have emphasized, it is crucial to control the field and flux dependence of the corrections well enough to determine how they shift
both the extrema and their critical values at the precision being tested.

We have also proposed using periods to study the distribution of the
discrete data that define the geometries themselves. The idea is to
vary these data in a larger family and ask which arithmetic choices
force additional algebraic relations among the generically
transcendental periods and their derivatives. A relation that holds
as the moduli vary constrains the discrete label of an entire family.
In our hypergeometric example, period identities select a self-dual
subfamily within which integral monodromy singles out fourteen period
systems. In larger classes, such as Calabi--Yau families in toric
ambient spaces, one could seek period relations that distinguish
inequivalent families and bound how their number grows with the height
of their defining data. A subpolynomial upper bound on the number of
deformation types in a given class would imply finiteness if one could
show independently that infinitely many types would force at least
power-law growth along an unbounded sequence of heights. This strategy
could open a new route to proving long-standing finiteness conjectures
for compact Calabi--Yau manifolds of fixed dimension.

In this work, we have taken only the first steps towards applying these
ideas to specific couplings. Perhaps the most interesting question is
what the ultra-smallness of the observed cosmological constant could
imply about the microscopic theory of our Universe. To address this
question, one must study the full scalar potential at the stabilized
backgrounds $\phi_*(q)$ including the relevant quantum corrections. 
If the physically available height bound $Q_{\rm phys}$ and the relevant coefficients and
exponents in the sparsity bound are of moderate size, our conjecture suggests looking for
such small values near special loci or boundaries of field space. The
physics of quantum gravity in these regions may hold a clue to the
origin of so small a vacuum energy. In this spirit, we view our work
as a plea to keep searching for a physical explanation of the smallness
of the cosmological constant, rather than relying on a vast landscape that might accommodate it.

\subsubsection*{Acknowledgments}

It is a great pleasure to thank Gal Binyamini, Damian van de Heisteeg, Bruno Klingler, Jeroen Monnee, David Prieto, Cumrun Vafa, and Mick van Vliet for many valuable discussions and comments. 
I carried out part of this work during a research year at Harvard University and am grateful to the CMSA and the Swampland Initiative for their hospitality and  support. This research is also supported by a Vici grant from the Dutch Research Council (NWO).

Some of the initial ideas for this work were inspired by
\cite{GrimmMonnee2023,Grimm:2024fip}. I sketched these ideas in
several talks, beginning with a colloquium at the Max Planck
Institute for Physics in November 2024.
With the recent advances in mathematics, see in particular \cite{BinyaminiHirataKohnoKawashimaSalant2026}, 
it became possible to go beyond a purely conjectural picture
and sketch the proof of the sparsity result.
I used ChatGPT pro to help clarify details of the arguments, identify
where the statements could be strengthened, and assist with writing
the manuscript.

\appendix
\section{Tame geometry and tame complexity}
\label{app:tamegeometry}

\subsection{O-minimality}
\label{app:ominimality}

For the mathematical background on o-minimality we refer to van den
Dries~\cite{vanDenDries1998}. Shorter introductions that also connect with effective field
theories and quantum field theory can be found in \cite{Douglas:2022ynw,Douglas:2023fcg,vanVliet:2026tlz}.

An \emph{o-minimal structure} $\mathfrak S$ over the real numbers $\bbR$ specifies,
for each $n$, a collection $\mathfrak S_n$ of subsets of $\mathbb R^n$,
called $\mathfrak S$-\emph{definable sets}. The collections satisfy the following axioms.
\begin{itemize}[leftmargin=1.5em, label=$\bullet$, nosep]
\item[(1)] \emph{Semialgebraic sets.} Each $\mathfrak S_n$ contains all finite
Boolean combinations of polynomial equalities and inequalities in $n$
variables with real coefficients.
\item[(2)] \emph{Boolean operations.} Each $\mathfrak S_n$ is closed under
finite unions, finite intersections, and complements in $\mathbb R^n$.
\item[(3)] \emph{Products and projections.} Products of definable sets are
definable, as are their images under coordinate projections. Projecting
a set of pairs $(x,y)$ onto $x$ amounts to asking for which $x$ there
exists a $y$ with $(x,y)$ in the set.
\item[(4)] \emph{Finiteness on the line.} Every set in $\mathfrak S_1$ is a
finite union of points and intervals. The intervals may be unbounded.
\end{itemize}
We call sets that are definable in some o-minimal structure,  \emph{definable sets} or \textit{tame sets}.
A function is \emph{definable}, or \emph{tame}, if its graph
is definable. For complex variables and functions we use real and
imaginary parts as coordinates.

The smallest example is the o-minimal structure $\mathbb R_{\rm alg}$ only containing semi-algebraic sets.
The structure $\mathbb R_{\rm an}$ is generated by functions that are real
analytic on a neighborhood of a compact box and restricted to that box.
Thus $\sin x$ is definable on each fixed bounded interval. On the whole
real line its zeros form an infinite discrete set, which excludes the
global sine from every o-minimal structure. Adjoining the global
exponential to the structure $\bbR_{\rm alg}$ gives another o-minimal structure,
$\mathbb R_{\exp}$, while adding the exponential 
to $\mathbb{R}_{\rm an}$ gives $\bbR_{\rm an,exp}$. The latter o-minimal structure is central in many recent applications in Hodge theory, since it defines period functions \cite{BakkerKlinglerTsimerman2020}.
Many further o-minimal structures arise from suitable quasianalytic
algebras of function germs~\cite{RolinServi2015}. Examples include
the structures constructed from singular analytic differential equations~\cite{RolinSanzSchafke2007}
and the structure generated by Gevrey functions obtained by
multisummation~\cite{vanDenDriesSpeissegger2000}. 

The one-dimensional finiteness axiom has strong consequences in all
dimensions. By the monotonicity theorem, the domain of a tame function
of one real variable splits into finitely many points and intervals,
and on each interval the function is continuous and either constant or
strictly monotone. It therefore has only finitely many strict local
extrema. In higher dimensions,
definable sets admit finite cell decompositions and finite stratifications
by $C^r$ manifolds for each fixed $r\geq 1$. They have a well-defined
dimension, finitely many connected components, and finite Betti numbers.
In a fixed definable family, the number of connected components of a
fiber is bounded uniformly in the parameters. For the background
equations $\mathbf C(\phi,x)=0$ of Section~\ref{sec:tameness-assumptions},
this gives a uniform bound on the number of isolated solutions in $\phi$
as $x$ varies. Projection onto $x$ gives the definable set of real inputs
admitting a background. Near a solution where $\mathbf C$ is $C^r$ and
its scalar Jacobian $\partial_\phi\mathbf C$ is invertible, the equations
define a local $C^r$ branch $\phi=\phi_*(x)$ that is again definable.
The integer inputs $q$ enter when we sample this real family, since the
one-dimensional axiom excludes $\mathbb Z$ as a definable subset of
$\mathbb R$.

A special class of o-minimal structures satisfy a property known as \emph{polynomial boundedness}, which is used in Section~\ref{sec:conj}. It means that each definable
$f:\mathbb R\to\mathbb R$ satisfies $|f(t)|\leq t^N$ for all sufficiently
large $t$, for some $N$ depending on $f$. This holds in
$\mathbb R_{\rm an}$. In $\mathbb R_{\exp}$ the exponential itself
exceeds every such bound.

\subsection{Sharp o-minimality}
\label{app:sharpominimality}

Sharp o-minimality was introduced by Binyamini and
Novikov~\cite{BinyaminiNovikovICM} and developed further with
Zak~\cite{BinyaminiNovikovZackSharp}. For introductions with examples
from quantum theory and the effective theory landscape, see
\cite{Grimm:2023xqy,Grimm:2026haa}.

Sharp o-minimality gives a quantifiable version of finiteness and refines the properties of o-minimality. One equips an o-minimal structure $\mathfrak S$ with classes $\Omega_{F,D}$
of definable sets, indexed by two integers called the \emph{format} $F$
and the \emph{degree} $D$. Every definable set belongs to some
$\Omega_{F,D}$. The filtration is increasing in both indices 
\beq
   \Omega_{F,D} \subset \Omega_{F+1,D}\ , \qquad \Omega_{F,D} \subset \Omega_{F,D+1}\ .
\eeq
 These nested
classes form the \emph{format--degree filtration}. We say that
$X\in\Omega_{F,D}$ means that $X$ has tame complexity bounded by
$(F,D)$. A function inherits the bounds of its graph. In the formulation
of \cite{BinyaminiNovikovZackSharp}, the filtration satisfies the axioms:
\begin{itemize}[leftmargin=1.5em, label=$\bullet$, nosep]
\item[(1)] \emph{Dimension and polynomial equations.} If
$X\subset\mathbb R^n$ belongs to $\Omega_{F,D}$, then $F\geq n$.
For a polynomial $P$ of degree $d$ in $n$ variables, the zero set
$\{P=0\}$ belongs to $\Omega_{n,d}$.
\item[(2)] \emph{Unions and intersections.} If $X_i\in\Omega_{F_i,D_i}$
for $i=1,\ldots,k$ are sets in the same ambient space, their union
and their intersection both have format at most $\max_i F_i$ and
degree at most $\sum_i D_i$.
\item[(3)] \emph{Complements and projections.} Taking a complement or
projecting away the last coordinate preserves the bounds $(F,D)$.
The cylinders $X\times\mathbb R$ and $\mathbb R\times X$ have bounds
$(F+1,D)$.
\item[(4)] \emph{Quantitative finiteness on the line.} For each format $F$
there is a polynomial $P_F$ such that every $X\subset\mathbb R$ in
$\Omega_{F,D}$ has at most $P_F(D)$ connected components. 
\end{itemize}

The bound in axiom~(4) extends to higher dimensions. This is particularly
transparent for a filtration with \emph{sharp cell decomposition}, as
used in Appendix~\ref{app:exact-proof}~\cite{BinyaminiNovikovZackSharp}.
Given $k$ definable sets in $\mathbb R^n$ of complexity at most $(F,D)$,
one can partition $\mathbb R^n$ into cells so that each of the given
sets is a union of cells. At fixed $F$, the number of cells is bounded
by a polynomial in $k$ and $D$, their degrees by a polynomial in $D$,
and their formats by a constant. For a single set $X$, each cell
contained in $X$ lies in one connected component, since the cell is
connected, and every component contains at least one cell. Taking
$k=1$ therefore gives a polynomial bound in $D$ on the number of
connected components of $X$.

The list of known examples of sharply o-minimal structures is still
rather short. Two basic examples are the semialgebraic structure
$\mathbb R_{\rm alg}$ and the structure $\mathbb R_{\rm rPfaff}$
generated by restricted Pfaffian functions
\cite{BinyaminiVorobjov2022,BinyaminiNovikovZackSharp}. More recently,   sharp o-minimality for the real field expanded by the unrestricted
exponential and restricted sine was proved in~\cite{BinyaminiCarmonNovikov2026}. For the structure $\mathbb R_{\rm Pfaff}$
generated by unrestricted Pfaffian functions, sharp o-minimality remains
conjectural. The full restricted analytic structure $\mathbb R_{\rm an}$
admits no sharp filtration, which also rules out sharp o-minimality for
its expansion $\mathbb R_{\rm an,\exp}$~\cite{BinyaminiNovikovZackSharp}.
For many geometric applications, the log-Noetherian structure
$\mathbb R_{\rm LN}$ and its expansion $\mathbb R_{\rm LN,\exp}$ by the
unrestricted exponential provide natural replacements for
$\mathbb R_{\rm an}$ and $\mathbb R_{\rm an,\exp}$, respectively. Both
are known to be effectively o-minimal, and sharp o-minimality for both
would follow from the conjecture that the larger Pfaffian
extension $\mathbb R_{\rm LN,PF}$ is sharply o-minimal \cite{binyamini2024lognoetherianfunctions}.

The background and target conditions in this work can also depend on both the
couplings and their scalar derivatives. We therefore also consider
structures with \emph{sharp derivatives} in the sense of
\cite{BinyaminiNovikovZack2024}. If the graph of a function
$f$ has complexity at most $(F,D)$, then, on the open locus where $f$
is $C^r$, each partial derivative of order $r$ has format bounded in
terms of $F$ alone and degree bounded by a polynomial in $D$ and $r$
at fixed $F$. Thus the same format bound applies at every derivative
order. We use this hypothesis in Appendix~\ref{app:exact-proof}, where
we apply the block counting theorem to the families of exact solutions.

A recurring use of sharp o-minimality is to control the complexity of
families under projection. For example, projecting the joint solution
set of the background and target equations onto the real input
coordinates gives the inputs admitting such a solution. Projecting
onto the scalar coordinates gives the field values realized by these
solutions. In both cases the complexity of the projected set is
controlled by that of the original family. To see how this control
behaves when we fix the input, consider a family
$X\subset\mathbb R_\phi\times\mathbb R_x^m$ of complexity at most
$(F,D)$. Its fiber $X_q$ is obtained by imposing the $m$ linear
equations $x_i=q_i$ and projecting onto $\phi$. Hence
$X_q\in\Omega_{F,D+m}$, so the number of its connected components is
at most $P_F(D+m)$, independently of the height of $q$. This bounds the
number of isolated scalar solutions at each input. Counting the distinct
scalar locations realized across inputs of bounded height is the further
arithmetic problem studied in Section~\ref{subsec:sparsity-exact}.

\section{Counting distinct scalar locations of exact zeros}
\label{app:exact-proof}

We sketch the argument for the sparsity bound of
Section~\ref{subsec:sparsity-exact}. A microscopic input $q$
has height $H(q)\leq Q$. We count each value of the stabilized fields
$\phi_*(q)$ once if some such input realizes an exact zero away from the
special loci. The difficulty is that the arithmetic bound is on $q$,
whereas the scalar values we count can be transcendental. We therefore let the input vary and ask when
the scalar fields can move with it while the target remains zero.

\paragraph{What the target removes.}
Work on one of the fixed regular charts of the main text. Write $s$ for
the number of scalar coordinates and $m$ for the number of microscopic
coordinates. The graph $X_r^{\rm red}$ records the point
$p=(\phi,x,J^r_\phi\mathbf g)$, including the couplings and the scalar
derivatives needed to express the background equations $\mathbf C=0$ and
the target $\mathbf P=0$.\footnote{The
equations are polynomial in the selected coordinates on a regular chart.
Denominators may be cleared where they are nonzero. An algebraic branch
can be retained on a finite unramified cover. The local dimensions and
ranks are preserved, and projecting an algebraic support back down
preserves the scalar variation without increasing its dimension.
Ramification points require their own regularity and dimension check.} Its algebraic envelope $A_r$ is the smallest
complex algebraic set containing the graph. In $A_r$ the jet entries are
formal variables subject to the polynomial identities of the family.
At a counted point $A_r$ is smooth of dimension $s+m+c_r$.
For a fixed input $x=a$, the two algebraic sets of
Section~\ref{subsec:sparsity-exact} are
\beq
 B_a=A_r\cap\{x=a,\ \mathbf C=0\},\qquad
 V_a=B_a\cap\{\mathbf P=0\}.
\eeq
The scalar Jacobian of $\mathbf C$ on the actual graph has rank $s$.
Together with the $m$ input coordinates this gives rank $s+m$ for
$(x,\mathbf C)$ on the graph and hence on $A_r$. Thus the physical
background is isolated at fixed $a$, while $B_a$ is smooth of complex
dimension $c_r$ near $p$. The extra dimensions express the freedom left
in the formal jet data. The fixed-input target hypothesis says that at
least one target equation does not vanish identically on this local
branch. At an exact zero it therefore gives
\beq
                 \dim_{\mathbb C,p} V_a\leq c_r-1 \, .
\eeq
If $c_r=0$, a target passing through $p$ cannot satisfy this hypothesis.

One can see the need for this condition in a potential with an adjustable
constant term. Take $g=e^\phi$ and $V=[x_1(g-1)-1]^2+x_2$. For
$q=(n,0)$, $n\ge1$, the nondegenerate minimum is at
$\phi_*=\log(1+1/n)$. All these distinct minima have zero energy. Indeed, writing $u$ for the formal value of $g$, stationarity
already fixes $u=1+1/n$ on the branch through the minimum. The target
$V=0$ holds identically on this branch at the chosen input, precisely
the case excluded by the dimension hypothesis.

\paragraph{Where the scalar fields can move.}
Let the input $a$ run over real values, keeping the regular exact solutions
that satisfy the dimension bound above. At each $a$ these solutions form
a discrete definable set and hence a finite set. Definable cell
decomposition expresses them in finitely many $C^1$ branches
$p=f(a)$ over smooth parameter domains $T$. Some domains can have lower dimension, since an exact zero
may exist only for particular inputs. On a given branch,
$h(a)=\pi_S f(a)$ is the tuple of stabilized field values.
Both $T$ and $f$ are fixed as $Q$ varies.

The sharp block theorem of Binyamini, Novikov and Zak~\cite[Theorem~2]{BinyaminiNovikovZack2024} covers
the rational inputs in $T$ of coordinate height at most $H_0$ by at
most $C_1(1+\log H_0)^{A_1}$ blocks contained in $T$. Each block is relatively open in a smooth
semialgebraic manifold $L$, its carrier. Its format is bounded independently of $H_0$ and its degree is
polynomially bounded in $1+\log H_0$.
The whole block lies in $O=\operatorname{int}_L(L\cap T)$, the part of
$L$ locally contained in $T$. Working on $O$ lets us use the complexity
bound on the carrier. Here we use sharp o-minimality with sharp
derivatives and sharp cell decomposition, as in Sections~\ref{sec:tameness-assumptions}--\ref{sec:diff-eq-couplings}.

Suppose that at $a\in O$ the scalar value has a nonzero derivative in
some direction tangent to $L$. In local semialgebraic coordinates on
$L$, a short line segment in such a direction gives a semialgebraic arc
in $O$ through $a$. Its complex Zariski closure is an algebraic curve
$D$. Along the lifted arc the target vanishes and $h$ varies. Why does
this make $f(a)$ special? At fixed input the target leaves at most $c_r-1$
algebraic dimensions. Allowing the input to move along $D$ adds at most
one. To see the bound locally, take the total algebraic family of the
$V_a$ and keep the open subset where the local fibre dimension is at
most $c_r-1$.\footnote{Openness follows from upper semicontinuity of
local fibre dimension (the \href{https://stacks.math.columbia.edu/tag/02FZ}{Stacks Project, Tag~02FZ}).}
This retains the lifted arc while removing any higher-dimensional
fibre components elsewhere. Over $D$ the resulting set has complex dimension
at most $(c_r-1)+1=c_r$, by the dimension-of-fibres inequality.
Projecting to the graph coordinates $(\phi,x,\mathbf u)$ and taking the
Zariski closure gives an algebraic set $W$ of dimension at most $c_r$. Thus $X_r^{\rm red}\cap W$ has a
varying scalar coordinate in every neighbourhood of $f(a)$. This is
precisely the algebraic support that defines a special locus in
Section~\ref{subsec:special-definition}.

\paragraph{Counting the remaining scalar values.}
Every nonspecial solution from this block must therefore come from
\beq
               K_L=\{a\in O:\ d(h|_O)_a=0\}\, .
\eeq
Here every tangential derivative of every scalar coordinate vanishes.
To count the connected components of $K_L$, we use only the fixed
branch, the controlled carrier $L$, and the restriction of $dh$ to
$T_aL$.
Taking the relative interior and expressing these tangent conditions
use fixed definable operations, so the sharp complexity bounds give
bounded format for $K_L$ and degree bounded by a polynomial in
$1+\log H_0$. Its number of connected components obeys a bound of
the same form. On each component any
two inputs can be joined by a definable piecewise $C^1$ path. The chain
rule along that path shows that $h$ is constant. Thus a component
containing many rational inputs still contributes at most one scalar
location. A point block likewise contributes at most one.

Summing over the blocks and the finitely many branches and charts
preserves the polynomial bound in $1+\log H_0$. By hypothesis the coordinate height of each
admissible rational input is at most $a_0 H(q)^{b_0}$ for fixed
$a_0,b_0>0$. Taking $H_0=\max\{2,a_0Q^{b_0}\}$ gives the claimed bound
\[
                 \mathcal N^{\rm nonsp}_0(Q)\le C(\log Q)^A\, ,
                 \qquad Q\ge 2 \, .
\]
The constants can depend on the fixed family. The use of a parameter
curve to find algebraic support follows the counting argument of
Binyamini, Hirata-Kohno, Kawashima and Salant~\cite{BinyaminiHirataKohnoKawashimaSalant2026}. Here
the projection to the scalar fields enters twice. The algebraic support constructed along a parameter curve establishes
specialness when the scalars vary along it. Where all their tangential derivatives vanish, even a whole
connected component contributes at most one value to the count.

\bibliographystyle{utphys}
\bibliography{references}

\end{document}